\documentclass[11pt,a4paper]{article}
\usepackage[T1]{fontenc}
\usepackage{lmodern}
\usepackage[utf8]{inputenc}
\usepackage[margin=1in]{geometry}
\usepackage{amsmath,amssymb,amsthm}
\usepackage{graphicx,booktabs,array,tabularx,longtable}
\usepackage{xcolor}
\usepackage[numbers,sort&compress]{natbib}
\PassOptionsToPackage{hyphens}{url}
\usepackage{hyperref}
\usepackage{caption}
\hypersetup{colorlinks=true,linkcolor=black,citecolor=black,
 urlcolor=black,pdftitle={Scandalous: Characterizing Knowing Error in Football Decisions},
 pdfauthor={Meisam Mohammady}}
\newcolumntype{L}{>{\raggedright\arraybackslash}X}
\newcommand{\ind}{\mathbf{1}}
\newcommand{\pos}[1]{\left[#1\right]_+}

\newcommand{\Sc}{\operatorname{Sc}}

\newtheorem{theorem}{Theorem}[section]
\newtheorem{lemma}[theorem]{Lemma}
\newtheorem{proposition}[theorem]{Proposition}
\newtheorem{corollary}[theorem]{Corollary}
\theoremstyle{definition}

\theoremstyle{remark}

\newsavebox{\conceptboxbody}
\newcounter{concept}
\newenvironment{conceptbox}[1]{%
  \par\medskip\begingroup\setlength{\fboxsep}{8pt}\setlength{\fboxrule}{0.4pt}%
  \refstepcounter{concept}\noindent
  \begin{lrbox}{\conceptboxbody}%
  \begin{minipage}{\dimexpr\linewidth-2\fboxsep-2\fboxrule\relax}%
  \small\setlength{\parindent}{0pt}\setlength{\parskip}{0.35em}%
  \textbf{Box \theconcept. #1}\par\smallskip\ignorespaces
}{%
  \end{minipage}\end{lrbox}%
  \noindent\fbox{\usebox{\conceptboxbody}}\par\endgroup\medskip
}
\graphicspath{{figures/}}
\title{\textbf{Scandalous: Characterizing Knowing Error\\in Football Decisions}\\[0.4em]
\large A modular certification framework with sharp conditional guarantees}
\author{Meisam Mohammady}
\date{29 November 2026\\[0.3em]\small Research manuscript, revised version 4.0}
\begin{document}
\maketitle
\begin{abstract}
Scandalous characterizes the probability that an incorrect officiating action
was taken with knowledge of the required correct action. With mistake
probability $e>0$ and a same-scope actual-knowledge floor $\kappa$, the sharp
lower bound on knowledge conditional on mistake is
$\max\{0,1-(1-\kappa)/e\}$. Our Scandalous Certification Theorem composes
valid verdict, reference-reliability and knowledge guarantees without assuming
independence between their validity events. A worked Arsenal--Manchester City
case gives an exact conditional incident-score interval of $[82.70,92.70]$
under declared reviewer, phase and knowledge assumptions, and a separately
reported public-evidence index. A three-season benchmark links all 1,140
Premier League fixtures to 159 public decision questions, 290 audience polls
and 18 detailed cases with 42 attributed person--target records. The focal
incident shares the highest strict commentary index with seven historical
cases, illustrating both strong opposition and the limits of unanimity.
Separate referee data yield AUC 0.832 and 24.8\% error capture at a 10\%
audit budget. Four exact synthetic ablations isolate reference error, probe
validity, transport and observation dependence: valid procedures remain below
their 5\% false-certificate budget, whereas treating replicated records as
independent raises false certificates from 1.59\% to 26.42\%. The evidence
supports observable audit fidelity and conditional mathematical soundness;
actual knowledge remains unmeasured in the public match records.
\end{abstract}
\noindent\textbf{Keywords:} football officiating; crowdsourced judgments; partial identification; calibration; referee qualification; statistical auditing; video assistant referee.

\section{Introduction}
\label{sec:introduction}

Spain's quarter-final against co-host South Korea at the 2002 World Cup offers a motivating example. In Gwangju on 22 June, the match finished 0--0 after extra time; South Korea advanced 5--3 on penalties.\citep{fifa2002report} Two Spanish scoring sequences were ruled out: a second-half free-kick sequence for an alleged attacking infringement, and an extra-time cross after an assistant signalled that the ball had crossed the byline.\citep{ghandour2002interview,upi2002officiating} The decisions prompted immediate controversy.\citep{lawrence2002spain} Yet the disputed flag does not by itself establish what the official knew at that moment, and the later header does not identify what would have happened without the whistle.\citep{ghandour2002interview} We use this episode to motivate a measurement problem, rather than as a finding of corruption.

\begin{conceptbox}{Two questions for a disputed call}
\textbf{Verdict:} Was the action required of this official different from the action chosen?

\textbf{Knowledge:} Did the official know that required action when making the choice?

A replay, a second opinion, or a large panel may strengthen evidence about the verdict. To characterize \emph{knowing error}, the analysis must also explain what supports the knowledge claim. Scandalous makes both parts explicit.
\end{conceptbox}

This distinction is relevant whenever officials are expected to exercise expertise. A qualification or appointment creates a professional expectation; an assessment of actual knowledge asks whether that expectation was met in the audited context. Evidence of a wrong decision and evidence of knowledge therefore play different roles. Combining them requires a model that identifies the official, the required action, the decision time, and the information available for that choice.

\paragraph{The central idea.}
Lack of knowledge can explain only as much error as the total probability of lacking knowledge permits. If a decision population has a 20\% mistake rate and at least 95\% actual knowledge, at most five percentage points of error can be assigned to lack of knowledge. At least fifteen percentage points must then be knowing error: at least 75\% of mistakes involve knowledge. These are illustrative premises, not measurements of the 2002 match. Section~\ref{sec:identification} proves the result and constructs distributions attaining its endpoints.

\paragraph{The main result: the Scandalous Certification Theorem.}
The framework turns this observation into a guarantee that can be checked component by component. A verdict module supplies evidence about mistakes. A reference-reliability module accounts for fallible reviewers. A knowledge module supplies an actual-knowledge restriction, with a stated allowance for measurement error and differences between testing and live decisions. The \emph{Scandalous Certification Theorem} (Theorem~\ref{thm:scandalous-certification}) propagates valid guarantees from these modules to a lower bound on knowledge conditional on mistake. The module assumptions, their scope, and their failure probabilities remain visible in the final certificate.

The guarantee has two useful properties. First, the conditional bounds are \emph{sharp}: they describe every probability compatible with the supplied constraints. Second, their validity does not require independence between knowledge and error, or independence between the modules' validity events. The confidence guarantee still depends on valid input bounds. Certification is therefore a mathematical implication accompanied by a measurement record; it is not a label attached to an unverified probability.

\paragraph{What the paper contributes.}
The paper develops three connected contributions:
\begin{enumerate}
\item \textbf{A precise target and sharp characterization.} We define knowing error for a particular role and time, distinguish knowledge from knowledge conditional on mistake, and identify the full set of compatible probabilities.
\item \textbf{A modular certificate with auditable premises.} We connect verdict evidence, reference uncertainty, knowledge measurements, and transport assumptions. Required professional standards yield a separate tradeoff between knowing error and a shortfall in knowledge.
\item \textbf{A case-led, reproducible evaluation.} We work through Arsenal--Manchester City, then place its evidence profile alongside named expert views and audience polls from other matches. A complete three-season Premier League fixture frame keeps unobserved matches visible. Public referee experiments test verdict fidelity, and exact diagnostic ablations test the assumptions needed for reliable certification.
\end{enumerate}

The evaluation connects three forms of evidence. First, the focal case gives an exact, assumption-conditional knowing-error interval and a separately labelled public-evidence index. Second, the historical benchmark covers all 1,140 fixtures in the last three completed seasons, 2023/24--2025/26, and links the public decision and opinion records actually recovered. Third, constructed populations with known latent states isolate four certification failure modes. No real-match dataset labels actual knowledge; the paper therefore tests observable fidelity and the mathematical validity of the complete procedure without conflating those targets.

Two results illustrate why this separation is productive. In the clip experiment, the highest-scoring 10\% of ratings captures 24.8\% of disagreements with a separate expert reference. In an exact dependence stress, treating ten copies of each observation as independent raises false positive certificates from 1.59\% to 26.42\%. The first finding supports efficient verdict auditing; the second identifies a specific condition required for a trustworthy knowing-error guarantee.

\paragraph{Relation to existing work.}
Observer-error models estimate reviewer reliability and latent labels under explicit measurement assumptions.\citep{dawid1979,zhang2016} Calibration and proper scoring rules evaluate whether numerical predictions have a justified probability interpretation.\citep{brier1950,guo2017} Football research studies replay conditions, VAR outcomes, and probabilistic referee assessment.\citep{spitz2018speed,spitz2021var,constantinou2014} These lines of work inform the inputs to Scandalous. The joint-event bounds and probability rules used here are classical; the research contribution is their explicit formulation for knowing-error auditing and the conditions under which the resulting certificate is valid. Partial identification provides the appropriate language when evidence determines an interval rather than one latent probability.\citep{manski2003}

\paragraph{Reading the paper.}
Section~\ref{sec:framework} introduces the variables. Section~\ref{sec:case-study} teaches the calculation through the focal match and a three-appeal historical comparison. Sections~\ref{sec:identification} and~\ref{sec:validation} derive and certify the general method. Sections~\ref{sec:methods} and~\ref{sec:results} report the benchmark, cross-view comparisons and targeted ablations. Appendix~\ref{app:theoretical-foundations} develops all theoretical results in one connected sequence, from non-identification to sharp bounds, measurement, composition, match comparison and controlled testing.

\section{Preliminaries}
\label{sec:framework}

\subsection{One role, one decision}
The unit of analysis is a decision opportunity for a specified official at a
specified time. Let $D_i$ be the chosen action and $T_i$ the correct action
required of that role. The action must be within the official's authority and
control. For example, a referee's penalty decision and VAR's decision to
recommend a review are different targets, governed by their respective
procedures.\citep{ifab_var,kmi_methodology}

Let $K_i=1$ mean that the official actually knows the required correct action
when choosing $D_i$. Define
\begin{equation}
W_i=\ind\{D_i\ne T_i\},\qquad S_i=W_iK_i,\qquad U_i=W_i(1-K_i).
\label{eq:events}
\end{equation}
Thus $W_i$ is an error, $S_i$ a knowing error, and $U_i$ an error without that
knowledge. If several actions are acceptable, replace $T_i$ by a prespecified
set $\mathcal A_i$ and define $W_i=\ind\{D_i\notin\mathcal A_i\}$.

Knowledge concerns the required action, including the relevant role and
procedural state. Recognizing a physical fact alone may be insufficient.
The published account of the September 2023 Luis D\'iaz incident, for example,
describes correct identification of onside status alongside a misunderstanding
of the original ruling.\citep{pgmol2023} The present target is knowingly
incorrect action; it does not specify a payment, motive, or beneficiary.

\subsection{Mistake probability and knowledge given a mistake}
Let $O_i$ collect the chosen action, reviewer judgments, context, and available
process evidence. Two questions must be distinguished: how likely is a mistake,
and, conditional on a mistake, how likely is knowledge? Write
\[
e_i=\Pr(W_i=1\mid O_i),\qquad
\theta_i=\Pr(K_i=1\mid W_i=1,O_i).
\]
The knowing-error probability and its score are
\begin{align}
s_i&=\Pr(S_i=1\mid O_i)=e_i\theta_i,\label{eq:chain}\\
\Sc_i&=100s_i.\label{eq:score}
\end{align}
The first equality is the probability chain rule. It does not require error
and knowledge to be independent. For a binary no-call, $D_i=0$, the mistake
component is the originally proposed quantity
$\Pr(T_i=1\mid D_i=0,\mathbf Y_i,C_i)$.

\begin{table}[!htbp]
\centering\small
\caption{The four probabilities used throughout the main argument.}
\label{tab:notation}
\begin{tabularx}{\linewidth}{@{}lL@{}}
\toprule
Quantity & Question answered\\
\midrule
$e$ & How likely is an incorrect action?\\
$k=\Pr(K=1\mid O)$ & How likely is actual knowledge under the same evidence?\\
$\theta$ & Among mistakes, how likely is knowledge?\\
$s=e\theta$ & How likely is an action to be both wrong and knowing?\\
\bottomrule
\end{tabularx}
\end{table}

\subsection{A shared scope for the probabilities}
The same mathematics applies to a prespecified population of decisions or to
an incident conditional on its evidence. We suppress subscripts and conditioning
when the scope is fixed. Every input must retain that scope: the same role,
action, decision stage, population, and information set. A general qualification
rate does not automatically remain valid after selecting difficult or
controversial incidents.

An \emph{actual-knowledge floor} $k\ge\kappa$ is a factual restriction to be
supported or stated as an assumption. A \emph{required standard}
$\kappa_{\rm req}$ describes what an official is expected to know. The method
keeps these two meanings separate. It also keeps $k$ separate from $\theta$:
conditioning additionally on a mistake can change the probability of knowledge.

\section{Worked cases: from a disputed call to a conditional certificate}
\suppressfloats[t]
\label{sec:case-study}

\subsection{Step 1: specify the action, the role and the whole phase}
Arsenal drew 2--2 with Manchester City at the Emirates on 29 November 2026.
At 90+6 minutes, the final corner produced a handball claim: referee John
Brooks awarded no penalty, and VAR Darren England confirmed the decision
without an on-field review (OFR). The published explanation concerns hand
contact and arm position.\citep{case_appointments,case_plreport,case_plmc96}
Our first target is precise: \emph{was denying City a penalty the wrong
final on-field action?} Whether VAR should have recommended an OFR is a
separate target.

Table~\ref{tab:case-counts} locates the main recorded questions. The snapshot,
closed at 19:35 CST on 29 November (01:35 UTC on 30 November), contains
22 named people and 53
person--proposition records; 36 are clear directional judgments. Repeated
reports of one person's opinion count once per proposition. Qualified and
unclear views remain visible. The full seven-event ledger, including the
lower-information leads at approximately 7 and 81 minutes, appears in
Appendix~\ref{app:case-evidence}.

\begin{table}[htbp]
\centering\small
\caption{Arsenal--Manchester City: recorded calls and attributed individual
positions. ``For'' supports the audit proposition; it does not establish its
truth. Q = qualified; U = unclear; a dash means no coded judgment. The
collective Archivo VAR account is excluded.\citep{case_plreport,
case_bbcanalysis,case_plmc83,case_plmc96}}
\label{tab:case-counts}
\begin{tabularx}{\linewidth}{@{}>{\raggedright\arraybackslash}p{.38in}>{\raggedright\arraybackslash}p{.95in}Lrrrr@{}}
\toprule
Clock & Recorded call & Audit proposition & For & Against & Q & U\\
\midrule
9 & Goal disallowed & The offside decision was wrong & -- & -- & -- & --\\[.25em]
18 & No dismissal & Timber warranted a direct red & 2 & 3 & 0 & 1\\[.25em]
$\sim$53 & No further sanction & Bruno warranted a direct red & 0 & 1 & 0 & 1\\[.25em]
83 & Goal confirmed & Gabriel committed a goalkeeper foul & 3 & 2 & 2 & 0\\[.25em]
83 & Goal confirmed & Timber scored through handball & 1 & 2 & 0 & 1\\[.25em]
90+6 & No penalty & City should receive a penalty & 13 & 0 & 3 & 2\\[.25em]
90+6 & No OFR & VAR should recommend an OFR & 3 & 0 & 0 & 3\\
\bottomrule
\end{tabularx}
\end{table}

The late phase contains a consequential counterclaim. Archivo VAR accepts
punishable handball in isolation but argues that Gu\'ehi first fouled Raya,
requiring an Arsenal free kick.\citep{case_archivo_phase} This is an
attributed interpretation, not an established preceding foul. It changes
what must be checked: an isolated handball judgment cannot settle the
whole-phase penalty entitlement.

Let $D=0$ denote the no-penalty call, $A$ the event that all other legal
prerequisites permit a penalty, and $H$ punishable handball conditional on
those prerequisites. With $O$ collecting the same evidence, including $D=0$,
define
\begin{equation}
u=\Pr(A\mid O),\qquad h=\Pr(H\mid A,O),\qquad
e=\Pr(W=1\mid O)=uh.
\label{eq:case-phase}
\end{equation}
Thus $u$ represents phase eligibility, including the absence of an earlier
offence that defeats the penalty claim. This is a chain-rule factorisation,
not an independence assumption. A correct no-penalty outcome could still
have an incorrect explanation or restart; those require their own targets.

\subsection{Step 2: distinguish recorded agreement from a probability model}
Three former officials---Darren Cann, Mark Halsey and Keith Hackett---clearly
favour a penalty. Only Cann and Halsey explicitly prescribe OFR; Joe Hart
provides the third explicit OFR position in the individual ledger.
\citep{case_bbclive,case_halsey,case_hackett,case_metro} Their statements
therefore support distinct decision questions. None establishes that its
author assessed the preceding Gu\'ehi--Raya contact.

For a fixed set of clear, target-matched judgments, let $q$ be the fraction
disagreeing with the recorded action. An observable \emph{evidence index} is
\begin{equation}
\Sc^{\rm ev}_{\kappa,\eta}(q)=100\pos{q-\eta+\kappa-1}.
\label{eq:case-evidence-index}
\end{equation}
Here $\kappa$ and the downward allowance $\eta$ are declared audit settings.
Without a validated link from $q$ to the actual mistake probability, this
is a numerical evidence profile, not a knowing-error certificate. For
example, the benchmark's former-referee/pundit protocol retains 14 people
on the penalty question: 10 clearly favour a penalty, three are qualified,
and one is unclear. The clear subset gives $q=10/10=1$ and
$\Sc^{\rm ev}_{0.90,0}(1)=90$; neither number establishes certainty that a
penalty was due. Table~\ref{tab:case-counts} additionally retains journalists
and match participants. Comparisons use the same selection rule throughout
(Section~\ref{sec:results}).

To obtain a model-based $h$, additional assumptions must be stated. For the
following calculation only, treat the three former-official opinions as
positive signals about the same $H\mid A$ proposition. Take prior
$\Pr(H=1\mid A,O_0)=1/2$, where $O_0$ includes the no-call but precedes the
three signals. Assume symmetric sensitivity and specificity
$\rho=0.70$, conditional independence given $H,A,O_0$, and no
verdict-dependent publication selection. Bayes' rule then gives
\begin{equation}
h=\frac{0.70^3}{0.70^3+0.30^3}
 =\frac{343}{370}=0.927027\ldots .
\label{eq:case-main-posterior}
\end{equation}
These are declared likelihood assumptions. Distinct names alone do not
validate independence, accuracy or whole-phase coverage.

\subsection{Step 3: compute the exact conditional result}
Now set $u=1$ and assume the actual-knowledge floor
$\Pr(K=1\mid O)\geq\kappa=0.90$ for this official, action and evidence.
Then $e=343/370$. Corollary~\ref{cor:knowledge-given-error} gives the following
exact answer under these assumptions.

\begin{conceptbox}{The late incident: an exact sharp bound, conditional on the inputs}
\[
\boxed{\Sc\in\left[\frac{3060}{37},\frac{3430}{37}\right]
       =[82.7027\ldots,92.7027\ldots]}
\]
\[
\boxed{\Pr(K=1\mid W=1,O)\geq\frac{306}{343}
       =89.2128\ldots\% .}
\]
The value \textbf{82.70} is the lowest compatible incident score under the
stated reviewer, phase and knowledge assumptions. It is not a measured
probability for the match. Every value in the displayed score interval is
compatible with those assumptions; the mathematics does not choose a
single point within it.
\end{conceptbox}

The reason is tangible. A $90\%$ knowledge floor permits at most $10\%$
probability of lacking knowledge. Even allocating all of that probability
to mistakes leaves $92.7027\%-10\%=82.7027\%$ for knowing error. The bound
is attainable: assign probability $0.10$ to unknowing error, $306/370$ to
knowing error, and the remaining $27/370$ to knowledgeable correct action.
This distribution has exactly $90\%$ knowledge and the stipulated mistake
probability. No error--knowledge independence is used.

\subsection{Step 4: test the assumptions and report a match profile}
\begin{figure}[htbp]
\centering
\includegraphics[width=\linewidth]{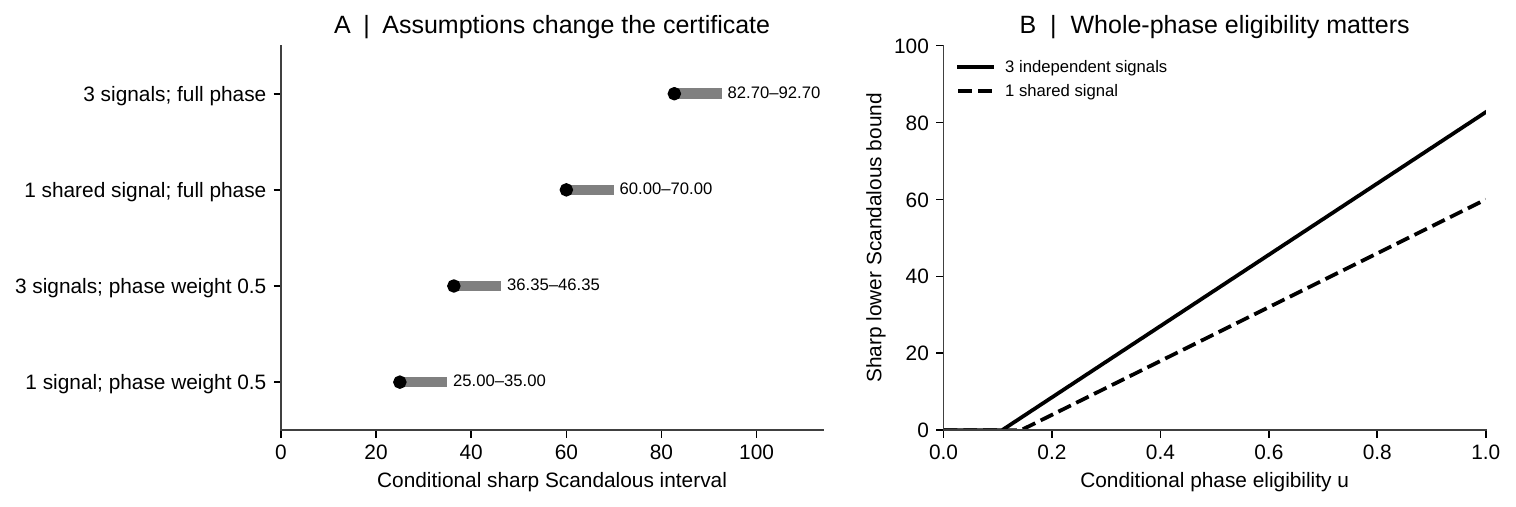}
\caption{How reviewer dependence and phase eligibility change the late-penalty
certificate. All scenarios assume $\rho=0.70$ and an actual-knowledge floor
$\kappa=0.90$. With full phase eligibility, replacing three independent
signals by one shared signal lowers the minimum from $82.7027$ to $60$.
At $u=0.5$, the respective minima are $36.3514$ and $25$.
The intervals are sharp under each specified model; they are not confidence
intervals or estimated match probabilities.}
\label{fig:case-main-sensitivity}
\end{figure}

Figure~\ref{fig:case-main-sensitivity} varies the two modules most directly
challenged by the documentary record. One shared signal replaces three
conditionally independent signals; $u=0.5$ leaves substantial uncertainty
about phase eligibility. These are specified alternative models, not
universal extremes over all dependence structures.

If $u$ is unrestricted, $u=0$ remains possible and no positive penalty-error
certificate follows. If actual knowledge is unrestricted, $K=0$ at every
mistake remains possible. Appointment to an important match establishes
a professional expectation, not the numerical floor $0.90$; a required
standard instead yields the knowing-error--qualification-shortfall relation
in~\eqref{eq:normative}.

For the game, the defensible reported output is the \emph{incident and role
profile} in Table~\ref{tab:case-counts}, the observable evidence indices, and
the explicit conditional late-incident result. This incomplete ledger
cannot identify a full-match knowing-error score. Questions within the
equaliser and final corner overlap, and their scores cannot simply be
summed or treated as independent. Without validated verdict and knowledge
restrictions, the actual late incident retains the unrestricted identified
set $[0,100]$. Appendix~\ref{app:case-conditional-proof} records the model
details. The audit examined one published still; it did not independently
review match video or official audio.

% Generated by the benchmark analysis, with the same source/target protocol.
\IfFileExists{reproducibility/benchmark_results/focal_comparison.tex}{%
\input{reproducibility/benchmark_results/focal_comparison.tex}}{}

\subsection{A second worked case: three appeals, two official roles}
Everton's 2--0 win over Nottingham Forest on 21 April 2024 provides a
compact role check. All three penalty appeals were denied without VAR
intervention. The reported five-member Key Match Incidents (KMI) panel
votes give the evidence profile in Table~\ref{tab:forest-worked}.
\citep{case_forest_times}

\begin{table}[htbp]
\centering\small
\caption{Everton--Forest: reported votes against each official's action and
their evidence indices at $\kappa=0.90,\eta=0$. Counts describe the panel's
judgments; they are not independent measurements of legal truth.
\citep{case_forest_times}}
\label{tab:forest-worked}
\begin{tabularx}{\linewidth}{@{}p{.38in}Lrrrr@{}}
\toprule
Clock & Appeal & $q_{\rm ref}$ & $q_{\rm VAR}$ & Ref. index & VAR index\\
\midrule
24 & Young--Reyna contact & $0/5$ & $0/5$ & 0 & 0\\[.25em]
44 & Young handball & $2/5$ & $0/5$ & 30 & 0\\[.25em]
55 & Young--Hudson-Odoi challenge & $5/5$ & $5/5$ & 90 & 90\\
\bottomrule
\end{tabularx}
\end{table}

The middle row is instructive: two panel members opposed the on-field
no-penalty call, while all five supported VAR's non-intervention. The
final row identifies unanimous disagreement at both stages. Webb's
published explanation supports leaving the first two calls unchanged and
acknowledges that the third should have prompted review.
\citep{case_forest_pl}
The example demonstrates a concrete benefit of the formulation: it
retains the strength and target of disagreement rather than collapsing
three appeals into one match accusation. Its $0$, $30$ and $90$ values are
exact calculations from reported panel judgments at declared settings.
They become statements about knowing error only when the corresponding
verdict-reliability and knowledge modules are justified.

\section{Method: the sharp characterization}
\label{sec:identification}

\subsection{What follows from error and knowledge constraints?}
Scandalous fixes a role-specific decision, assesses its mistake probability,
and states what supports knowledge of the required action. The quantities
$e$, $k$, and $s$ must concern the same role, decision stage, population, and
conditioning information. For an incident selected after a controversial call,
a general qualification rate is not automatically a knowledge floor under that
selection. Once $e>0$ and a justified floor $k\ge\kappa$ are supplied, consider
\begin{equation}
\mathcal P(e,\kappa)
=\{P:\Pr(W=1)=e,\ \Pr(K=1)\ge\kappa\}.
\label{eq:admissible-models}
\end{equation}
The method asks which knowing-error probabilities remain possible across this
entire class, regardless of which predictor or audit procedure supplied $e$.

\begin{corollary}[Sharp knowing-error characterization]
\label{cor:knowledge-given-error}
Under~\eqref{eq:admissible-models}, the sharp intervals are
\begin{gather}
\boxed{\theta\in
\left[\max\left\{0,1-\frac{1-\kappa}{e}\right\},\,1\right]}
\label{eq:knowledge-given-error}\\
\boxed{\Sc\in[100\pos{e+\kappa-1},\,100e].}
\label{eq:conditional-score-interval}
\end{gather}
Every value in either interval is attainable. No independence between error
and knowledge is required. At $e=0$, $\Sc=0$ and $\theta$ is undefined.
\end{corollary}
\begin{proof}
An unknowing mistake requires lack of knowledge, so
\[
e=s+\Pr(W=1,K=0)\le s+1-\kappa.
\]
Combine this with $0\le s\le e$ and divide by $e$ for $\theta$.
For any allowed $t$, assign probabilities $et,e(1-t),1-e,0$ to
$(W,K)=(1,1),(1,0),(0,1),(0,0)$. They sum to one, give
$k=1-e+et\ge\kappa$, and attain $\theta=t$.
\end{proof}

\begin{conceptbox}{How much error can lack of knowledge explain?}
Suppose mistakes occur on $20\%$ of opportunities and actual knowledge is
present on at least $95\%$. Lack of knowledge can account for at most five
percentage points of error. At least fifteen percentage points must therefore
be knowing error:
\[
\theta\ge\frac{20\%-5\%}{20\%}=75\%,\qquad\Sc\in[15,20].
\]
These are illustrative premises. The conclusion is unavoidable while they
hold, and a compatible joint distribution attains the $75\%$ endpoint.
\end{conceptbox}

The lower bound is positive exactly when $e>1-\kappa$. A stronger justified
knowledge floor leaves less error attributable to lack of knowledge.
Appendix~\ref{app:theoretical-foundations} develops the general joint bounds,
measurement conditions, and complete proof chain.

\subsection{When knowledge is a required standard}
A professional requirement need not have been met. With required standard
$\kappa_{\rm req}$ and shortfall $d=\pos{\kappa_{\rm req}-k}$, the sharp statement is
\begin{equation}
\boxed{s+d\ge\pos{e+\kappa_{\rm req}-1}.}
\label{eq:normative}
\end{equation}
Thus a $20\%$ mistake rate and a $95\%$ requirement force at least $15\%$
knowing error plus knowledge shortfall. A direct knowing-error bound needs an
actual-knowledge restriction. The sum in~\eqref{eq:normative} is an
accountability tradeoff, not a probability of a union of events.
Proposition~\ref{prop:normative-frontier} proves sharpness.

\subsection{An exact reported score and its interpretation}
For a documented evidence statistic $q\in[0,1]$ and scenario parameters
$\kappa,\eta\in[0,1]$, define the evidence profile
\begin{equation}
\Sc^{\rm ev}_{\kappa,\eta}(q)=100[q-\eta+\kappa-1]_+.
\label{eq:evidence-index-main}
\end{equation}
For example, $q$ may be a reviewer-opposition fraction under a declared
inclusion and weighting protocol. The profile is exactly computable from
those records and the chosen parameters; without eligible records it is missing.
Its interpretation as a lower bound on $\Sc=100\Pr(WK=1)$ requires
$e\ge[q-\eta]_+$ and actual $k\ge\kappa$ on the same target law.
With only a required standard, it instead bounds $100(s+d)$.
Proposition~\ref{prop:evidence-index} proves both implications.

A raw vote fraction is not automatically a calibrated error probability, and
its reference-error budget must match the reference construction
(Lemma~\ref{lem:random-panel-reference}). An estimated input needs a valid
lower bound for certification. The case study reports its exact evidence
profile with its protocol; comparisons use the same construction and retain
unscored matches as missing. A model-based posterior is another possible
output, with its additional likelihood assumptions given in
Appendix~\ref{app:point-calculation}.

\section{The Scandalous Certification Theorem}
\label{sec:validation}
The sharp characterization gives a mathematical implication. The certification
step connects that implication to valid guarantees from the measurement
modules. Each module reports its target, evidence, scope, and uncertainty.

\subsection{Two measurement interfaces}
\paragraph{Verdicts and reference reliability.}
Let $\widehat T$ be a reference verdict, $Z=\ind\{D\ne\widehat T\}$, and
$z=\Pr(Z=1)$. If its error relative to the required action satisfies
$\Pr(\widehat T\ne T)\le\eta_U$, then $|e-z|\le\eta_U$ because $W=Z$
whenever the reference is correct. Valid bounds $z_L\le z\le z_U$ give
\begin{equation}
e_L=\pos{z_L-\eta_U},\qquad e_U=\min(1,z_U+\eta_U).
\label{eq:validated-error-interface}
\end{equation}
Agreement with another fallible panel does not by itself establish $\eta_U$.
Theorem~\ref{thm:noisy-reference} and Lemma~\ref{lem:reference-transfer}
give the transfer conditions and sharpness constructions.

\paragraph{Knowledge probes and transport.}
Let $p$ be success on matched probes and let $g<1$ bound success without the
defined knowledge. Total probability gives
$p\le k_{\rm probe}+(1-k_{\rm probe})g$.
If $k_{\rm target}\ge k_{\rm probe}-\Delta$, valid bounds
$p\ge p_L$, $g\le g_U<1$, and $0\le\Delta\le\Delta_U$ yield
\begin{equation}
\kappa_L=\left[\frac{p_L-g_U}{1-g_U}-\Delta_U\right]_+,
\qquad 0\le p_L\le1,\quad 0\le g_U<1.
\label{eq:validated-knowledge-interface}
\end{equation}
A binary question does not automatically imply $g=1/2$. The transport
allowance covers differences between testing and the audited decisions,
including role, available views, timing, and difficulty.
Lemma~\ref{lem:knowledge-probe} proves this interface; process evidence offers
another route in Proposition~\ref{prop:process-evidence}.

\subsection{The joint guarantee}
The following theorem allows either interface to be replaced by another valid
measurement procedure. Let $\Pr_{\mathcal D}$ describe repeated datasets under
the validation design; $e$ and $k$ refer to a fixed target population or stratum.

\begin{theorem}[Scandalous Certification Theorem (SCT)]
\label{thm:scandalous-certification}
Suppose the procedure returns $0\le e_L\le e_U\le1$ and $\kappa_L\in[0,1]$
satisfying, for $0\le\alpha\le1$,
\begin{equation}
\Pr_{\mathcal D}\{e_L\le e\le e_U,\ k\ge\kappa_L\}\ge1-\alpha.
\label{eq:sct-coverage}
\end{equation}
Then, with probability at least $1-\alpha$, simultaneously
\begin{align}
\Sc&\in[100\pos{e_L+\kappa_L-1},\,100e_U],\label{eq:sct-score}\\
\theta&\in\left[\max\left\{0,1-\frac{1-\kappa_L}{e_L}\right\},\,1\right]
\quad\text{if }e_L>0.\label{eq:sct-theta}
\end{align}
Each scalar interval is sharp relative to the summarized constraints.
If module guarantees fail with probabilities at most $\alpha_j$, their joint
failure probability is at most $\sum_j\alpha_j$, without requiring independent
module validity events.
\end{theorem}
\begin{proof}[Proof sketch]
On the coverage event, apply Corollary~\ref{cor:knowledge-given-error} and
monotonicity of its lower endpoints. The union bound combines module failure
probabilities. Appendix~\ref{app:sct-composition} proves endpoint attainment
and the full coverage statement.
\end{proof}

With the reference interface, the knowing-error lower bound becomes
\begin{equation}
s\ge\pos{z_L-\eta_U+\kappa_L-1}.
\label{eq:confidence-certificate}
\end{equation}
A stipulated input supports a conditional result. Statistical confidence
requires valid module guarantees, including their sampling, dependence,
selection, and transfer conditions.

\begin{figure}[htbp]
\centering
\includegraphics[width=\linewidth]{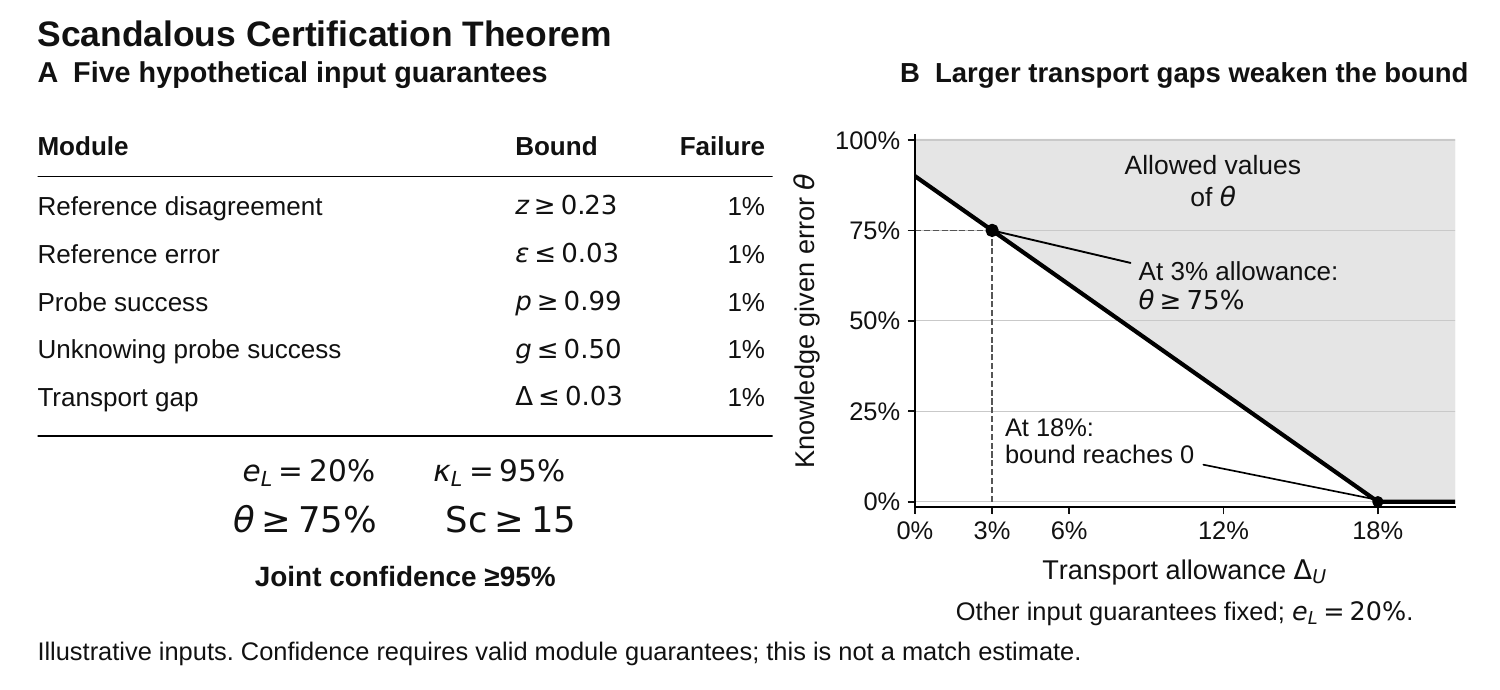}
\caption{A hypothetical SCT certificate. Left: the five module guarantees give
$e_L=20\%$, $\kappa_L=95\%$, $\theta\ge75\%$, and $\Sc\ge15$.
Five valid $1\%$ failure budgets give at least $95\%$ joint confidence.
Right: a larger transport allowance weakens the bound while other inputs stay
fixed. Shading shows compatible parameter values, not a sampling confidence band.}
\label{fig:sct-certificate}
\end{figure}

Figure~\ref{fig:sct-certificate} separates the $75\%$ parameter bound from the
$95\%$ coverage of the hypothetical procedure. The public-record evaluations
assess observable verdict and comparison modules; the synthetic ablations
isolate failures under known constructed populations. Certification of actual
knowledge in live decisions additionally needs the applicable knowledge and
transfer guarantees. Match aggregation, missing coverage, and comparative
rank bounds follow in Appendix~\ref{app:match-comparison}.

\section{Evaluation design}
\label{sec:methods}
The evaluation asks four specific questions: does the verdict module identify
reference disagreements; does the score preserve the correct role and decision
stage; how stable are comparisons across reviewers, references and missing
coverage; and do the certification modules control false conclusions when their
latent targets are known? These questions require different data. We retain
their separate populations and denominators throughout.

\subsection{A complete fixture frame, with measured evidence coverage}
We define the historical superset as every Premier League fixture in the last
three completed seasons, 2023/24--2025/26: 380 per season and 1,140 in total.
The dates and final scores agree for all fixtures between the Openfootball
schedule and a separately maintained Football-Data CSV mirror.
\citep{bench_openfootball,bench_footballmirror} Each season has
20 teams, 380 distinct ordered pairings and 38 appearances per team.
The public decision register, audience archive and detailed cases are joined
to this frame by season, teams and date. Appendix~\ref{app:benchmark-data}
documents the sources and corrections.

\begin{conceptbox}{A complete match list is not a complete decision audit}
Every fixture has a row. A numerical evidence index appears only when the
specified source supplies the required judgments. An empty cell means
\emph{unobserved}, not an error-free match. Knowing-error probabilities require
additional validated inputs and remain separately marked as unidentified.
\end{conceptbox}

The historical register contains reported panel assessments recovered from
contemporary reporting and attributed compilations. It includes categorical
judgments as well as numeric vote splits; a categorical label is never
converted into an invented unanimous vote. The full weekly KMI publication
introduced in 2026/27 is a different source regime. Its 296 published questions
from rounds 1--10 form a separate role-and-stage evaluation rather than being
silently appended to the historical denominator.\citep{kmi_methodology}

\subsection{One transparent index, several separately reported protocols}
For descriptive comparisons we fix the scenario parameters
$\kappa=0.90$ and $\eta=0$ and compute
$\Sc^{\rm ev}(q)=100[q-0.10]_+$, as defined in
Section~\ref{sec:identification}. These settings standardize the arithmetic;
they do not establish 90\% actual knowledge or a perfect reference. The
underlying $q$ and its construction accompany every index.

\paragraph{Reported panel protocol.}
For a numeric five-member assessment, $q$ is the fraction voting that the
specified action or reported VAR outcome was incorrect. These are discussed
panel judgments, not independent accuracy trials. Initial on-field and VAR
outcome scores remain separate. Multiple legal questions from one physical
event first receive equal weight within that event; the available-event
fixture summary then weights events equally. It describes the documented
events, not every opportunity in the match.

\paragraph{Audience protocol.}
We extract all 153 published numeric polls in the preserved 2024/25 article
and 137 in the historical 2025/26 Dutch edition, representing 128 and 116
fixtures respectively.\citep{bench_squawka2425,bench_squawka2526}
If the winning option opposes the final action, $q$ is its percentage divided
by 100; otherwise $q$ is one minus that fraction. The archive is selected by
the publisher, and respondents self-select. Poll denominators and closing
times are unavailable, so we compute descriptive fractions without binomial
confidence intervals. One 2024/25 early-whistle question is flagged separately
from ordinary reviewable final-action questions. The 2025/26 snapshot ends at
round 35; later rounds are missing. No comparable preserved 2023/24 poll
archive is imputed. Available-poll fixture means retain their question counts.

\paragraph{Named expert and pundit protocol.}
Eighteen detailed cases, six per season, are linked to official explanations
and 42 attributed person--target records. The first two season samples comprise
all six cases in one published Mic'd Up episode each; the third comprises six
selected episode cases.\citep{bench_micdup2309,bench_micdup2502}
The primary rule includes former referees and pundits,
uses the final on-field action, counts each named person once per case and
target, and excludes qualified or unclear stances from the strict denominator.
Participants' views are retained for a separate sensitivity analysis. The focal
match uses this same counting rule. Source-family reweighting and retention of
ambiguous opinions test robustness; they do not remove selection bias or
establish independence.

An official explanation is a named reference, not automatically certain
truth. Two cases retain an acceptable range of final actions and are excluded
from binary agreement calculations. Eleven audience polls are manually
cross-referenced to the detailed cases. The opinions precede their associated
Mic'd Up episode, but earlier official acknowledgements existed for some
incidents; temporal ordering does not establish blinding. Agreement with an
official reference is evaluated separately from the opinions that construct
$q$, avoiding circular validation against the same votes.

\subsection{Experimental evidence for the verdict module}
The elite-referee experiment of \citet{spitz2018speed} supplies 5,272 valid
responses from 88 referees to 60 tackle clips. For one referee's target action
$D_{ij}=Y_{ij}$, other reviewers supply
\begin{equation}
q_{ij}=\frac{1}{n_i-1}\sum_{k\ne j}\ind\{Y_{ik}\ne D_{ij}\},
\qquad W^{\rm ref}_{ij}=\ind\{D_{ij}\ne T_i^{\rm ref}\}.
\label{eq:crowdscore}
\end{equation}
The target's own vote is excluded, and a separate human expert reference
evaluates the score. We report AUC for ranking, Brier loss for numerical
probability fit, and capture at a fixed audit budget. Boundary ties receive
label-blind fractional inclusion. Exact finite-pool panel enumeration measures
agreement and abstention as panel size changes. Playback conditions are pooled;
this is a laboratory audit analogue, not a fitted fan model.

The international VAR cohort provides 9,094 paired initial and final decisions
after the original study's reference-agreement exclusions.\citep{spitz2021var}
It evaluates correction, persistence and introduction of reference errors.
Whole-clip and whole-match resampling preserve the corresponding clusters;
whole-referee resampling is a sensitivity analysis. These previously computed
analyses are retained with full methods in Appendix~\ref{app:evaluation-details}
and diagnostics in Appendix~\ref{app:empirical_diagnostics}.

\subsection{Targeted ablations of certification validity}
Real public records do not reveal latent knowledge. To test the mathematical
interfaces without pretending otherwise, we construct four populations with
known $s=0$ and enumerate every possible binomial observation count. Each
baseline uses one valid, one-sided 95\% Clopper--Pearson bound;\citep{clopper1934} all other
restrictions equal the deterministic population truths. Thus 5\% is the entire
failure budget, rather than one of several uncounted budgets.

Each ablation removes one required component: reference-error allowance,
success without knowledge on probes, probe-to-target transport allowance, or
the correct independent sampling unit. The outcome is the exact probability
of reporting a positive knowing-error lower bound when true $s=0$.
Appendix~\ref{app:certification-experiments} gives the joint laws, thresholds,
enumeration and independent numerical checks. These are designed diagnostic
experiments, not estimated misconduct frequencies in football.

\section{Results: case placement, fidelity and module validity}
\label{sec:results}
\suppressfloats[t]
The results support three distinct conclusions. The public benchmark makes
controversial decisions comparable under explicit observation rules. Separate
referee data demonstrate useful verdict-auditing fidelity. Exact diagnostic
experiments show that the complete certificate respects its failure budget
when its inputs are valid, and can fail badly when specific modules are
removed. None of these conclusions requires treating media agreement as
observed knowledge.

\subsection{Coverage of the three-season superset}
The released benchmark contains \textbf{all 1,140 fixtures}, with
\textbf{159 public decision questions} from 158 physical events in 148 matches.
Fifty-eight questions have both reported vote splits; 57 remain in the clean
paired-role comparison after excluding one category/vote conflict. The register
individually identifies \textbf{73 of 74} VAR-process errors in the three
published season summaries. The one unidentified case belongs to 2023/24.
These process-error reports are not a census of every correct and incorrect
decision.\citep{bench_espn2425,bench_bbc2526,bench_espn2324january,bench_espn2324april}

\begin{figure}[htbp]
\centering
\includegraphics[width=\linewidth]{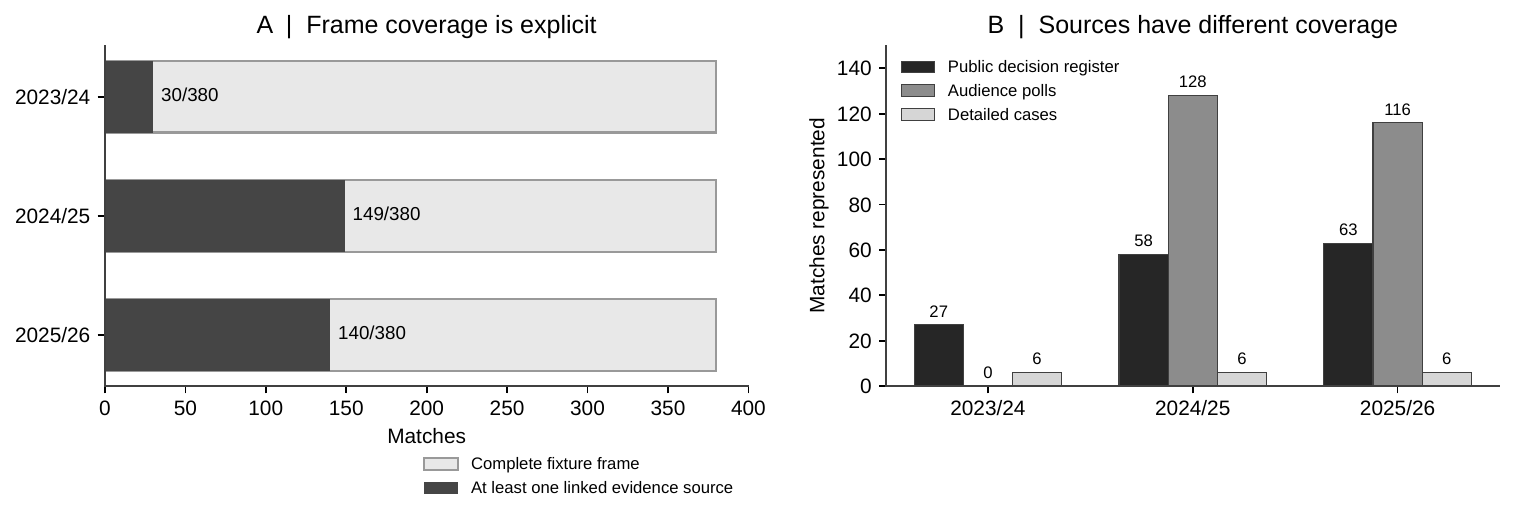}
\caption{The full match universe and its observed evidence layers. Panel A
shows the union of linked public records, polls and detailed cases against all
380 fixtures per season. Panel B keeps each source's coverage separate.
Historical availability changes sharply across seasons; counts do not measure
an underlying change in officiating quality.}
\label{fig:benchmark-coverage}
\end{figure}

The audience layer adds \textbf{290 published polls across 244 fixtures}; the
18 detailed cases add attributed commentary and official explanations.
The union covers \textbf{319 fixtures (28.0\%)}. Evidence is absent from these
retrieved layers for 821 fixtures, and coverage within linked matches is also
incomplete. Table~\ref{tab:full-frame-coverage} and
Figure~\ref{fig:benchmark-coverage} retain those denominators.

\begin{table}[htbp]
\centering\small
\caption{Complete fixture frame and observed source coverage. ``Questions /
fixtures'' and ``polls / fixtures'' use separate units. The union includes the
18 detailed cases and is not the sum of the source columns.}
\label{tab:full-frame-coverage}
\begin{tabularx}{\linewidth}{@{}lrLLr@{}}
\toprule
Season & Fixtures & Public questions / fixtures & Polls / fixtures & Union\\
\midrule
2023/24 & 380 & 32 / 27 & 0 / 0 & 30 \\
2024/25 & 380 & 61 / 58 & 153 / 128 & 149 \\
2025/26 & 380 & 66 / 63 & 137 / 116 & 140 \\
\midrule
Total & 1,140 & 159 / 148 & 290 / 244 & 319\\
\bottomrule
\end{tabularx}

\end{table}

\subsection{Where does the focal Arsenal--City incident stand?}
\begin{figure}[htbp]
\centering
\includegraphics[width=\linewidth]{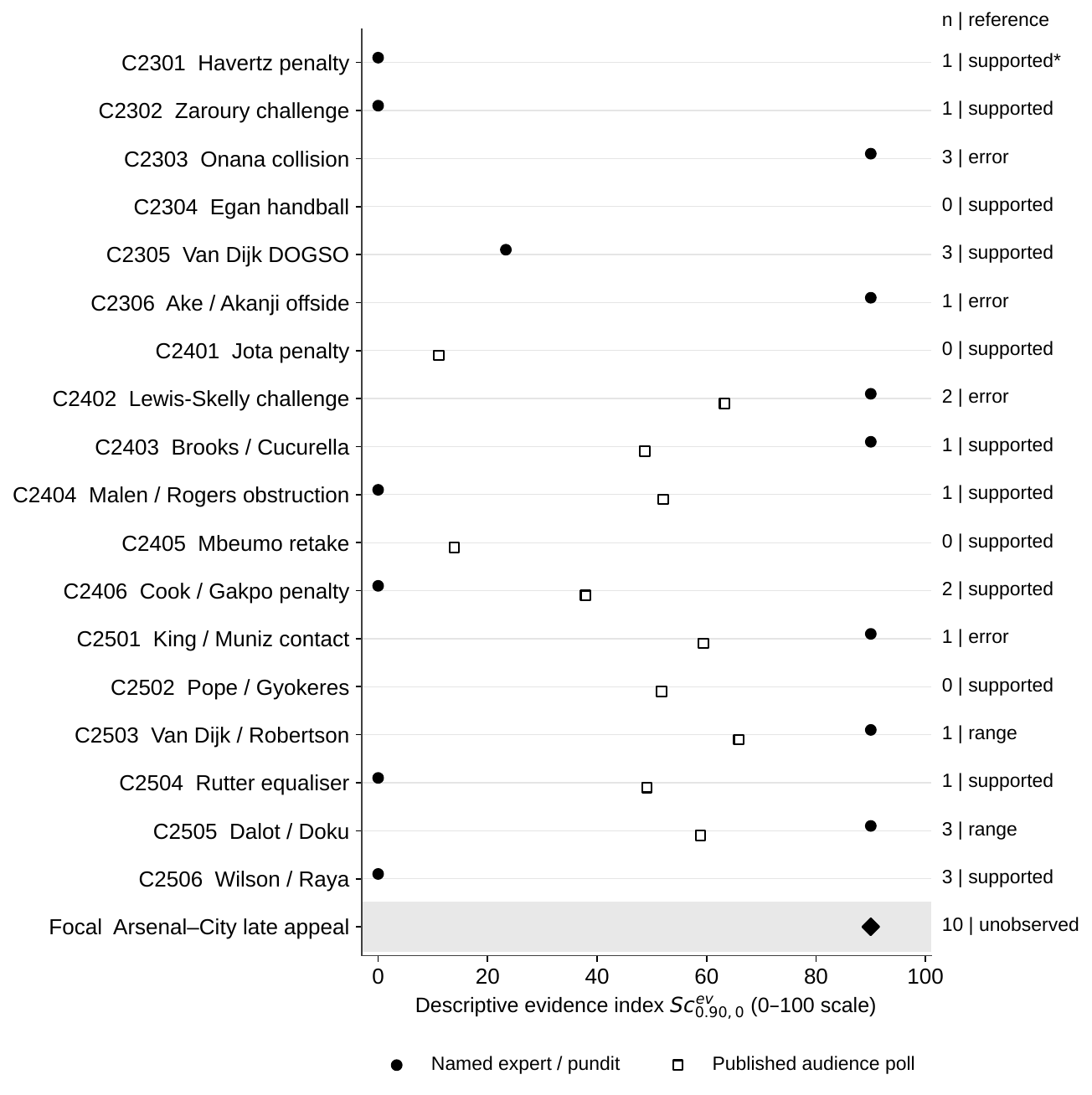}
\caption{Comparison under the same descriptive index formula and declared
reviewer-class rule. Filled circles are strict named expert/pundit views;
open squares are separately recorded audience polls. Blank markers mean no
eligible observation. ``Range'' means the official explanation does not supply
a unique binary final-action reference. The focal diamond is outside the
three-season frame and has no retrospective adjudication in the snapshot.
The asterisk at C2301 flags a separate institutional disagreement about
\emph{VAR intervention}, not a reversed final-action label. Source identities,
match dates and all values are retained in the comparison ledger.}
\label{fig:benchmark-cases}
\end{figure}

The strict named-expert/pundit protocol gives the late penalty question
\textbf{$q=10/10=1$ and $\Sc^{\rm ev}_{0.90,0}=90$}.
Fourteen of the 18 historical cases have at least one eligible strict view.
The focal incident is \textbf{joint highest with seven of those 14 cases};
there are eight tied cases after adding the focal one. It is therefore a
high-disagreement case in this documented comparison, without being uniquely
extreme. Figure~\ref{fig:benchmark-cases} shows every case, its reviewer count,
the available audience index, and the institutional reference status.

The seven historical ties include the Onana collision, the Ake/Akanji offside
question, Lewis-Skelly's dismissal, Brooks' contact on Cucurella, King's
disallowed goal, Van Dijk's 2025 header and Dalot's challenge on Doku. Their
strict denominators range from one to three named people. Equal index values
therefore describe unanimity among the selected clear opinions, not equal
amounts of independent evidence.

Keeping all 14 named expert/pundit positions, including three qualified and
one unclear response, gives a simple ambiguity envelope
$q\in[10/14,1]$ and $\Sc^{\rm ev}\in[61.43,90]$ if their unresolved binary
positions are unrestricted. This is not a sampling confidence interval.
It shows exactly how excluding ambiguous reactions affects the apparent
unanimity. The assumption-conditional knowing-error interval
$[82.70,92.70]$ in Section~\ref{sec:case-study} answers a different question:
it follows from a specified likelihood and knowledge floor, rather than from
substituting an opinion fraction for an error probability.

\subsection{Cross-view fidelity and the effect of preserving ambiguity}
Among 14 historical cases with strict expert/pundit opinions, two have an
acceptable-range institutional reference. On the remaining 12, the strict
majority agrees with the published final-action assessment in
\textbf{11 of 12 cases}. The exception is Brooks--Cucurella: Merson's clear
red-card preference supplies the strict view, while Gallagher's qualified
support for yellow is excluded. Including that qualified view produces a tie,
so the method abstains instead of manufacturing agreement. The original
12-case comparison then has 11 agreements and one abstention.

The 11 matched audience polls include the same two range cases. Of the nine
with determinate references, \textbf{five audience majorities agree}.
These denominators differ from the expert comparison. On the six determinate
cases with both sources, agreement is \textbf{5/6 for the named expert/pundit
majority and 3/6 for the audience majority}. These are small, selected,
partly dependent comparisons; they demonstrate observable cross-view checks,
not a general estimate that professional commentary is more accurate than
public judgment.

Two cases show why abstention is a substantive result. Webb's discussion of
Van Dijk's disallowed 2025 header accepts a reasonable interpretation, and his
Dalot--Doku discussion permits either initial card within the review threshold.
\citep{bench_webb_vandijk,bench_webb_dalot}
Forcing both into ``wrong final decision'' merely because the retrieved
commentators disagree would validate the index against its own input.
The separate institutional view is retained as a range instead.

Reference identity also matters. Webb endorsed the Havertz penalty overturn
in September 2023; the reported KMI assessment opposed that intervention.
\citep{bench_micdup2309,bench_espn2324january} This disagreement concerns the
intervention threshold. It does not justify changing the final-action label
without an explicit substantive judgment. The benchmark preserves the conflict
rather than selecting whichever reference makes the score look better.

\subsection{Coverage, role and source ablations change the interpretation}
The two audience archives have mean question-level evidence indices of
\textbf{38.83} and \textbf{40.27}, based on 153 and 137 selected polls.
Their majorities oppose the final action in 66/153 and 73/137 cases,
respectively, with one exact tie in 2024/25. These figures describe the
publisher's selected questions. Figure~\ref{fig:benchmark-distributions} in
Appendix~\ref{app:benchmark-results} shows the full distributions separately
from panel-based values.

A coverage ablation exposes a large denominator effect. The equally weighted
available-poll fixture mean is \textbf{39.01} across 244 observed matches.
Replacing every other fixture with zero would report \textbf{8.35} across
1,140 matches. Under the index's $[0,90]$ range and the assumption that the
same protocol could be applied to the missing fixtures, the sharp full-frame
mean envelope is instead \textbf{$[8.35,79.09]$}.
The zero-filled value is its most optimistic endpoint, not an identified
league average. This calculation concerns the observable index; the latent
Scandalous score has its own $[0,100]$ range.

Role ablation is equally consequential. In the separate 296-row official
KMI docket, 47 VAR-applicable questions oppose the original on-field action
by majority. Seventeen were not overturned; \textbf{12 of those 17 (70.6\%)}
have a supported VAR outcome. A rule that assigned every uncorrected on-field
error to VAR would misattribute those 12 source assessments. The retained
paired breakdown is 29 supported overturns, one opposed overturn, 12 supported
non-overturns and five opposed non-overturns. Figure~\ref{fig:kmi} in the
appendix displays the full comparison. These are panel judgments of duties,
not measurements of what the officials knew.

\subsection{Verdict evidence has measurable audit value}
The laboratory referee data provide a larger test with a separately
constructed reference. Across 5,272 held-out-target ratings, disagreement
achieves \textbf{AUC 0.8322} (95\% whole-clip interval 0.7330--0.9216).
At a 10\% audit budget, it captures \textbf{24.76\%} of reference errors,
with \textbf{94.69\%} precision. Random review captures 10\% in expectation.
These results establish useful ranking within this experiment; the score's
probability interpretation still needs calibration.

\begin{table}[htbp]
\centering\small
\caption{Retained experimental comparisons for observable modules. The rows
have different estimands and should not be pooled. Full uncertainty and
calibration results appear in Appendix~\ref{app:empirical_diagnostics}.}
\label{tab:primary_empirical}
\begin{tabularx}{\linewidth}{@{}Lrr@{}}
\toprule
Comparison and metric & Comparator & Result\\
\midrule
Disagreement vs. constant: AUC & 0.5000 & 0.8322\\
Disagreement vs. best constant: Brier loss & 0.23617 & 0.16185\\
Ranked vs. random 10\% audit: error capture & 10.00\% & 24.76\%\\
Full panel vs. one random rater: agreement & 61.77\% & 75.00\%\\
Final vs. initial paired VAR decision: error & 7.8953\% & 1.6714\%\\
\bottomrule
\end{tabularx}
\end{table}

Panel size offers a targeted fidelity check. The full panel agrees with the
reference on 45 of 60 clips, a gain of 13.23 percentage points over one random
valid rating under equal-clip weighting (95\% whole-clip interval 5.62--20.78).
Yet 76 of 88 referees choose yellow on one clip whose reference is red.
Aggregation helps on average without making shared agreement infallible.
Exploratory held-out-clip recalibration changes Brier loss only from 0.16185
to 0.16021, lowers AUC to 0.81673, and has a Brier-gain interval including zero.
We retain the raw ranking rule rather than claim a validated probability
estimator from that small improvement.

The paired VAR cohort contains 577 corrected, 141 persistent and 11 introduced
reference errors among 9,094 decisions. The paired error reduction is 6.2239
percentage points (95\% whole-match interval 5.6911--6.7701).
These transitions demonstrate the importance of decision stage, not a
randomized causal effect or a knowledge label.

\subsection{Exact ablations establish why each certification module is needed}
\begin{figure}[htbp]
\centering
\includegraphics[width=\linewidth]{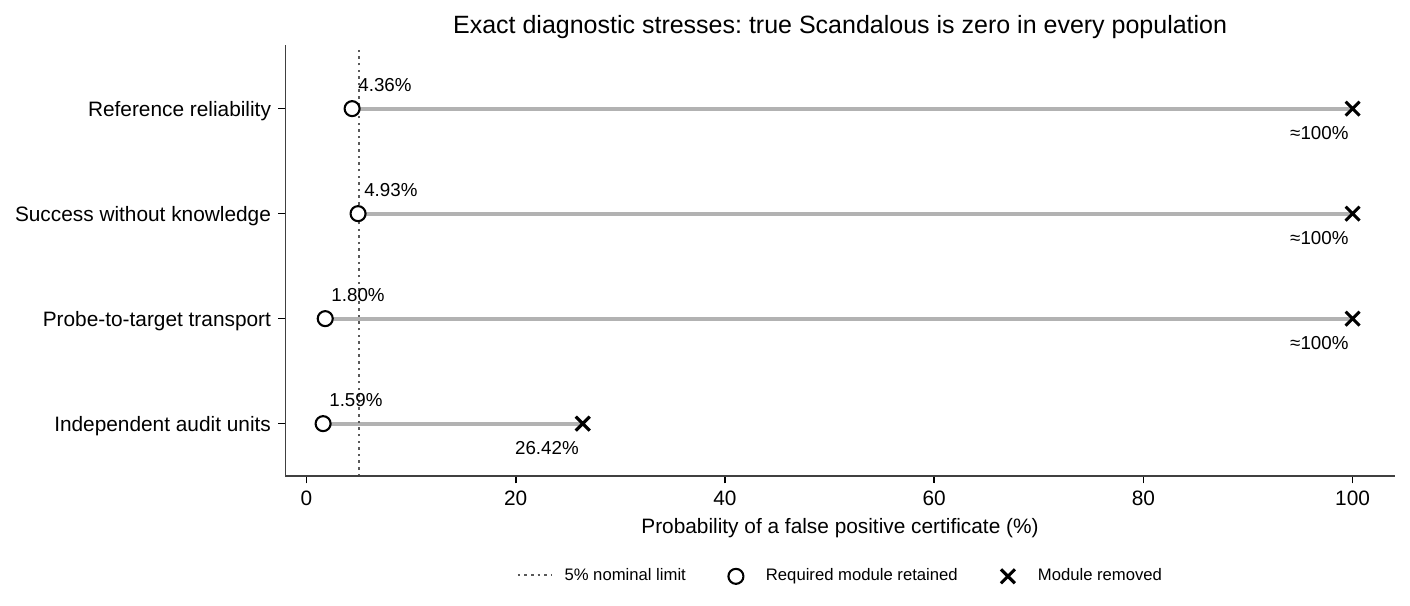}
\caption{Targeted module ablations under known null populations. Open circles
retain the required module; crosses remove only the indicated component.
The dotted line is the full 5\% nominal failure budget. Probabilities are exact
finite-binomial sums, not Monte Carlo estimates; values near one are rounded.
These checks concern conditional certification validity, not measured intent
in Premier League matches.}
\label{fig:certification-ablations}
\end{figure}

Figure~\ref{fig:certification-ablations} reports four constructed diagnostic
experiments. Every population has true Scandalous zero. The valid procedures
produce false positive certificates with probabilities \textbf{4.36\%, 4.93\%,
1.80\% and 1.59\%}, all below their complete 5\% failure budget.
Removing reference reliability, probe-validity or transport allowances makes
the corresponding false-certificate probability approximately 100\%.
Treating ten identical records per independent unit as new independent data
raises it from \textbf{1.59\% to 26.42\%}.

The first three ablations preserve the original confidence bound on the
observable input. They fail because the bridge from that observation to error
or knowledge is wrong. The fourth fails because the supposed sampling model
is wrong. Accurate probability arithmetic cannot repair either defect.
Conversely, the retained-module results verify the theorem's predicted
coverage under four explicit constructions. Appendix~\ref{app:certification-experiments}
records every configuration, exact threshold and numerical check.

\begin{conceptbox}{What the results establish together}
\textbf{Theoretical soundness:} the sharp identified set and the certification
implication are proved, including attainability and confidence composition.

\textbf{Observable empirical fidelity:} separate reviewer data support audit
prioritisation; public match records expose role, stage, reference and
coverage effects that a useful implementation must preserve.

\textbf{End-to-end knowledge validation:} the present public datasets do not
supply it. The exact stresses verify the procedure under known assumptions;
a real-match knowing-error certificate still needs measured knowledge and
reference guarantees for that target.
\end{conceptbox}

\subsection{What a sufficiently large audit can detect}
\label{sec:power-results}
The final evaluation is a \emph{hypothetical design calculation}, separate from the observed football results. Under the joint assumptions of no knowing error, an actual-knowledge floor $\kappa$, and reference error at most $\eta$, reference disagreement cannot exceed $p_0=\min\{1,1-\kappa+\eta\}$. Section~\ref{sec:conditional-power} gives the exact test for independent, identically distributed opportunities.

For the illustrative inputs $\kappa=99\%$ and a perfect reference, $p_0=1\%$. At a nominal 5\% level and $n=1000$, the critical count is 16 disagreements; the exact power is \textbf{84.61\%} when the alternative disagreement rate is 2\%. If the allowed reference error rises to 1\%, however, the null ceiling also reaches 2\%. That disagreement rate is then compatible with the null, and rejection remains at most 5\% regardless of sample size. More observations cannot resolve uncertainty that the allowed error budgets already accommodate.

Appendix~\ref{app:power-design} gives the full power table, exact curves and knowledge/reference sensitivity calculations. These are conditional properties of a specified audit design. They are not measured detection rates for intentional misconduct, and the football datasets do not establish the assumed knowledge floor or reference-error budget.

\section{Discussion}
\label{sec:discussion}
\subsection{What the characterization adds}
Scandalous asks how much error can still be explained by the permitted lack
of knowledge. Its sharp bound describes the entire compatible set, and the
Scandalous Certification Theorem states when uncertainty in measured inputs
preserves that guarantee. This supplies a technical accountability framework:
the result can be traced to a particular target, reference, knowledge claim,
transport assumption and confidence budget.

A zero lower endpoint means the supplied restrictions still permit all error
to be unknowing. It is not a zero estimate. A positive endpoint means every
compatible model has at least that much knowing error. A professional
requirement alone gives a different but useful conclusion: some combination
of knowing error and failure to meet the knowledge requirement is unavoidable.
It does not turn an appointment into measured actual knowledge.

The distinction from a generic predictor is thus precise. A predictor can
supply the error component, while this framework characterizes the latent
joint event and the conditional knowledge share under explicit restrictions.
The underlying probability bounds are classical. The contribution is their
role-specific formulation, the measurement interfaces, uncertainty composition,
and reporting protocol. A common knowledge adjustment is nondecreasing in the
error input; it cannot create new ranking information beyond that input.
Independent knowledge evidence adds inferential meaning, not an automatic
improvement in AUC.

\subsection{What the expanded evaluation supports}
The focal match teaches the full chain from a documented action to an exact
conditional calculation, while its contrary phase interpretation exposes a
missing premise. The historical benchmark then places its public-evidence
profile among other cases without using incompatible polls or panel votes to
manufacture a league percentile. The complete fixture frame makes missingness
visible; the large zero-imputation effect shows why that choice matters.

The strongest direct performance evidence concerns verdict auditing: useful
ranking, increased audit yield and improved finite-pool reference agreement.
Public match records add complementary evidence about role attribution,
reference ambiguity, publication selection and changes after review. Exact
null experiments isolate four ways a numerically correct calculation can lose
its guarantee. These analyses jointly support the framework's theoretical
soundness and observable module fidelity. They leave empirical validation of
actual knowledge as a separate research task.

\begin{table}[htbp]
\centering\small
\caption{How to read the different reported numbers.}
\label{tab:uncertainty-interpretation}
\begin{tabularx}{\linewidth}{@{}p{.27\linewidth}L@{}}
\toprule
Reported object & Interpretation\\
\midrule
Evidence index & Exact arithmetic from a specified observation protocol and
scenario settings; a latent interpretation requires validated bridges.\\[.35em]
Sharp identification interval & All compatible target probabilities under the
stated constraints; no sampling confidence is implied by sharpness.\\[.35em]
SCT certificate & A bound with coverage inherited from valid module guarantees
and their combined failure budget.\\[.35em]
Cluster bootstrap interval & Variability under the stated resampling scheme;
not an allowance for all reference or knowledge errors.\\[.35em]
Exact stress probability & Failure probability under a fully specified
constructed population; not a measured football misconduct rate.\\
\bottomrule
\end{tabularx}
\end{table}

\subsection{A prospective study built around the theorem}
A decisive next study should sample a prespecified class of decisions before
seeing their controversy level. Reviewers should record verdicts, confidence
and abstentions before discussion, with stable identifiers and viewing
conditions. A separate adjudication procedure should preserve genuine rule
ambiguity and acceptable action sets. Held-out matches and reviewers are
needed when the intended deployment changes both populations.

Knowledge measurement should address the action required of that official at
that time. Matched probes need a bound on success without knowledge and an
explicit transfer allowance to live decisions. Contemporaneous process
records provide another possible route, provided the claimed implication
from a recorded signal to knowledge has a defensible false-positive budget
(Appendix~\ref{app:process-evidence}). Access to footage, a credential or a
prestigious appointment is informative context, but cannot silently replace
those measurement conditions.

The study should publish the complete opportunity frame, missingness,
reference disagreements, module calibration results and prespecified failure
budgets. Repeated monitoring should use the valid sequential methods in
Appendix~\ref{app:testing-proof}. A full empirical claim should report the
interval and the evidence supporting each premise, alongside its conditional
sensitivity alternatives.

\section{Conclusion}
The central result is a sharp characterization of knowledge conditional on
mistake, coupled to a modular certification theorem. The revised case study
shows the exact calculation and its limits; the three-season benchmark
establishes transparent comparative evidence; and targeted ablations explain
why each measurement component matters. The current data support useful
verdict auditing and conditional certification validity. A measured
knowing-error conclusion for a real match requires the same care in validating
knowledge that the framework already requires for verdicts and references.

\section*{Data, code, and manuscript provenance}
This study is a secondary analysis of publicly accessible research data and official reports. No new participants were recruited. The original investigators and data custodians are credited in the references and source manifests. The accompanying project includes derived tables, analysis scripts, precomputed vector figures, retrieval URLs, and checksums. Original video assets, research workbooks, and complete panel narratives are not redistributed. The graphical overview uses an AI-generated illustrative pitch scene with separately typeset mathematical labels; it is not match evidence or a reconstruction of incident geometry. Public availability is not represented as an unrestricted license for every source asset. Manuscript preparation and computational assistance used OpenAI's ChatGPT; the draft and its claims remain subject to author review. No new ethics approval, institutional endorsement, or conflict-of-interest declaration is inferred from the original studies.

\clearpage
\bibliographystyle{unsrtnat}
\bibliography{references}
\clearpage
\appendix
% Include this file after \appendix; it replaces model_details and theory_appendix.
\section{Theoretical foundations and certification}
\label{app:theoretical-foundations}
\label{app:model-details}
\label{app:proofs}
\suppressfloats[t]
This appendix develops the framework in the order needed to use it. We first
fix the decision target and show why verdict observations alone cannot identify
knowing error. Joint-probability bounds then give the sharp characterization.
Reference and knowledge measurements supply its inputs; simultaneous coverage
combines them into the Scandalous Certification Theorem. Finally, we distinguish
exact model calculations from certified inference, derive match-comparison
bounds, and state the assumptions needed for statistical testing. Each proof
appears immediately after its result.

\begin{table}[htbp]
\centering\small
\caption{The proof chain behind the main framework.}
\label{tab:theory-roadmap}
\begin{tabularx}{\linewidth}{@{}p{.23\linewidth}L@{}}
\toprule
Step & Mathematical question and result\\
\midrule
Define the target & What do verdict observations identify about $K$?
Proposition~\ref{prop:nonidentification}.\\
Sharp characterization & Which $s$ and $\theta$ satisfy the marginal constraints?
Theorem~\ref{thm:qualification} and Corollary~\ref{cor:knowledge-given-error}.\\
Measurement & How do reference error, probes, and process evidence constrain
$e$ and $k$? Theorem~\ref{thm:noisy-reference}, Lemma~\ref{lem:knowledge-probe},
and Proposition~\ref{prop:process-evidence}.\\
Certification & How do valid input guarantees compose?
Theorem~\ref{thm:scandalous-certification}, proved in
Subsection~\ref{app:sct-composition}.\\
Comparison & What does a match score or a league rank mean under incomplete
coverage? Propositions~\ref{prop:match-aggregation}--\ref{prop:missing-frame}.\\
Testing & When is a rejection probability controlled?
Theorem~\ref{thm:exact-test} and Propositions~\ref{prop:conditional-domination}
and~\ref{prop:anytime}.\\
\bottomrule
\end{tabularx}
\end{table}

\subsection{Fix the target before interpreting observations}
\label{app:target-identification}
Fix the official, role, required action, decision time, and conditioning
information described in Section~\ref{sec:framework}. Under that common law,
write $e=\Pr(W=1)$, $k=\Pr(K=1)$, and $s=\Pr(W=1,K=1)$.
These may be population probabilities or probabilities conditional on one
incident's evidence; all inputs must use the same interpretation. The action
must be under the official's authority and control. A failure of communication,
a mistaken procedural state, and a knowingly incorrect chosen action are
separate hypotheses under this definition. A reference or reviewer judgment
is an observation about the target; it is not automatically the target itself.

The following result explains why a numerical knowledge restriction is a
substantive part of the framework, even if the verdict were known perfectly.

\begin{proposition}[Nonidentification without a knowledge measurement]
\label{prop:nonidentification}
Even if the true actions $T$ were observed without error, the joint distribution
of actions, verdicts, and reviewer responses does not identify $s$ without a
restriction connecting those observations to $K$. Holding that observable
distribution fixed, every $s\in[0,e]$ is compatible with some latent knowledge
distribution. An independently justified floor $k\geq\kappa$ restricts this set
to~\eqref{eq:knowledge-floor}, but generally does not reduce it to one point.
\end{proposition}

\begin{proof}[Proof of Proposition~\ref{prop:nonidentification}]
Fix any distribution of all observable quantities and even grant observation
of $T$, hence of $W$. If $e>0$, choose any $s\in[0,e]$, let
$K\mid W=1$ be Bernoulli with success probability $s/e$, and set $K=1$ on
$W=0$. This changes no observable distribution while giving
$\Pr(WK=1)=s$ and $k=1-e+s$. If $e=0$, necessarily $s=0$.
When a floor $k\geq\kappa$ is imposed, this construction admits exactly
$s\geq\pos{e+\kappa-1}$; Theorem~\ref{thm:qualification} excludes all smaller
values. Additional reviewer responses do not remove this equivalence unless
a measurement restriction links them to the official's knowledge state;
empirical validation of that restriction is a separate question.
\end{proof}

Nonidentification from observations alone does not prohibit a conditional
point score. A specified model supplies the additional restrictions;
the distinction is between a result conditional on those restrictions and
an empirically validated measurement of knowing error.

The conditioning requirement is substantive. Suppose $\Pr(K=1\mid Q)=0.99$,
$T=1$ on every opportunity, knowledgeable officials always choose $D=1$, and
the remaining officials choose $D=0$. Then $s=0$, yet after selecting a no-call,
$\Pr(T=1\mid D=0,Q)=1$ and $\Pr(K=1\mid D=0,Q)=0$.
A pre-decision qualification prior cannot be substituted for either
$k=\Pr(K=1\mid\mathcal E)$ or $\theta=\Pr(K=1\mid W=1,\mathcal E)$ after
selection on the observed decision. Incident-posterior bounds require both
the error probability and the knowledge floor on the same evidence.

\subsection{From marginal constraints to the sharp characterization}
\label{app:sharp-characterization}
The preceding equivalence is broken by an explicit restriction on knowledge.
The complete joint table makes the resulting identified set transparent.
All probabilities and error allowances below lie in $[0,1]$.

\begin{theorem}[Sharp qualification bounds]
\label{thm:qualification}
For known marginals $e$ and $k$,
\begin{equation}
\pos{e+k-1}\leq s\leq\min(e,k).
\label{eq:frechet}
\end{equation}
If only $k\geq\kappa$ is known, the sharp identified interval is
\begin{equation}
s\in[\pos{e+\kappa-1},\,e].
\label{eq:knowledge-floor}
\end{equation}
No independence of $W$ and $K$ is assumed.
\end{theorem}

\begin{proof}
The full joint table of $W$ and $K$ is
\[
\begin{array}{c|cc}
 & K=1 & K=0\\\hline
W=1&s&e-s\\
W=0&k-s&1-e-k+s.
\end{array}
\]
Its entries are nonnegative if and only if
$\max(0,e+k-1)\leq s\leq\min(e,k)$.
Every such table is a valid probability distribution, proving both bounds
and sharpness in~\eqref{eq:frechet}.
If $k\geq\kappa$, the lower bound is minimized at $k=\kappa$, while $s=e$
is attained by setting $k=1$.
All intermediate values are attainable: for any
$s\in[\pos{e+\kappa-1},e]$, take $k=1-e+s$ and use the table above.
Thus $\min(e,\kappa)$ would be an invalid upper endpoint when $\kappa$ is
only a lower bound.
\end{proof}

\subsubsection{Knowledge conditional on a mistake}
\label{app:conditional-knowledge-proof}
For $e>0$, the identity $s=e\theta$ converts the preceding joint-event bound
into the main conditional-knowledge result. The construction below establishes
attainability as well as the inequality.

\begin{proof}[Proof of sharpness in Corollary~\ref{cor:knowledge-given-error}]
The lower and upper bounds follow from the argument in the main text.
To show every value is attainable, fix any
\[
t\in\left[\max\left\{0,1-\frac{1-\kappa}{e}\right\},1\right]
\]
and assign the following conditional probabilities:
\[
\begin{array}{c|cc}
 & K=1 & K=0\\\hline
W=1&et&e(1-t)\\
W=0&1-e&0.
\end{array}
\]
All entries are nonnegative and sum to one. They give
$\Pr(W=1\mid\mathcal E)=e$,
$k=1-e+et\geq\kappa$, and
$\Pr(K=1\mid W=1,\mathcal E)=t$.
In particular, $t=1$ attains the upper endpoint with $k=1$.
Multiplication by $100e$ attains every score in
\eqref{eq:conditional-score-interval}. The construction is compatible with
binary decision targets: take $D=0$ and $T=W$.

For completeness, if $k$ is known exactly rather than only lower bounded,
division of the conditional version of~\eqref{eq:frechet} by $e>0$ gives
the sharper interval
\[
\theta\in\left[\frac{\pos{e+k-1}}{e},\,\min\left\{1,\frac{k}{e}\right\}\right].
\]
The joint table in the proof of Theorem~\ref{thm:qualification}
attains every value. When $e=0$, $s=0$ and the conditioning event $W=1$
has probability zero, so no value of $\theta$ is identified or needed.
\end{proof}

\begin{figure}[htbp]
\centering
\includegraphics[width=\linewidth]{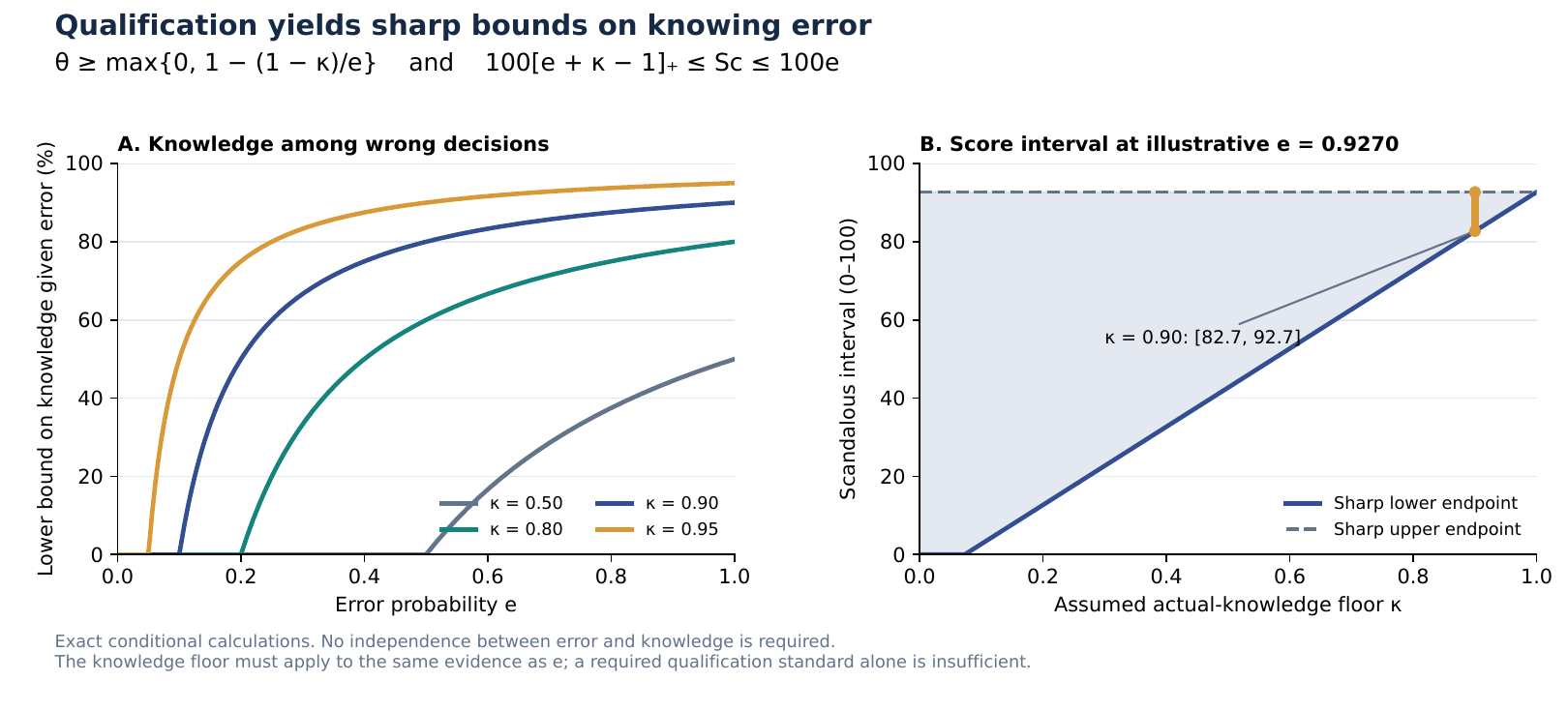}
\caption{Exact conditional bounds. Left: the sharp lower bound on knowledge
given error as the stipulated mistake probability $e$ varies for several
actual-knowledge floors $\kappa$. Right: the sharp Scandalous interval as
$\kappa$ varies at the illustrative fixed value $e=0.927027$. The curves
visualize Corollary~\ref{cor:knowledge-given-error}; they do not estimate either
input from a match. All inputs must share the same role, decision stage, and
conditioning evidence.}
\label{fig:knowledge-given-error}
\end{figure}

\subsection{A professional requirement gives an accountability frontier}
\label{app:normative-standard}
An actual-knowledge floor and a required professional standard answer different
questions. The former restricts $k$ directly. The latter permits a shortfall
$d=[\kappa_{\rm req}-k]_+$ and constrains the combination of knowing error
and that shortfall.

\begin{proposition}[Sharp frontier under a required standard]
\label{prop:normative-frontier}
For a required standard $\kappa_{\rm req}\in[0,1]$,
\[
s+[\kappa_{\rm req}-k]_+\ge[e+\kappa_{\rm req}-1]_+.
\]
The lower bound is sharp. When its right side is positive, every allocation
between knowing error and shortfall along the lower frontier is attainable.
The sum is an accountability quantity, not a probability of a union of events.
\end{proposition}

\begin{proof}
For the normative result, put $u=\Pr(W=1,K=0)$. Then $e=s+u$ and
$u\leq1-k$, whence
\[
e+\kappa_{\rm req}-1\leq s+\kappa_{\rm req}-k
\leq s+\pos{\kappa_{\rm req}-k}.
\]
Taking the positive part is valid because the right side is nonnegative.
For sharpness, let $c=e+\kappa_{\rm req}-1>0$. For each $s\in[0,c]$, assign
probabilities $s,e-s,1-e,0$ to the cells $(1,1),(1,0),(0,1),(0,0)$,
respectively. Then $k=1-e+s$ and
$\pos{\kappa_{\rm req}-k}=c-s$, attaining equality throughout the frontier.
When $c\leq0$, set $s=0$ and $k=\kappa_{\rm req}$ in the joint table.
Both knowing error and knowledge shortfall are zero, again attaining the bound.
\end{proof}

\subsection{Verdict evidence: reference uncertainty and calibration}
\label{app:calibration}
\label{app:verdict-measurement}
The characterization needs the probability of an incorrect required action.
Public audits ordinarily observe disagreement with a reference instead.
The next result transfers such disagreement through an explicit reference-error
allowance, while preserving the distinction between actual and required knowledge.

Let $\widehat T$ denote a reference verdict, which may be supplied by a crowd
or an expert panel, and define
\begin{equation}
Z=\mathbf 1\{D\ne\widehat T\},\qquad z=\Pr(Z=1),\qquad
\epsilon=\Pr(\widehat T\ne T)\leq\eta.
\label{eq:reference-variables}
\end{equation}
The budget $\eta$ must concern reference correctness relative to $T$ in the
target population, not merely agreement with another unvalidated panel.
For an incident-posterior application, every probability and budget in this
subsection must instead hold conditional on the same $\mathcal E$; a marginal
calibration guarantee does not automatically survive that conditioning.

\begin{theorem}[Sharp bounds with reference uncertainty]
\label{thm:noisy-reference}
Under~\eqref{eq:reference-variables}, $|z-e|\leq\eta$.
If $k\geq\kappa$, the sharp identified interval based only on $z$, $\eta$, and
$\kappa$ is
\begin{equation}
s\in\left[\pos{z-\eta+\kappa-1},\ \min(1,z+\eta)\right].
\label{eq:noisy-interval}
\end{equation}
For a normative knowledge standard, the sharp lower bound becomes
\begin{equation}
s+\pos{\kappa_{\rm req}-k}
\geq\pos{z-\eta+\kappa_{\rm req}-1}.
\label{eq:noisy-normative}
\end{equation}
These statements allow arbitrary dependence between reference error,
official error, and knowledge.
\end{theorem}

\begin{proof}[Proof of Theorem~\ref{thm:noisy-reference}]
Let $E=\mathbf1\{\widehat T\ne T\}$. Whenever $E=0$, the two error indicators
$W=\mathbf1\{D\ne T\}$ and $Z=\mathbf1\{D\ne\widehat T\}$ coincide.
Consequently $|W-Z|\leq E$ pointwise and
$|e-z|\leq\mathbb E|W-Z|\leq\epsilon\leq\eta$.
Substitution of $e\geq\max(0,z-\eta)$ into
Theorem~\ref{thm:qualification} and Proposition~\ref{prop:normative-frontier} prove the lower bounds; the upper bound
follows from $s\leq e\leq\min(1,z+\eta)$.

The endpoints are attainable using binary actions, so the claim does not
rely on asymptotics. Fix $D=0$, set $T=W$ and $\widehat T=Z$, and write
$e_-=\max(0,z-\eta)$. Couple $W$ and $Z$ so that $W\leq Z$,
$\Pr(W=1)=e_-$, and $\Pr(Z=1)=z$. The reference error is then
$z-e_-\leq\eta$. Choose the sharp lower-endpoint joint distribution of $W,K$
from Theorem~\ref{thm:qualification}; it can be combined with the prescribed
$W,Z$ distribution by drawing $K$ conditionally on $W$. This attains
$\pos{z-\eta+\kappa-1}$.
For the upper endpoint, write $e_+=\min(1,z+\eta)$, couple $Z\leq W$ with
these marginals, and set $K=1$ everywhere. Then the reference error is
$e_+-z\leq\eta$ and $s=e_+$. Mixtures of the endpoint models preserve $z$,
the reference-error budget, and the knowledge floor and attain every
intermediate $s$. Finally, combine the first coupling with the normative
frontier construction in Proposition~\ref{prop:normative-frontier} to establish sharpness of
\eqref{eq:noisy-normative}.
\end{proof}

The argument applies to categorical actions as well, since only the implication
$\widehat T=T\Rightarrow W=Z$ is needed. An acceptable-action-set formulation
must define reference error as disagreement between the relevant sets before
using the same implication.

\subsubsection{What establishes the reference-error allowance?}
The previous theorem is useful only when its allowance has an appropriate
interpretation. Agreement with a second fallible panel is not, by itself,
a bound relative to the required correct action.

\begin{lemma}[Transfer from a calibration reference]
\label{lem:reference-transfer}
Let $R$ be a calibration reference and suppose
$\Pr(\widehat T\ne R)\leq a$ and $\Pr(R\ne T)\leq b$ on the same target
population. Then
\begin{equation}
\Pr(\widehat T\ne T)\leq\min(1,a+b).
\label{eq:reference-transfer}
\end{equation}
Without a bound on $b$, perfect agreement with $R$ does not bound the
reference's error relative to $T$ below one.
\end{lemma}
\begin{proof}
If $\widehat T\ne T$, at least one of $\widehat T\ne R$ or $R\ne T$ occurs.
The union bound proves~\eqref{eq:reference-transfer}, without independence.
For the final assertion, take binary actions with $R=\widehat T=1-T$
everywhere. Agreement with $R$ is perfect and error relative to $T$ is one.
\end{proof}

For $m\geq1$ iid calibration items with genuinely known target labels and $u$
reference mistakes, one-sided exact binomial inversion gives the upper bound
\[
\eta_U=\begin{cases}
F_{\operatorname{Beta}(u+1,m-u)}^{-1}(1-\beta),&u<m,\\
1,&u=m,
\end{cases}
\]
with coverage at least $1-\beta$. The finite-sample statement follows by
inverting the binomial lower-tail tests; equivalently,
$\eta_U$ solves $\Pr_{\eta_U}\{\operatorname{Bin}(m,\eta_U)\leq u\}=\beta$
when $u<m$. If the labels are merely a second panel's judgments, this controls
error against that panel; Lemma~\ref{lem:reference-transfer} is still needed
to reach $T$. Distribution shift, selective item inclusion, and correlated
calibration items also require separate treatment.

\begin{lemma}[A conditional crowd-majority guarantee]
\label{lem:majority}
For a binary target, suppose $m\geq1$ and the $m$ reviewer correctness indicators are
independent conditional on the target and modeled incident context, with
each correctness probability at least $1/2+\gamma$, where
$0\leq\gamma\leq1/2$. For a panel size fixed before inspecting votes and a
fixed tie rule, the majority reference satisfies
\begin{equation}
\Pr(\widehat T\ne T\mid\hbox{context})\leq\exp(-2m\gamma^2).
\label{eq:majority-bound}
\end{equation}
\end{lemma}
\begin{proof}
Let $A_j$ indicate a correct response. The conditional mean of
$\sum_jA_j$ is at least $m/2+m\gamma$, whereas majority failure implies
$\sum_jA_j\leq m/2$. Hoeffding's inequality for independent bounded variables
gives~\eqref{eq:majority-bound}; averaging over the target leaves the same
bound~\cite{hoeffding1963}.
\end{proof}

This is a repeated-sampling guarantee under reliability and independence
assumptions, not a posterior correctness probability for an observed unanimous
vote. If every reviewer repeats one shared erroneous judgment, adding
reviewers does not reduce its error probability. Collective discussion before
voting is therefore not evidence for the independence assumption.

\subsection{Knowledge evidence: measurement and transfer}
\label{app:knowledge-measurement}
The verdict module supplies a restriction on $e$. A separate measurement
restriction must supply the actual-knowledge floor. We give two interfaces:
matched probes and contemporaneous process evidence. Neither derives a
numerical knowledge floor from an appointment alone.

\subsubsection{Matched probes and transport to the audited decisions}

\begin{lemma}[Knowledge from matched probes]
\label{lem:knowledge-probe}
Let $A$ indicate a correct response on a matched qualification probe, with
$p=\Pr(A=1)$ and $k_{\rm probe}=\Pr(K_{\rm probe}=1)$. If
$\Pr(A=1\mid K_{\rm probe}=0)\leq g$, with $0\leq g<1$, then
\begin{equation}
k_{\rm probe}\geq\pos{\frac{p-g}{1-g}}.
\label{eq:probe}
\end{equation}
If a justified transport condition is
$k_{\rm live}\geq k_{\rm probe}-\Delta$, with $\Delta\geq0$, then a valid
probe-success lower bound $p_L$ implies
\begin{equation}
k_{\rm live}\geq
\pos{\pos{\frac{p_L-g}{1-g}}-\Delta}.
\label{eq:probe-transport}
\end{equation}
\end{lemma}
\begin{proof}
By total probability and $\Pr(A=1\mid K_{\rm probe}=1)\leq1$,
$p\leq k_{\rm probe}+(1-k_{\rm probe})g$.
Rearranging and taking the positive part proves~\eqref{eq:probe}.
Monotonicity in $p$ and the transport condition prove~\eqref{eq:probe-transport}.
\end{proof}

For $a$ successes among $m$ iid probes, a one-sided exact lower bound is
$p_L=F_{\operatorname{Beta}(a,m-a+1)}^{-1}(\beta)$ for $a>0$, and $p_L=0$
for $a=0$. This is again binomial test inversion. The assumption on $g$ is a
substantive measurement restriction: a binary question alone does not imply
$g=1/2$, since partial information and unequal base rates can make success
without the defined knowledge state more likely. If $g$ is uncertain, use a
simultaneously valid upper bound $g_U<1$; if no bound below one is justified,
this bridge supplies only the trivial floor zero. The transport gap $\Delta$
must cover differences in role, available footage, timing, pressure, and
incident difficulty. Neither a high score on a rules test nor appointment to
a match identifies a numerical live-incident knowledge floor without an
appropriate measurement and transport argument. A stipulated floor can still
be used for a clearly conditional analysis.

\subsubsection{Contemporaneous process evidence}

\label{app:process-evidence}
This extension is a measurement design for future work. The empirical datasets
in this paper do not supply the knowledge labels needed to validate it.
Fix the same target population or conditioning information used for the official
error. Let $B=1$ mean that a predefined protocol records positive evidence of
knowledge. For example, the protocol may require an authenticated, correctly
attributed statement identifying the required next action at the relevant time.
Let $q=\Pr(B=1)$. The indicator $B$ is a measurement and is not equated with $K$.

\begin{proposition}[Knowledge and error from process evidence]
\label{prop:process-evidence}
Suppose the protocol has an absolute false-positive allowance
\begin{equation}
\Pr(B=1,K=0)\le\delta.
\label{eq:process-false-positive}
\end{equation}
Then
\begin{equation}
k\ge\pos{q-\delta}.
\label{eq:process-knowledge-floor}
\end{equation}
If $h=\Pr(W=1,B=1)$ is also supplied, then
\begin{equation}
s\ge\pos{h-\delta}.
\label{eq:process-knowing-error}
\end{equation}
With reference disagreement $Z$ and reference error at most $\eta$ as in
\eqref{eq:reference-variables}, write $h_Z=\Pr(Z=1,B=1)$. Then
\begin{equation}
s\ge\pos{h_Z-\eta-\delta}.
\label{eq:process-reference-bound}
\end{equation}
No independence between these variables is required.
\end{proposition}

\begin{proof}
Partitioning positive knowledge evidence gives
\[
q=\Pr(B=1,K=1)+\Pr(B=1,K=0)\le k+\delta,
\]
which proves~\eqref{eq:process-knowledge-floor}. Similarly,
\[
h=\Pr(W=1,B=1,K=1)+\Pr(W=1,B=1,K=0)\le s+\delta.
\]
If $E=\ind\{\widehat T\ne T\}$, then $|WB-ZB|\le E$ pointwise.
Thus $|h-h_Z|\le\eta$; substitution gives the final bound.
Nonnegativity justifies each positive part.
\end{proof}

The allowance $\delta$ concerns the joint event $(B=1,K=0)$, not the
conditional false-positive probability $\Pr(B=1\mid K=0)$ used in some
measurement models. The latter, if bounded by $b<1$, instead gives
$k\ge[(q-b)/(1-b)]_+$ by the same argument as the matched-probe lemma.
The two budgets must not be interchanged. Neither budget is automatically
observable when actual knowledge is latent; its validation needs a defensible
operational reference or explicit measurement restrictions.

If the measurement is calibrated in another setting, a further transport
allowance is required. A bound
$k_{\rm target}\ge k_{\rm calibration}-\tau$, together with simultaneous bounds
$q\ge q_L$, $\delta\le\delta_U$, and $\tau\le\tau_U$, yields
$k_{\rm target}\ge[q_L-\delta_U-\tau_U]_+$.
For process evidence observed directly in the target decisions, simultaneous
bounds $h_Z\ge h_{Z,L}$, $\eta\le\eta_U$, and $\delta\le\delta_U$ give
$s\ge[h_{Z,L}-\eta_U-\delta_U]_+$ with their joint coverage probability.

The joint bound can improve the marginal knowledge-floor bound because
$h\ge e+q-1$. It uses information about whether positive knowledge evidence
occurs on mistaken decisions. The original Scandalous interval remains sharp
relative to the summarized inputs $(e,\kappa)$; it need not remain sharp after
richer joint observations are added. No sharpness claim for the full
process-evidence model is needed for the sound inequalities above.

\subsection{Composition: the Scandalous Certification Theorem}
\label{app:sct-composition}
We now connect the preceding results to the main framework. Suppose valid
module guarantees supply a lower and upper reference-disagreement bound
$z_L\le z\le z_U$, a reference-error bound $\epsilon\le\eta_U$, a probe-success
bound $p\ge p_L$, a success-without-knowledge allowance $g\le g_U<1$, and a
transport allowance $\Delta\le\Delta_U$, with $0\le g_U<1$ and $\Delta_U\ge0$.
On the event where these guarantees all hold, the previous results imply
\[
e_L=[z_L-\eta_U]_+\le e\le e_U=\min(1,z_U+\eta_U),
\qquad
k\ge\kappa_L=
\left[\frac{p_L-g_U}{1-g_U}-\Delta_U\right]_+.
\]
A direct process-evidence floor may replace the probe expression. This is a
modular interface: the following proof uses the resulting bounds and their
coverage, rather than requiring one particular measurement design.

\begin{proof}[Complete proof of Theorem~\ref{thm:scandalous-certification}]
Let $\mathcal G=\{e_L\le e\le e_U,\ k\ge\kappa_L\}$.
On $\mathcal G$, Theorem~\ref{thm:qualification} gives
\[
100[e_L+\kappa_L-1]_+\le100s\le100e_U.
\]
When $e_L>0$, the function
$f(e,\kappa)=[1-(1-\kappa)/e]_+$ is nondecreasing in both arguments on
$e>0$, $0\le\kappa\le1$. Corollary~\ref{cor:knowledge-given-error} therefore
gives $\theta\ge f(e_L,\kappa_L)$ on the same event. If
$\Pr_{\mathcal D}(\mathcal G)\ge1-\alpha$, both conclusions hold simultaneously
with at least that repeated-data coverage. This is an unconditional guarantee
for the stated reporting procedure, not a new conditional coverage claim
obtained by selecting only positive or newsworthy certificates.

For fixed realized bounds, the lower score endpoint is attained at $e=e_L$
using the lower-extremal table above; if $e_L=0$, take $W=0$ and $K=1$.
The upper endpoint is attained at $e=e_U$ with $K=1$. Mixtures of the endpoint
laws preserve the summarized inequalities and attain every intermediate score.
For conditional knowledge, fix $e=e_L>0$ and use the table in
Subsection~\ref{app:conditional-knowledge-proof} for each displayed value of
$\theta$. Thus each scalar interval is sharp. Their Cartesian product need
not be the exact joint identified set because $s=e\theta$. Richer joint
measurements can impose additional restrictions.

Finally, let $\mathcal G_j$ be the validity event for module $j$, with
$\Pr_{\mathcal D}(\mathcal G_j^c)\le\alpha_j$, and suppose
$\cap_j\mathcal G_j\subseteq\mathcal G$. Then
\[
\Pr_{\mathcal D}(\mathcal G^c)
\le\Pr_{\mathcal D}\Bigl(\bigcup_j\mathcal G_j^c\Bigr)
\le\sum_j\alpha_j.
\]
No independence between module validity events is used. An assumed structural
restriction without a statistical guarantee remains a condition on the result;
it cannot be assigned a failure budget merely by being listed.
\end{proof}

\subsubsection{Finite-sample inputs and the limits of composition}

For an iid audit with $x$ reference disagreements among $n$ opportunities,
one-sided exact inversion gives $z_L=0$ if $x=0$ and
$z_L=F_{\operatorname{Beta}(x,n-x+1)}^{-1}(\beta_z)$ otherwise.
If $\Pr(z\geq z_L)\geq1-\beta_z$,
$\Pr(\epsilon\leq\eta_U)\geq1-\beta_\eta$, and
$\Pr(k\geq\kappa_L)\geq1-\beta_k$ are valid for the same target population,
the union bound gives joint coverage at least
$1-\beta_z-\beta_\eta-\beta_k$.
Theorem~\ref{thm:noisy-reference} then proves~\eqref{eq:confidence-certificate}
at that coverage level, without requiring the three estimators to be independent.
For testing with \emph{random} calibration-derived thresholds, a further
conditional validity argument is required. Independent calibration and audit
samples provide a simple construction: condition on each calibration output
that covers its parameters, apply the level-$\alpha$ audit test there, and
add the calibration failure probabilities. Arbitrarily fitting budgets after
observing the same audit outcomes does not inherit this guarantee.

\subsubsection{Which module precision matters?}
The active lower bound is $[e_L+\kappa_L-1]_+$: uncertainty can absorb all
error when $e_L\le1-\kappa_L$. Inside the positive, unclipped region of the
probe-based certificate,
\[
\frac{\partial\kappa_L}{\partial p_L}=\frac1{1-g_U},\qquad
\frac{\partial\kappa_L}{\partial g_U}
=\frac{p_L-1}{(1-g_U)^2},\qquad
\frac{\partial\kappa_L}{\partial\Delta_U}=-1.
\]
These follow by differentiation. Likewise, before the positive-part boundary,
\[
\frac{\partial\theta_L}{\partial\kappa_L}=\frac1{e_L},
\qquad
\frac{\partial\theta_L}{\partial e_L}
=\frac{1-\kappa_L}{e_L^2}.
\]
Consequently, the same absolute uncertainty in knowledge matters more for
conditional knowledge when errors are rare. At $e_L=0.20$, increasing the
transport allowance by one percentage point lowers an active $\theta_L$ by
five percentage points. These identities motivate separate ablations of
reference reliability, probe validity, and transport; they are mathematical
sensitivities, not empirical estimates of those modules.

\subsection{Exact calculations under an explicit model or evidence protocol}
\label{app:point-calculation}
The certificate identifies an interval. A point calculation requires either
a fully specified probability model or a separately defined observable index.
Keeping those outputs distinct lets a case study report an exact computed
number without claiming that public verdicts uniquely determine latent knowledge.

\subsubsection{The exact Bayesian identity}

The knowledge component has an exact Bayesian characterization. Define, on the same observed information,
\begin{equation}
\begin{aligned}
k_i&=\Pr(K_i=1\mid O_i),\\
a_i&=\Pr(W_i=1\mid K_i=1,O_i),\\
b_i&=\Pr(W_i=1\mid K_i=0,O_i).
\end{aligned}
\label{eq:knowledge-inputs}
\end{equation}
Here \(a_i\) describes error among knowledgeable decisions and \(b_i\) describes error without knowledge. Total probability and Bayes' rule give
\begin{align}
e_i&=k_i a_i+(1-k_i)b_i=s_i+\Pr(U_i=1\mid O_i),
\label{eq:total}\\
\theta_i&=\frac{k_i a_i}{k_i a_i+(1-k_i)b_i},\qquad
s_i=k_i a_i=e_i\theta_i,\quad e_i>0.
\label{eq:theta-bayes}
\end{align}
These identities require no independence of error and knowledge. If \(k_i=0\) or \(1\), the conditional error probability in the zero-probability knowledge stratum can be assigned arbitrarily because its mixture weight is zero. If \(e_i=0\), the score is zero and no value of \(\theta_i\) is needed.

The probability \(k_i\) is conditional on the observed action, reviewer data, and process evidence in \(O_i\); it is not automatically a pre-decision qualification prior. Nor does \(k_i\) equal \(\theta_i\): conditioning additionally on error changes the knowledge probability according to the two likelihoods \(a_i,b_i\). An appointment can inform a model for knowledge, but transferring a qualification prior to this conditioning set requires an explicit update or transport assumption.

Equations~\eqref{eq:chain} and~\eqref{eq:theta-bayes} support legitimate model-based probabilities when their inputs are specified. Corollary~\ref{cor:knowledge-given-error} gives sharp bounds when only the error probability and an actual-knowledge floor are supplied. Thus mathematical characterization can be exact while empirical accuracy remains to be established: an assumed input supports a conditional result, and independently calibrated inputs support a stronger empirical interpretation.

For fixed positive $a,b$, differentiation of~\eqref{eq:theta-bayes} gives
$\partial\theta/\partial k=ab/[ka+(1-k)b]^2>0$. However, $k$ alone does not
specify $a$ and $b$. If $a=0$ and $e>0$, every error is unknowing; if $b=0$
and $e>0$, every error is knowing. This is why the exact identity needs
specified likelihoods, whereas the sharp interval needs only marginal constraints.

\subsubsection{A generative model for a conditional point score}

A generative model can supply these posterior inputs and propagate their uncertainty. Suppose that \(\pi_i(t)=\Pr(T_i=t\mid C_i)\), \(\rho_i(k\mid t)=\Pr(K_i=k\mid T_i=t,C_i)\), and \(g_i(d\mid t,k)=\Pr(D_i=d\mid T_i=t,K_i=k,C_i)\). Let \(L_i(\mathbf y\mid t)\) be a joint likelihood for reviewer judgments. Under the explicit conditional-independence assumption
\(\mathbf Y_i\perp(K_i,D_i)\mid(T_i,C_i)\),
\begin{equation}
p(t,k,d,\mathbf y\mid C_i)
=\pi_i(t)\rho_i(k\mid t)g_i(d\mid t,k)L_i(\mathbf y\mid t).
\label{eq:joint}
\end{equation}
The posterior knowing-error probability is
\begin{equation}
s_i=
\frac{\displaystyle\sum_{t\ne d}\pi_i(t)\rho_i(1\mid t)g_i(d\mid t,1)L_i(\mathbf y\mid t)}
{\displaystyle\sum_{t,k}\pi_i(t)\rho_i(k\mid t)g_i(d\mid t,k)L_i(\mathbf y\mid t)}.
\label{eq:posterior}
\end{equation}
Unknown parameters can be integrated over under stated priors or estimated with uncertainty. This produces a posterior conditional on the model; including latent knowledge in the factorization does not by itself establish that the observations identify its parameters or validate the posterior empirically.

One familiar binary reviewer model specifies sensitivity \(\alpha_j\) and specificity \(\beta_j\). Conditional independence across reviewers then gives
\begin{align}
L_i(\mathbf y\mid1)&=\prod_j\alpha_j^{y_j}(1-\alpha_j)^{1-y_j},\\
L_i(\mathbf y\mid0)&=\prod_j(1-\beta_j)^{y_j}\beta_j^{1-y_j}.
\end{align}
Shared video conditions, discussion, incident difficulty, affiliation, and exposure to the official ruling can invalidate these factorizations. The likelihood should then retain the relevant dependence. Repeated identifiable reviewers and labeled calibration tasks can inform reliability, but raw agreement cannot certify these assumptions \citep{dawid1979,zhang2016}. The empirical analyses in the main body evaluate observable verdict and process components; the knowledge-sensitive results are explicitly conditional scores or bounds, rather than empirically fitted knowledge probabilities.

\subsubsection{An exact public-evidence index and its interpretation bridge}
Let $q\in[0,1]$ be a fully specified statistic of the documented evidence,
for example a weighted fraction of eligible reviewers opposing a chosen action.
Reviewer inclusion, handling of abstentions, provenance groups, and weights
must be fixed by the reporting protocol. With no eligible verdicts, $q$ and
the index are missing rather than zero. Define
\begin{equation}
\Sc^{\rm ev}_{\kappa,\eta}(q)
:=100[q-\eta+\kappa-1]_+.
\label{eq:evidence-index}
\end{equation}
This is an exact arithmetic function of the reported evidence and scenario
parameters. The superscript distinguishes it from the latent target $\Sc=100s$.
The two quantities become linked only under the following conditions.

\begin{proposition}[Interpretation of an evidence score]
\label{prop:evidence-index}
If the same target law satisfies
$e\ge[q-\eta]_+$ and $k\ge\kappa$, then
$\Sc\ge\Sc^{\rm ev}_{\kappa,\eta}(q)$.
If $\kappa_{\rm req}$ is only a required standard, the corresponding implication is
\[
100\{s+[\kappa_{\rm req}-k]_+\}
\ge\Sc^{\rm ev}_{\kappa_{\rm req},\eta}(q).
\]
Without the error and knowledge bridges, exact computation of the evidence
index does not identify or certify the latent knowing-error probability.
\end{proposition}
\begin{proof}
Theorem~\ref{thm:qualification} and monotonicity give
$s\ge[e+\kappa-1]_+\ge[q-\eta+\kappa-1]_+$.
Proposition~\ref{prop:normative-frontier} gives the required-standard version.
The final statement follows from Proposition~\ref{prop:nonidentification};
computing a deterministic function of the same observations cannot distinguish
observationally equivalent knowledge models.
\end{proof}

A vote fraction is a measured disagreement statistic, not automatically a
probability that the required action was wrong. If a reviewer is sampled at
random according to the declared weights, $q$ is exactly disagreement against
that randomized reference, conditional on the observed votes. Its reference
error relative to $T$ remains a separate quantity and must be consistent with
that protocol.

\begin{lemma}[A reference-error check for a finite binary panel]
\label{lem:random-panel-reference}
Condition on the observed binary votes, official action $D$, and reviewer
weights. Draw a reviewer independently of $T$ under this conditioning, and
use that reviewer's vote as $\widehat T$. If $q=\Pr(\widehat T\ne D)$ and
$e=\Pr(T\ne D)$ under this law, then
\begin{equation}
\epsilon=\Pr(\widehat T\ne T)
=q(1-e)+(1-q)e
\ge\min(q,1-q).
\label{eq:random-panel-reference}
\end{equation}
Thus an allowance $\eta<\min(q,1-q)$ is incompatible with this reference
protocol; it cannot support a certificate.
\end{lemma}
\begin{proof}
When $T=D$, the sampled vote is wrong with probability $q$; when $T\ne D$,
binary actions make that probability $1-q$. The independent reviewer draw
and total probability give the equality. Its right side is a convex combination
of $q$ and $1-q$, proving the inequality.
\end{proof}

For example, an observed $80\%$ opposition share makes the randomized
reference's error at least $20\%$. A $3\%$ allowance could concern a different,
validated adjudication procedure, but not that sampled-reviewer reference.
If $q$ instead estimates a population rate, a confidence certificate substitutes
a valid lower bound for that rate; it does not treat a plug-in estimate as
exact. A fitted probability model must be evaluated on held-out decisions and
retain its calibration uncertainty. These distinctions determine the label
attached to a reported case-study value.

For example, multiplying a stipulated $\theta=0.90$ by a model error probability
computes a point score. Substituting an actual-knowledge floor $k\ge0.90$ into
Corollary~\ref{cor:knowledge-given-error} computes an interval. The two inputs
are different, and one must not be silently substituted for the other.

\paragraph{What a common adjustment can add.}
For strata $a$ with error rates $e_a$ and the same justified floor $\kappa$,
the lower bound $L_a=\pos{e_a+\kappa-1}$ is nondecreasing in $e_a$.
It can create ties at zero but cannot reverse an ordering or provide new
ranking information beyond the error rate. A common positive multiplier on an
incident score likewise preserves its ranking. Qualification adds an
identification interpretation; a change in ranking requires independently
justified differences in knowledge or reference assumptions across units.
Such differences must be aligned to the relevant population and conditioning set.

\subsection{Match aggregation, comparison, and missing coverage}
\label{app:match-comparison}

For prespecified nonnegative weights \(w_i\), the expected number of knowing errors is \(\sum_i s_i\), and a weighted expected fraction is \(\sum_iw_is_i/\sum_iw_i\). Neither equals the probability that a match contains at least one knowing error; the latter requires a joint model of the events. Weights should represent an independently defined audit objective, rather than be chosen after observing a favored team's outcomes.

A practical output has three parts: an estimated verdict-error component with a stated reference; a documented record of role and review process; and a knowing-error assessment that states its knowledge assumptions. The third part may be a posterior under a specified model, a sharp interval under weaker assumptions, or a sensitivity analysis across plausible specifications. Conditional point scores are permissible when clearly labelled; they should be accompanied by the assumptions and sensitivity that distinguish a model calculation from an empirically validated estimate.

To compare a focal case with other matches, the protocol must also match the
role, decision stage, opportunity class, reference construction, and scenario
parameters. A media-based evidence index and a committee-vote index are different
measurements unless a calibration study connects them to a common target.
Scoring only published incidents defines a documented-incident score; it does
not establish a rate over all decision opportunities in that match.

\begin{proposition}[Aggregation with simultaneous incident bounds]
\label{prop:match-aggregation}
For match $g$, let $\mathcal I_g$ be its prespecified audit opportunities and
let $w_{gi}\ge0$, $\sum_{i\in\mathcal I_g}w_{gi}=1$, be prespecified weights.
If simultaneously $s_{gi}\in[\ell_{gi},u_{gi}]$, then the weighted match score
$M_g=100\sum_iw_{gi}s_{gi}$ satisfies
\begin{equation}
L_g:=100\sum_iw_{gi}\ell_{gi}
\le M_g\le
U_g:=100\sum_iw_{gi}u_{gi}.
\label{eq:match-interval}
\end{equation}
No independence among incidents is needed. If the feasible marginal intervals
are rectangular, meaning that no additional cross-incident restrictions are
imposed, both endpoints and every intermediate score are attainable.
A simultaneous coverage guarantee for the incident bounds transfers to all
reported match intervals on the same event.
\end{proposition}
\begin{proof}
Multiply the incident inequalities by the nonnegative weights and sum.
For sharpness, choose all lower endpoint marginal laws, then all upper endpoint
laws; a product coupling is one permissible witness when no additional joint
restrictions are imposed. Mixtures of those joint laws attain every value
between the aggregate endpoints. This construction proves attainability; it
does not assume independence in the actual match. The coverage claim follows
because the aggregate inequalities hold throughout the input coverage event.
\end{proof}

The expected number of knowing errors instead has bounds
$[\sum_i\ell_{gi},\sum_i u_{gi}]$ without normalization. Neither output is the
probability of at least one knowing error. The latter depends on the joint
arrangement of the events; marginal evidence alone gives only bounds such as
$\max_i\ell_{gi}\le\Pr(\bigcup_i\{S_{gi}=1\})
\le\min(1,\sum_i u_{gi})$.

\begin{proposition}[Sharp minimum and maximum comparative ranks]
\label{prop:rank-envelope}
Suppose $G$ match scores have simultaneously valid intervals $[L_g,U_g]$.
Define the descending rank with shared ranks for ties by
$R_g=1+\sum_{h\ne g}\ind\{M_h>M_g\}$.
Then
\begin{equation}
1+\#\{h\ne g:L_h>U_g\}
\le R_g\le
1+\#\{h\ne g:U_h>L_g\}.
\label{eq:rank-envelope}
\end{equation}
If the score intervals impose no additional cross-match restrictions, the
minimum and maximum displayed ranks are each attainable. Intermediate integer
ranks need not all be attainable, because fixed ties may cause gaps.
\end{proposition}
\begin{proof}
If $L_h>U_g$, match $h$ outranks $g$ for every compatible pair of scores.
If $U_h\le L_g$, it never outranks $g$. This proves the bounds.
Choose $M_g=U_g$ and $M_h=L_h$ for every other match to attain the minimum;
choose $M_g=L_g$ and $M_h=U_h$ to attain the maximum. Strict inequalities in
the definition correctly retain shared ranks for equal scores.
\end{proof}

\begin{proposition}[A complete fixture frame with incomplete score coverage]
\label{prop:missing-frame}
Let a fixture frame contain $N$ matches, with scores known to lie in $[0,B]$.
Suppose a subset $\mathcal A$ has intervals $[L_g,U_g]$, while the other
$N-|\mathcal A|$ matches have no score information. Then the full-frame mean
satisfies the sharp bounds
\begin{equation}
\frac1N\sum_{g\in\mathcal A}L_g
\le\frac1N\sum_{g=1}^NM_g
\le
\frac{\sum_{g\in\mathcal A}U_g+B(N-|\mathcal A|)}{N},
\label{eq:missing-frame-mean}
\end{equation}
under unrestricted missing scores and rectangular observed intervals.
For a full-frame rank, use $[0,B]$ for each unobserved match in
\eqref{eq:rank-envelope}. A rank within $\mathcal A$ is not automatically
a rank within the complete fixture frame.
\end{proposition}
\begin{proof}
Sum the observed score intervals and the trivial intervals $[0,B]$ for
unobserved matches, then divide by $N$. Choosing every
unobserved score at zero or at $B$ attains the respective mean endpoint.
The rank statement is Proposition~\ref{prop:rank-envelope} on the full frame.
\end{proof}

For the latent Scandalous score, $B=100$. For the evidence index with common
$\kappa,\eta$, its known range permits the tighter
$B=100[\kappa-\eta]_+$; an average of such indices has the same upper bound.
Unpublished incidents and unscored fixtures must therefore remain missing,
rather than be assigned zero by default. Media coverage may itself depend on
controversy, club, outcome, and publication practices. Agreement with media
views is an external descriptive comparison only when the media records were
not also used to construct the score or its reference.

\subsection{From a certificate to a controlled statistical test}
\label{app:testing-proof}

\label{sec:conditional-power}

Consider a fixed sample of $n$ independent, identically distributed decision
opportunities from the specified audit population. This assumption is used
for the following power calculation, not asserted for the football datasets.
Under the no-knowing-error null $s=0$ together with the externally justified
bounds $k\geq\kappa$ and $\epsilon\leq\eta$,
\begin{equation}
z\leq p_0:=\min\{1,1-\kappa+\eta\}.
\label{eq:null-ceiling}
\end{equation}
The distinction between an assumed knowledge floor and a validated one remains
essential: without independent support for the calibration assumptions, a
rejection concerns the conjunction of those assumptions and $s=0$.

\begin{theorem}[Exact binomial test and conditional power]
\label{thm:exact-test}
Let $X_n=\sum_{i=1}^n Z_i$, fix $0<\alpha<1$, and define
\begin{equation}
c_n(p_0,\alpha)=\min\left\{c\in\{1,\ldots,n+1\}:
\Pr\{\operatorname{Bin}(n,p_0)\geq c\}\leq\alpha\right\}.
\label{eq:critical-count}
\end{equation}
Reject when $X_n\geq c_n(p_0,\alpha)$. Under the iid model and the joint null,
the rejection probability is at most $\alpha$. At an iid alternative with
reference-disagreement probability $z$, its exact power is
\begin{equation}
\pi_n(z)=\Pr\{\operatorname{Bin}(n,z)\geq c_n(p_0,\alpha)\}.
\label{eq:exact-power}
\end{equation}
For fixed $n$, power is nondecreasing in $z$ and nonincreasing in the allowed
null ceiling $p_0$. For fixed $0<p_0<1$, it converges to one when $z>p_0$ and
to zero when $z<p_0$. At $z=p_0$ it is at most $\alpha$ for every $n$.
\end{theorem}

Thus, sufficiently many observations can detect a separation from a justified
no-knowing-error envelope. More data cannot create separation when the allowed
knowledge and reference uncertainty already accommodate the observed rate.
The test is not a posterior probability of wrongdoing and does not identify
which particular decisions were knowing errors.

\subsubsection{Proof and the role of independent opportunities}

\begin{proof}[Proof of Theorem~\ref{thm:exact-test}]
Under $s=0$, $WK=0$ almost surely, so $W\leq1-K$.
With $E=\mathbf1\{\widehat T\ne T\}$,
$Z\leq W+E\leq1-K+E$ and hence
$z\leq\min(1,1-k+\epsilon)\leq p_0$.
The iid assumption implies $X_n\sim\operatorname{Bin}(n,z)$.
To prove stochastic domination, take independent
$U_1,\ldots,U_n\sim\operatorname{Uniform}(0,1)$ and couple
$B_i(z)=\mathbf1\{U_i\leq z\}$ and
$B_i(p_0)=\mathbf1\{U_i\leq p_0\}$.
For $z\leq p_0$, their sums satisfy the same inequality pointwise. Thus
\[
\Pr_z(X_n\geq c_n)\leq
\Pr_{p_0}(X_n\geq c_n)\leq\alpha.
\]
Substitution of an alternative $z$ gives~\eqref{eq:exact-power}.
The same coupling proves monotonicity in $z$.
Since the binomial upper tail is nondecreasing in $p_0$, its smallest
qualifying integer cutoff $c_n$ is nondecreasing in $p_0$; consequently power
is nonincreasing in that ceiling at fixed $z$.

For consistency with $0<p_0<1$, the law of large numbers applied to
$\operatorname{Bin}(n,p_0)/n$ implies $c_n/n\to p_0$:
for every fixed $h>0$, its upper tail at $p_0+h$ tends to zero, and its upper
tail at $p_0-h$ tends to one, placing the quantile between them eventually.
Applying the law of large numbers at the alternative $z$ proves the stated
limits for $z>p_0$ and $z<p_0$. At $z=p_0$, the finite-sample level bound
already applies. At the endpoints, $p_0=0$ gives $c_n=1$ and
$\pi_n(z)=1-(1-z)^n$; $p_0=1$ gives $c_n=n+1$ and zero power.
\end{proof}

\begin{proposition}[A dependence-robust null envelope under conditional budgets]
\label{prop:conditional-domination}
Let $(\mathcal F_i)_{i\geq0}$ be an increasing filtration to which
$(Z_i)_{i\geq1}$ is adapted; in particular,
$\sigma(Z_1,\ldots,Z_{i-1})\subseteq\mathcal F_{i-1}$.
Suppose, under the no-knowing-error null, this history, including observed
reference disagreements and relevant predictable context, satisfies
\[
\Pr(K_i=0\mid\mathcal F_{i-1})\leq1-\kappa,\qquad
\Pr(E_i=1\mid\mathcal F_{i-1})\leq\eta
\]
for every $i$. Then $\sum_iZ_i$ is stochastically dominated by
$\operatorname{Bin}(n,p_0)$ even if the observed outcomes are dependent.
These conditional restrictions are stronger than marginal population bounds.
\end{proposition}
\begin{proof}
The pointwise argument above gives
$\Pr(Z_i=1\mid\mathcal F_{i-1})\leq p_0$.
By the tower property, the same bound holds conditional on
$Z_1,\ldots,Z_{i-1}$. Generate that binary process sequentially with independent
uniform innovations, setting
$Z_i=\mathbf1\{U_i\leq q_i(Z_1,\ldots,Z_{i-1})\}$, where each conditional
success probability $q_i\leq p_0$.
This reproduces its joint distribution and gives the pathwise bound
$Z_i\leq\mathbf1\{U_i\leq p_0\}$. Summing proves the claim.
\end{proof}

The weaker marginal statements do not suffice. A constructive counterexample
uses $n=1000$, $p_0=0.01$, and the level-$0.05$ iid cutoff $c_n=16$.
With probability $0.625$, choose a uniformly random subset of exactly sixteen
opportunities and set $Z_i=W_i=1$ on that subset; otherwise set every $Z_i=W_i=0$.
Use a perfect reference and set $K_i=1-W_i$.
Every marginal has $\Pr(K_i=1)=0.99$, and $S_i=0$ identically, but the iid test
rejects with probability $0.625$. This is a mathematical dependence example,
not a claim about observed football matches. It shows why a large number of
correlated rows cannot be treated as the same number of independent audit units.

\subsubsection{Optional monitoring under predictable bounds}

\begin{proposition}[An anytime-valid construction]
\label{prop:anytime}
Let $(\mathcal F_i)_{i\geq0}$ be an increasing filtration with
$Z_i$ measurable in $\mathcal F_i$. Under a joint null satisfying
$\mathbb E[Z_i\mid\mathcal F_{i-1}]\leq b_i$, let $b_i\in[0,1]$ and finite
$\lambda_i\geq0$ be predictable. Define
\[
M_n=\prod_{i=1}^n
\frac{\exp(\lambda_i Z_i)}{1-b_i+b_i\exp(\lambda_i)},\qquad M_0=1.
\]
Then $M_n$ is a nonnegative supermartingale and
$\Pr(\sup_{n\geq0}M_n\geq1/\alpha)\leq\alpha$.
\end{proposition}
\begin{proof}
Writing $q_i=\mathbb E[Z_i\mid\mathcal F_{i-1}]$,
\[
\mathbb E[\exp(\lambda_iZ_i)\mid\mathcal F_{i-1}]
=1+q_i\{\exp(\lambda_i)-1\}
\leq1+b_i\{\exp(\lambda_i)-1\}.
\]
Thus each multiplier has conditional expectation at most one.
Let $\tau$ be the first threshold crossing. For each fixed $N$, stopping at
$\tau\wedge N$ preserves expectation at most one, while
$M_{\tau\wedge N}\geq\alpha^{-1}\mathbf1\{\tau\leq N\}$.
Hence $\Pr(\tau\leq N)\leq\alpha$; monotone convergence of these events gives
the result. This is the standard test-supermartingale argument, included to
make the optional-monitoring assumptions explicit~\citep{shafer2011}.
\end{proof}

Predictable bounds may be derived from history-conditional knowledge and
reference budgets via $b_i=\min(1,1-\kappa_i+\eta_i)$.
This construction permits repeated looks at one prespecified stream; selecting
many officials, teams, or incident subclasses requires an additional
multiplicity strategy. Neither $M_n$ nor $1-1/M_n$ is automatically a Bayesian
probability of scandal.

\paragraph{Connection back to the framework.}
The logical path is now complete. The observation model defines a role-specific
mistake target; reference and knowledge measurements constrain its joint law;
valid simultaneous guarantees yield SCT; and prespecified aggregation defines
what a case score and benchmark comparison mean. Exact model calculations,
identified sets, confidence certificates, and test power are different outputs
of that same path. A theoretical guarantee follows from the stated constraints.
Empirical fidelity requires evaluating the measurement modules that make those
constraints applicable to the decisions being audited.

\clearpage
\section{Benchmark provenance and evaluation protocol}
\label{app:benchmark-data}

This appendix specifies the new three-season public-record benchmark. Its
research cut-off is 29 November 2026 in America/Chicago (30 November UTC);
the completed-season population is
2023/24--2025/26. The 2026/27 Arsenal--Manchester City case and current-season
official KMI docket are separate evaluation populations. The released tables
preserve the distinction between a complete fixture universe, selected decision
records, and observations about those decisions.

\subsection{Population, units, and coverage}
\label{app:bench-coverage}

The fixture universe contains all 1,140 matches: 380 per season, 20 clubs per
season, and 38 appearances per club. A \emph{decision question} is one legal
proposition evaluated for a specified actor and stage. A \emph{physical event}
can generate several questions, and a match can contain several events.
Separate identifiers retain all three units. For example, the 2025/26
Bournemouth--Brentford Kayode/Tavernier event generates a penalty question and
a denial-of-an-obvious-goalscoring-opportunity question. Thus that season has
66 recorded questions but 65 physical events.

\begin{table}[htbp]
\centering\small
\caption{Coverage of the historical KMI-report register. Audience and named-media
records are separate layers, with overlaps retained through explicit joins.}
\label{tab:bench-coverage}
\begin{tabular}{lrrrrr}
\toprule
Season & Fixtures & Questions & Events & Linked matches & Paired votes\\
\midrule
2023/24 & 380 & 32 & 32 & 27 & 3\\
2024/25 & 380 & 61 & 61 & 58 & 30\\
2025/26 & 380 & 66 & 65 & 63 & 25\\
\midrule
Total & 1,140 & 159 & 158 & 148 & 58\\
\bottomrule
\end{tabular}
\end{table}

The 58 questions with both referee and VAR vote splits occur in 56 matches;
three questions concern the same Everton--Nottingham Forest match. One
additional question has only a verified VAR split. A conflicting category/vote
record, described below, leaves 57 clean paired questions for analyses requiring
unambiguous role attribution. Counts of questions must therefore not be read
as counts of independent matches or independent assessments.

Published full-season reports give 31, 18, and 25 VAR-process errors. We identify
30, 18, and 25 individually, respectively: 73 of 74 reported cases
\citep{bench_espn2425,bench_bbc2526}. The 2023/24 recovery contains all 25
reported missed interventions, four of five incorrect interventions, and one
wrongly rejected review. One incorrect intervention remains unidentified
\citep{bench_espn2324january,bench_espn2324april}.
Two other Everton--Forest penalty questions supplement this register
\citep{bench_timesforest,bench_bbcforest}. The 2023/24 layer is not a complete on-field-error
census. The later season reports supply additional on-field and second-yellow
errors, but still do not enumerate every correct decision.

\subsection{Source hierarchy and temporal scope}
\label{app:bench-provenance}

\begin{table}[htbp]
\centering\small
\caption{What each source layer records. A separate source class is retained
for every historical incident.}
\label{tab:bench-provenance}
\begin{tabularx}{\linewidth}{@{}>{\raggedright\arraybackslash}p{0.20\linewidth}LL@{}}
\toprule
Layer & Retrieved material & Evidential role\\
\midrule
Fixture publishers & Openfootball JSON; Football-Data mirror CSV & Match universe, dates, scores; mirror-only referee names.\\
Historical KMI reports & ESPN/BBC reporting, credited republications, RefCard compilation & Reported institutional judgments; selected historical coverage.\\
Official records & Premier League KMI explanation and \emph{Mic'd Up} transcripts & Process definitions and attributed retrospective assessments.\\
Public views & Publisher audience polls and named commentary & Opinion about an identified target; separate from institutional labels.\\
\bottomrule
\end{tabularx}
\end{table}

Openfootball supplies the canonical fixture data under CC0
\citep{bench_openfootball}. Dates and scores were checked against a GitHub
mirror whose documentation identifies Football-Data.co.uk's original seasonal
\texttt{E0.csv} files and a 25 May 2026 download
\citep{bench_footballmirror,bench_footballdata}. Direct retrieval of the original
CSV bytes was unavailable, so the cross-check is explicitly against the mirror.
All 1,140 dates and scores agree. Agreement establishes consistency between
publishers, not independence of their upstream collection. Referee assignments
have one documentary source and are not independently verified here.

The older KMI judgments principally originate in Dale Johnson's reporting.
Where the original ESPN or BBC page could not be retrieved fully, the record
names the accessible credited republication and its original source; neither
is relabeled an official raw KMI release
\citep{bench_espn2425,bench_espnmid2425,bench_bbc2526}. RefCard contributes a
secondary structured compilation for 2023/24, supplemented by contemporaneous
reporting \citep{bench_refcard,bench_espn2324january,bench_espn2324april}.

The Premier League's 2026/27 publication policy provides a broader weekly
docket, including upheld decisions \citep{bench_kmipolicy}. Pooling that docket
with the historical selected-error lists would change the inclusion rule and
manufacture a common decision denominator. Seasons and source layers remain
identified throughout the analysis.

\subsection{Question coding, roles, and adjudication conflicts}
\label{app:bench-roles}

The referee and VAR columns answer different questions. The former ordinarily
evaluates the original on-field call; the latter evaluates intervention or
non-intervention under the applicable remit and threshold. A final action after
review is a third target. A rejected review can be a process failure despite a
correct recommendation by the VAR. Historical second-yellow and early-whistle
records also require their season-specific eligibility; a later rule change
does not retrospectively expand VAR's remit.

Numerical panel values are stored as \emph{correct:incorrect}, totaling five
when a split is available. The quantity
$q^{\mathrm{panel}}_{ir}=v^{\mathrm{incorrect}}_{ir}/5$ is a reported vote
fraction for question $i$ and role $r$. Its interpretation as a probability of
error requires the paper's separate measurement assumptions. The panellists
discuss clips collectively before voting \citep{bench_kmipolicy}; five votes
are not established to be five independent trials. A categorical error label
with an unpublished split remains categorical: it is not assigned an invented
5--0 vote.

Vote orientation is checked against the majority's stated reasoning. For the
Young handball at 44 minutes in Everton--Forest, this gives 3:2 supporting the
on-field no-penalty decision, with VAR 5:0; the compressed phrase ``split
three--two'' alone does not identify its direction \citep{bench_bbcforest}.

The correction log retains four consequential distinctions. First, the
2025/26 Manchester United--Forest Mbeumo handball entry describes a correct
VAR recommendation followed by an incorrect referee rejection, but prints a
VAR split of 1:4. Both are preserved, with a category/vote-conflict flag; clean
paired analyses exclude this row. Second, source score/date discrepancies are
resolved against the agreeing fixture publishers while preserving the source
values: Villa--Brentford 2024/25 is 3--1, Ipswich--Brighton is 16 January 2025,
and City--Fulham 2023/24 is 5--1. Third, two questions about one event retain a
shared event identifier. Fourth, institutional disagreement is not removed:
Webb publicly endorsed the September 2023 Havertz penalty overturn, whereas
the later reported KMI classification rejected it
\citep{bench_micdup2309,bench_espn2324january}. The reference institution must
therefore be specified when comparing a prediction with a verdict.
This is a disagreement about intervention: a threshold ruling alone does not
identify an opposite substantive final-action error label. The four categorical
2023/24 incorrect-intervention records therefore leave the original-call
majority unobserved where it is not separately reported.

\subsection{Audience and named-commentary layers}
\label{app:bench-public-views}

The audience layer contains 290 published poll results: 153 from 128 fixtures
in 2024/25 and 137 from 116 fixtures in 2025/26
\citep{bench_squawka2425,bench_squawka2526}. These are numeric polls recovered
from two rolling publisher features, not a sample of 290 independently selected
league incidents. The 2025/26 historical Dutch edition retains rounds 1--35;
rounds 36--38 are absent, and round 20 explicitly has no selected polls. The
English historical URL now redirects to a newer season. The Dutch page's
displayed December 2025 date predates later included matches and cannot serve
as a poll-closing timestamp.

For a published winning-option fraction $p_i$, audience disagreement with the
recorded final action is $p_i$ if the options differ and $1-p_i$ if they agree.
This normalization requires matching the actual proposition: a penalty, a red
card, a goal, or a restart. It does not infer whether VAR was procedurally
required to intervene. Respondent counts and closing times are unknown, so
percentages are not expanded into fictitious votes, binomial intervals, or
claims of temporally blinded validation. All percentage records retain source
locators and fixture links; absent polls remain absent.

The detailed case layer contains 18 physical targets, six per completed
season. For 2023/24 and 2024/25 it includes all six incidents in two specified
\emph{Mic'd Up} episodes \citep{bench_micdup2309,bench_micdup2502}; the six
2025/26 cases are purposively selected. This design includes supported as well
as disputed actions but is not random or season-exhaustive. Its 42 named
person--target records retain affiliation, source family, qualified wording,
and publication timing. A person's view of the final action is distinct from
their view of the intervention. Repeated reporting of one opinion is not a
new reviewer. Qualified or missing opinions are not coded as opposition;
institutional statements accepting a range of decisions retain an unlabeled
binary-error field. Publication before a reference episode establishes an
ordering, not blinding to earlier acknowledgments or appeals.

\subsection{Missingness, joins, and released audit trail}
\label{app:bench-reproduction}

\begin{conceptbox}{A complete fixture frame is not a complete decision census}
Every fixture has a coverage row. No linked incident means that its public
decision evidence is unobserved; it does not mean zero error or zero
Scandalous. Even a linked match can have an incomplete decision denominator.
Knowledge and intent remain unobserved for every historical register row.
\end{conceptbox}

Joins use season and normalized home/away identities, followed by date and
score checks; a scoreline alone is not a match identifier. Stable question,
event, and fixture IDs support deduplication and keep each analysis's unit
explicit. Comparisons across audience, expert, and institutional layers require
an incident-level target match; sharing a fixture is insufficient. Coverage
counts are reported before any score-based exclusion. Missing knowledge is not
replaced by professional qualification: a numerical knowing-error result still
requires the stated knowledge or ordinary-error-capacity certificate.

The directory \texttt{reproducibility/league\_superset} contains the fixture
frame, coverage table, combined question register, source catalog, correction
flags, and frozen compact factual inputs.

\noindent\begin{minipage}{\linewidth}
Four standard-library Python scripts rebuild these tables offline, in order:
\begin{verbatim}
python build_match_frame.py
python build_incident_records.py
python build_2324_records.py
python build_combined_records.py
\end{verbatim}
\end{minipage}

Validation checks 380 unique ordered pairings per season, club appearances,
fixture joins, unique identifiers, available five-vote totals, and SHA-256
input fingerprints. Separate manifests distinguish the full source snapshots
from the minimal redistributed inputs. Audience and case directories contain
their own extraction manifests, crosswalks, and codebooks; article prose and
original video are not redistributed.

Openfootball's CC0 license is included. The adapted RefCard compilation is
credited as \emph{RefCard (therefcard.com), CC BY 4.0}; adaptations comprise
normalization, joins, compact event coding, and disclosed corrections
\citep{bench_refcardlicense}. That license does not sublicense the underlying
third-party reporting or feeds. Source URLs and attribution accompany the
factual records, without reproducing full articles or implying endorsement.

\clearpage
\section{Detailed benchmark comparisons and sensitivity results}
\label{app:benchmark-results}
This section makes the comparisons in the main text reproducible at the
question and fixture levels. All values follow from the released numeric
ledgers and \texttt{benchmark\_analysis.py}; no knowledge label
is added during this calculation.

\subsection{Exact values for the 18 detailed cases}
Table~\ref{tab:detailed-case-values} provides dates, strict reviewer counts,
and both available opinion indices. The case names are printed in
Figure~\ref{fig:benchmark-cases}; source IDs, targets, roles, publication dates
and short paraphrases appear in \texttt{case\_media/media\_views.csv}.
The separate \texttt{comparison\_cases.csv} records the official reference,
its speaker and whether it states a preferred decision or an acceptable range.
For C2501, Webb's explicit verdict was recovered through an attributed report
in \emph{The Standard}, with a primary episode pointer; the record does not
claim a retrieved full primary transcript.

\begin{table}[htbp]
\centering\small
\caption{Computed evidence indices, $\kappa=0.90,\eta=0$. ``Expert'' uses
strict former-referee/pundit final-action views, one per person and target;
``audience'' uses the published poll percentage. A dash is missing evidence,
not zero. ``Range'' is retained without a forced binary label. The C2301
asterisk concerns disagreement between institutions over VAR intervention.}
\label{tab:detailed-case-values}
\begin{tabular}{@{}llrrrl@{}}
\toprule
Case & Match date & Strict $n$ & Expert & Audience & Final-action reference\\
\midrule
C2301 & 2023-09-03 & 1 & 0.0 & -- & Supported* \\
C2302 & 2023-08-11 & 1 & 0.0 & -- & Supported \\
C2303 & 2023-08-14 & 3 & 90.0 & -- & Error \\
C2304 & 2023-08-27 & 0 & -- & -- & Supported \\
C2305 & 2023-08-27 & 3 & 23.3 & -- & Supported \\
C2306 & 2023-09-02 & 1 & 90.0 & -- & Error \\
C2401 & 2025-02-16 & 0 & -- & 11.1 & Supported \\
C2402 & 2025-01-25 & 2 & 90.0 & 63.3 & Error \\
C2403 & 2025-01-14 & 1 & 90.0 & 48.7 & Supported \\
C2404 & 2025-02-01 & 1 & 0.0 & 52.1 & Supported \\
C2405 & 2025-01-26 & 0 & -- & 13.9 & Supported \\
C2406 & 2025-02-01 & 2 & 0.0 & 37.9 & Supported \\
C2501 & 2025-08-30 & 1 & 90.0 & 59.4 & Error \\
C2502 & 2025-09-28 & 0 & -- & 51.8 & Supported \\
C2503 & 2025-11-09 & 1 & 90.0 & 65.9 & Range \\
C2504 & 2025-12-07 & 1 & 0.0 & 49.1 & Supported \\
C2505 & 2026-01-17 & 3 & 90.0 & 58.9 & Range \\
C2506 & 2026-05-10 & 3 & 0.0 & -- & Supported \\
\bottomrule
\end{tabular}

\end{table}

Only six determinate-reference cases have both a strict professional opinion
and an audience poll: C2402, C2403, C2404, C2406, C2501 and C2504. The 5/6
versus 3/6 agreement comparison therefore uses precisely those six cases.
The full expert comparison uses 12 determinate-reference cases, while the
full audience comparison uses nine. No uncertainty interval based on
independent random incidents is attached to these selected sets. Repeated
commentators, common programmes and shared footage create potential dependence.

\subsection{Ablations of opinion inclusion and reference scope}
The source-family sensitivity first averages strict views within each
\texttt{source\_family} and then weights those means equally. It produces the
same point indices as person weighting in all 14 scored historical cases.
Most cases are unanimous; the mixed Van Dijk 2023 case has three people in
three retained source families. This invariance is a property of this small
ledger and does not establish independence of its sources.

Adding qualified directional professional views has two separate effects.
Brooks--Cucurella (C2403) becomes tied, and Pope--Gyokeres (C2502) becomes
newly scored. The original 12 strict, determinate-reference cases consequently
have 11 agreements and one abstention. The expanded set has 13 numeric scores,
one tie and 12 decided agreements. Reporting the latter as an improvement
from 11/12 to 12/12 without the change of cases would be misleading.

Adding strict participant and manager opinions is also a different protocol.
It changes the King case from unanimous professional disagreement to a 2/3
opposition share and the Rutter case from unanimous professional support to a
tie. These opinions are preserved as evidence of the participants' positions,
not treated as calibrated independent labels. The released comparison file
contains all alternative $q$ values so that inclusion choices are inspectable.

Acceptable-range institutional statements are never changed merely to agree
with a majority of commentators. Nor does a KMI disagreement about VAR's
intervention threshold automatically reverse a final-action reference.
For C2301, the official published endorsement and reported panel objection
remain a documented institutional process disagreement
\citep{bench_micdup2309,bench_espn2324january}. A separate referee, final-action,
and VAR target is necessary before calculating agreement.

\subsection{Distributions and available-fixture summaries}
The public evidence indices have fixed settings and a range of $[0,90]$.
The audience archive yields the descriptive results in
Table~\ref{tab:audience-archive}. Unknown poll sample sizes prevent expansion
of a percentage into an invented voter count. A single fixture may contribute
several publisher-selected questions, so question means and fixture means
answer different questions.

\begin{table}[htbp]
\centering\small
\caption{Audience archive at the frozen snapshot. ``Oppose'' counts poll
majorities against the final action. Mean index weights published questions
equally; it is not a mean across all league opportunities.}
\label{tab:audience-archive}
\begin{tabular}{@{}lrrrr@{}}
\toprule
Season & Polls & Fixtures & Oppose & Mean index\\
\midrule
2024/25 & 153 & 128 & 66 & 38.83 \\
2025/26 & 137 & 116 & 73 & 40.27 \\
\bottomrule
\end{tabular}

\end{table}

\begin{figure}[htbp]
\centering
\includegraphics[width=\linewidth]{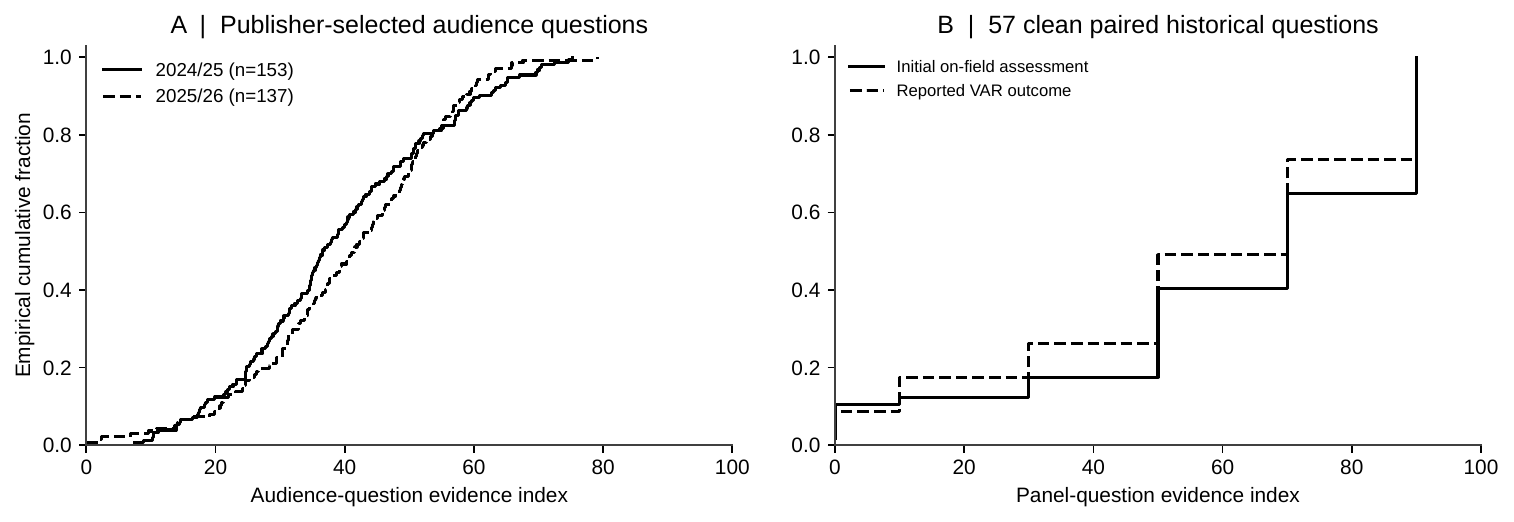}
\caption{Separate empirical distributions for separate protocols. Panel A
contains all 153 and 137 published audience questions. Panel B contains the
57 historical questions with clean paired numeric panel assessments.
The latter is predominantly a reported-error register; it is not a
representative sample of all officiating decisions. No focal percentile is
computed across these incompatible observation protocols.}
\label{fig:benchmark-distributions}
\end{figure}

The mean of the 244 available-poll fixture means is 39.0129, while their sum
divided by all 1,140 fixtures is 8.3501. With 896 unobserved fixtures and
maximum possible index 90, the sharp missing-score envelope is
\[
\left[\frac{9519.15}{1140},
\frac{9519.15+896\times90}{1140}\right]
=[8.3501,79.0870].
\]
The observed-score sum here is 9519.15 to the displayed precision; the
released computation retains the underlying question averages. This is the
application of Proposition~\ref{prop:missing-frame} to a common potential
measurement protocol. It does not identify the score of an unreported match.

One audience question, SQ24\_001, concerns Rogers scoring after an earlier
whistle in Manchester United--Villa. It is retained as the publisher's
recorded final-action question but flagged as an unsuitable proxy for a VAR
review opportunity. Removing it leaves 289 ordinary final-action questions;
its inclusion in the archive distribution is not an assertion that the goal
could legally be awarded after the whistle. The Wolves--Villa Malen question
had a mistaken fixture heading in the source; incident details and the
published official episode resolve the match link. Two other printed
scorelines were corrected against both fixture datasets while retaining the
source strings. These flags are visible in the numeric release.

\subsection{What the full-fixture CSV reports}
\texttt{benchmark\_results/all\_1140\_fixtures.csv} contains every match,
source coverage counts, available panel-role and audience indices, and the
explicit knowledge-status field. Panel fixture summaries first average
questions within a physical event and then average available numeric events;
missing events are not assigned zero. The audience summary averages available
published polls within a fixture. Categorical panel records retain their
categorical status when numerical votes are absent.

The latent Scandalous columns retain the unconstrained $[0,100]$ interval and
an unidentified-certificate status. A factual error judgment alone cannot
supply actual knowledge; an exact descriptive index alone cannot remove that
missing input. Providing those columns distinguishes a completed data join
from a completed end-to-end empirical certificate. It also makes a future
update straightforward: new validated inputs can narrow intervals without
changing the original match frame or erasing provenance.

\clearpage
\section{Targeted experiments on certification modules}
\label{app:certification-experiments}

These synthetic experiments isolate four measurement requirements of the
Scandalous Certification Theorem. Every constructed population has
$s=\Pr(W=1,K=1)=0$: all target mistakes occur without knowledge. A positive
reported score floor is therefore a false certificate. The experiments assess
coverage under specified models; they contain no football observations or
observed labels of an official's knowledge.

\subsection{Design and the meaning of 95\% coverage}

Write $L_n(x)$ for the one-sided Clopper--Pearson lower bound\citep{clopper1934} at
$\alpha=0.05$: $L_n(0)=0$ and
$L_n(x)=F^{-1}_{\mathrm{Beta}(x,n-x+1)}(0.05)$ for $x>0$.
Each baseline uses \emph{one} stochastic bound. Its remaining restrictions
are deterministic truths of the constructed population, so 5\% is the
entire failure budget. For the reported floor
$C=100\pos{e_L+\kappa_L-1}$, coverage here means
$\Pr_{\rm data}\{C\leq\Sc\}=1-\Pr_{\rm data}\{C>0\}\geq0.95$.
This is a separate repeated-sampling guarantee for each construction, not
a simultaneous 95\% guarantee across all four, a posterior probability of
innocence, or 95\% actual knowledge. The theoretical justification and
confidence composition are in Appendix~\ref{app:sct-composition}; the
binomial-testing argument is in Theorem~\ref{thm:exact-test}.

\subsection{Four compatible null populations}

\paragraph{A: reference reliability.}
Set $D=0$, $T=W$, and let $E=\ind\{\widehat T\ne T\}$.
Give $(W,K,E)=(1,0,0),(0,1,1),(0,1,0)$ probabilities
$0.02,0.08,0.90$, respectively. Then $e=0.02$, $k=0.98$,
$\epsilon=0.08$, and $Z=W\mathbin{\mathrm{XOR}}E$ has probability $z=0.10$.
Observe $X\sim\mathrm{Bin}(400,0.10)$ and use $z_L=L_{400}(X)$.
The baseline takes $e_L=\pos{z_L-0.08}$ and $\kappa_L=0.98$;
the ablation replaces $e_L$ by $z_L$. It removes only the reference-error
allowance, leaving the valid confidence bound on disagreement unchanged.

\paragraph{B: success without knowledge on probes.}
Take probe knowledge equal to target knowledge. Give
$(W,K,A)=(0,1,1),(1,0,1),(1,0,0)$ probabilities
$0.60,0.28,0.12$, where $A$ denotes a correct probe response.
Thus $e=0.40$, $k=0.60$, $p=\Pr(A=1)=0.88$, and
$g=\Pr(A=1\mid K=0)=0.70$.
For $X\sim\mathrm{Bin}(400,0.88)$, let $p_L=L_{400}(X)$ and fix
$e_L=0.40$. The baseline uses $\kappa_L=\pos{(p_L-0.70)/0.30}$;
the ablation uses $\kappa_L=p_L$. It incorrectly assumes that a correct
answer requires knowledge, although the probe-success bound remains valid.

\paragraph{C: probe-to-target transport.}
Give $(K_{\rm probe},K_{\rm target},W)=(1,1,0),(1,0,1),(0,0,1)$
probabilities $0.80,0.18,0.02$. Knowledgeable probe responses are correct;
unknowing responses are correct with probability $0.50$.
Hence $k_{\rm probe}=0.98$, $k_{\rm target}=0.80$, $e=0.20$,
$p=0.99$, $g=0.50$, and the transport gap is $\Delta=0.18$.
For $X\sim\mathrm{Bin}(400,0.99)$, set $p_L=L_{400}(X)$ and
$e_L=0.20$. Compare the baseline $\kappa_L=\pos{2p_L-1-0.18}$
with the ablation $\kappa_L=\pos{2p_L-1}$. Only the transport
allowance changes.

\paragraph{D: independent audit units.}
Draw 20 independent units $W_j\sim\mathrm{Bernoulli}(0.05)$, set
$K_j=1-W_j$, and use a perfect reference. Repeat each unit ten times,
creating 200 records with only 20 independent outcomes. With
$Y=\sum_jW_j\sim\mathrm{Bin}(20,0.05)$ and known $\kappa_L=0.95$,
the baseline uses $e_L=L_{20}(Y)$; the ablation uses
$e_L=L_{200}(10Y)$. The target population and recorded outcomes are identical;
only the assumed sampling unit changes.

\clearpage
\subsection{Exact results and reproducibility}

\begin{table}[h]
\centering\small
\caption{First independent-unit count giving a strictly positive floor, and
its exact-model probability. B and C ablated probabilities round to 100\%
but are strictly smaller. All true Scandalous scores are zero.}
\label{tab:certification-stress-exact}
\begin{tabular}{@{}lrrrr@{}}
\toprule
& \multicolumn{2}{c}{First positive count}
& \multicolumn{2}{c}{False certificate (\%)}\\
\cmidrule(lr){2-3}\cmidrule(l){4-5}
Module & Baseline & Ablated & Baseline & Ablated\\
\midrule
A: reference reliability & 51 & 14 & 4.364443 & 99.999976\\
B: probe success & 363 & 257 & 4.932801 & $\approx100$\\
C: transport & 400 & 371 & 1.795055 & $\approx100$\\
D: audit units & 4 & 2 & 1.590153 & 26.416048\\
\bottomrule
\end{tabular}
\end{table}

All baseline false-certificate probabilities are at most 5\%.
Discreteness explains why C and D are especially conservative.
For B and C the ablated probabilities are
$1-2.73855205\times10^{-35}$ and $1-3.92943878\times10^{-17}$.
Expected floors, in score points, are respectively
$0.025802$, $0.093734$, $0.009114$, $0.043688$ under the baselines and
$5.643643$, $24.998081$, $15.495359$, $0.863363$ under the ablations.
They diagnose the magnitude of false certification, not a new estimator of
the true score.

The released script \texttt{run\_exact\_stress.py}
enumerates all counts, producing 2,448 count--variant rows; it uses no Monte
Carlo sampling. For rational $p=a/b$, binomial masses have integer numerators
$\binom nx a^x(b-a)^{n-x}$ and common denominator $b^n$.
The strict positive event is decided by exact tail inversion,
$L_n(x)>t\Longleftrightarrow\Pr_t\{\mathrm{Bin}(n,t)\geq x\}<0.05$.
Thus event probabilities are exact rational sums; beta quantiles and expected
floor values use double precision. An independent survival-function
calculation agrees within $3.34\times10^{-16}$, and the released check verifies
that each joint law sums to one with $s=0$. The CSV and JSON outputs preserve
parameters, thresholds, exact probability fractions, software versions, and
the distinction between exact enumeration and numerical quantiles.

The ablations deliberately invalidate one premise of certification. Their
large changes establish the consequence of that particular failure in these
constructed populations, not its prevalence in football. Establishing the
corresponding premises for live decisions remains a measurement task.

\section{Evaluation protocols and data construction}
\label{app:evaluation-details}
This appendix supplies the data construction, scoring, resampling and panel-enumeration protocols used in Section~\ref{sec:methods}. All analyses use downloaded public files and fixed source snapshots retrieved on 29 November 2026 in America/Chicago time (30 November UTC). The three primary sources have different selection mechanisms and targets; their observations are not pooled into one error rate.

\subsection{Elite-referee clip judgments}
The experiment of \citet{spitz2018speed} provides 5,280 scheduled ratings: 88 elite referees each evaluated 60 tackle clips, with 30 presented in real time and 30 in slow motion. Presentation assignments were counterbalanced. The reference was formed by experienced observers with adjudication of disagreements. They could replay clips and knew the original match decisions. Thus the reference is a distinct human standard, not a physically verified truth label.

We use the public \href{https://osf.io/huprz/}{OSF data}. The canonical clip identifier is obtained with the authors' join on \texttt{clip\_set}, \texttt{clip\_nr}, and the reference label. Participant number is unique only within country, so reviewer identity combines country and participant number. The resulting panel has exactly one scheduled response per person--clip combination. Eight verdicts are missing, leaving 5,272 ratings. The analysis categories are no card (NC), yellow card (YC), and red card (RC); the 60 references comprise 6 NC, 36 YC, and 18 RC.

\paragraph{Held-out-target-rating score.}
For each valid response \(D_{ij}=Y_{ij}\), let \(n_i\) be the number of valid ratings on clip \(i\), and let all reviewer sums range over valid responses only. Remove that response from the panel and calculate
\[
q_{ij}=1-\frac{n_{i,D_{ij}}-1}{n_i-1},
\qquad W^{\rm ref}_{ij}=\ind\{D_{ij}\ne T_i^{\rm ref}\}.
\]
This is the count-based implementation of~\eqref{eq:crowdscore};
$n_{i,D_{ij}}$ is the number of valid responses choosing the target action.
Both the disagreement score and the panel-size calculations pool real-time and slow-motion ratings. Their panels therefore mix presentation conditions; they are not condition-matched reviews. The reference label is used to evaluate \(q_{ij}\), not to construct it. The clip-mapping join uses a reference field only as an identification key. This is a laboratory analogue of auditing a target decision, because the released ratings do not include a categorical actual match ruling.

\paragraph{Discrimination, calibration, and review budgets.}
We report AUC and the Brier score \(N^{-1}\sum_{ij}(q_{ij}-W^{\rm ref}_{ij})^2\) \citep{brier1950}. Reliability displays compare mean scores with observed reference disagreement in five fixed bins of width 0.2. For audit budgets, ratings are ordered by decreasing \(q\). If a budget cuts through a tied score group, we include the same fractional share of that group's positives and negatives. This is the expected result of random tie-breaking, not a claim to identify which tied records would be selected. We report precision, recall, and lift relative to the dataset's reference-disagreement prevalence.

The raw score has no fitted parameters. As a limited extension of the initial descriptive pilot, we fit a two-parameter logistic recalibration on the other 59 clips and predict the held-out clip. All target ratings from a clip are excluded from that calibration fit. A training-fold prevalence provides a cross-fitted constant comparator. The specification is fixed before calculating this extension, but the overall study is exploratory and was not preregistered. This analysis tests calibration transfer across observed clips while retaining the same reviewer pool; it is not external validation on a new competition.

For the original raw-score AUC, we use 4,000 bootstrap resamples of complete clips. This retains within-clip dependence and conditions on the observed reviewer pool. It does not account for every source of uncertainty, notably the sampling of new reviewers, the reference's fallibility, or the selected-clip design. Fold-specific constants can exhibit an artificial pooled AUC because training prevalence is mechanically related to held-out prevalence; Brier score is the useful comparator for that baseline.

\paragraph{Panel-size fidelity.}
For each clip, let \(\mathbf n_i=(n_{i,NC},n_{i,YC},n_{i,RC})\). A random size-\(m\) panel drawn without replacement has category counts \(\mathbf v\) with
\begin{equation}
\Pr(\mathbf v\mid \mathbf n_i,m)
=\frac{\prod_{c}\binom{n_{ic}}{v_c}}{\binom{n_i}{m}},
\qquad \sum_c v_c=m.
\label{eq:hypergeom}
\end{equation}
We enumerate this distribution exactly. A unique plurality produces a verdict; ties abstain. With $V_{im}$ denoting that verdict and $\bot$ an abstention, define
\begin{equation}
F_{\rm ref}(m)=\frac{1}{I}\sum_{i=1}^{I}\Pr(V_{im}=T_i^{\rm ref}),
\quad C(m)=\frac{1}{I}\sum_{i=1}^{I}\Pr(V_{im}\ne\bot),
\quad F_{\rm decided}(m)=\frac{F_{\rm ref}(m)}{C(m)}.
\label{eq:fidelity}
\end{equation}
The conditional quantity is defined when $C(m)>0$. We report reference matches per clip, coverage, and conditional agreement among decided panels separately. Averaging is equally weighted across clips. These are finite-population calculations from observed votes, not new experimental panels or an independence model for football fans.

\subsection{Paired international match decisions}
The study of \citet{spitz2021var} reports 9,732 checks in 2,195 matches across 13 national associations during 2017 through mid-2018. It excludes 638 non-unanimous reference cases from correctness calculations. We analyze \texttt{Sheet3} of the public \href{https://osf.io/c3agk/}{OSF workbook}: 9,094 complete unique cases, 2,118 represented match IDs, and 251 numeric referee IDs. The fields \texttt{INITIAL} and \texttt{FINAL} encode agreement with the committee reference, not the substantive action categories. No direct knowledge or incentive variable is present.

We reproduce the paired transition counts and event-weighted rates. For uncertainty under a cluster-sampling model, 50,000 whole-match bootstrap draws preserve each initial/final pair and recompute pooled ratios. A whole-referee resampling provides a sensitivity analysis. These intervals describe sampling variation under the resampling assumptions, not selection bias or error in committee judgments. The paired comparison is not a randomized causal estimate of VAR's total effect.

\subsection{Official Premier League KMI reports}
We extract all published decision rows from the full PDFs for rounds 1--10 of 2026/27 \citep{kmi_methodology,kmi_round01,kmi_round02,kmi_round03,kmi_round04,kmi_round05,kmi_round06,kmi_round07,kmi_round08,kmi_round09,kmi_round10}. The dataset contains 296 decision-assessment rows from 94 represented matches. A single physical incident can create multiple questions. There are 222 referee, 73 assistant-referee, and one fourth-official rows. The article's cumulative referee total of 223 incorporates that fourth-official question.

The PDFs explicitly label vote columns as correct/incorrect. We use those columns rather than infer order from article prose. All 296 on-field pairs sum to five; all 291 present VAR vote pairs also sum to five. Seven rows are VAR-inapplicable, including two with numerical placeholders; those placeholders are excluded from applicable comparisons. Row counts were independently reconciled against extracted text.

The panel collectively discusses incidents before voting, and the list of incidents is selected under the official KMI process \citep{kmi_methodology}. We therefore use vote fractions descriptively, without treating votes as independent accuracy trials. The reported overturn indicator is an outcome change, not a complete record of reviews. The VAR outcome column can describe the overall review result, so it is not automatically the correctness of a recommendation by an individual VAR. We do not derive final substantive correctness from those fields alone.

\subsection{Dated public-verdict case study}
The Arsenal--Manchester City case uses a separate documentary snapshot through 29 November 2026, 19:35 CST (30 November, 01:35 UTC). The unit is one attributable person--proposition pair, with repeated statements deduplicated and qualified or unclear positions retained. Named individuals, match participants, official target decisions and one collective analyst remain distinct. This sample is not pooled with the referee experiment or used to estimate reviewer accuracy. Section~\ref{sec:case-study} applies the model; Appendix~\ref{app:case-evidence} supplies the event map, coding and observation limits. The conditional case calculations specify their assumptions separately from the retrieved positions.

\subsection{Additional sources and reproducibility}
The author-linked SoccerNet-XFoul archive \citep{held2024xvars} provides actual free-text referee assessments. The downloaded release contains 20,516 question--answer records across 3,621 action paths, differing from the larger publication headline. It lacks stable reviewer identifiers and a separate correctness reference, so it is catalogued rather than used for probability calibration. The monitor-process dataset of \citet{walker2026} retains 233 overturns and 12 maintains, but does not adjudicate correctness. FIFA's 2018 summary supplies aggregate performance figures rather than an incident-level knowledge label \citep{fifa2018}.

The source manifests record URLs, file hashes, field mappings, and exclusions. The code package separates retrieval from statistical analysis and includes the precomputed figures required for compilation. Details of missing values, scope discrepancies, and independent numerical checks appear in Appendix~\ref{app:data}.

\section{Empirical diagnostics and secondary comparisons}
\label{app:empirical_diagnostics}

This appendix retains the detailed audit yields, paired outcomes, official feedback, calibration, panel-size and viewing-condition results underlying Section~\ref{sec:results}. All figures and estimates reuse the audited saved results; the display revision does not refit models, resample observations, or add data.

\begin{figure}[htbp]
\centering
\includegraphics[width=\linewidth]{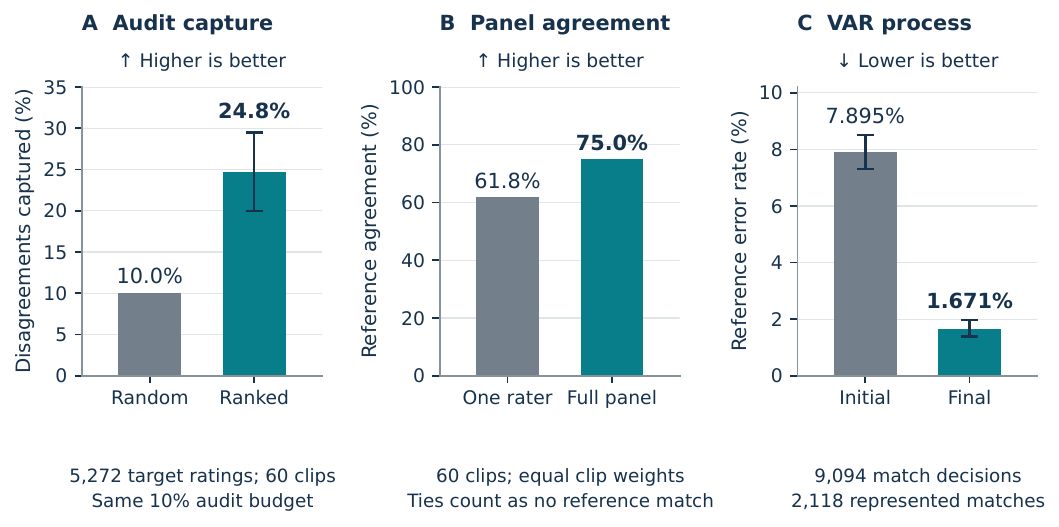}
\caption{Retained empirical overview, with distinct populations and axes:
audit capture in the referee experiment; finite-pool panel agreement; and
initial/final reference error in the VAR cohort. These measure observable
verdict and process components, not latent knowledge.}
\label{fig:empirical_overview}
\end{figure}

\subsection{Audit-budget curves and uncertainty}
\label{app:audit-yield}
Of 5,272 valid target ratings, 2,016 disagree with the separate study reference and 3,256 agree, giving a reference-disagreement prevalence of 38.24\%. Excluding the target rating from its own crowd score, raw disagreement achieves AUC 0.8322, with a 95\% whole-clip bootstrap interval of 0.7330--0.9216. Its Brier score is 0.16185, compared with 0.23617 for the best constant in the same evaluation sample. The latter is a descriptive baseline, not an independently estimated prospective prediction.

\begin{figure}[tbp]
\centering
\includegraphics[width=\linewidth]{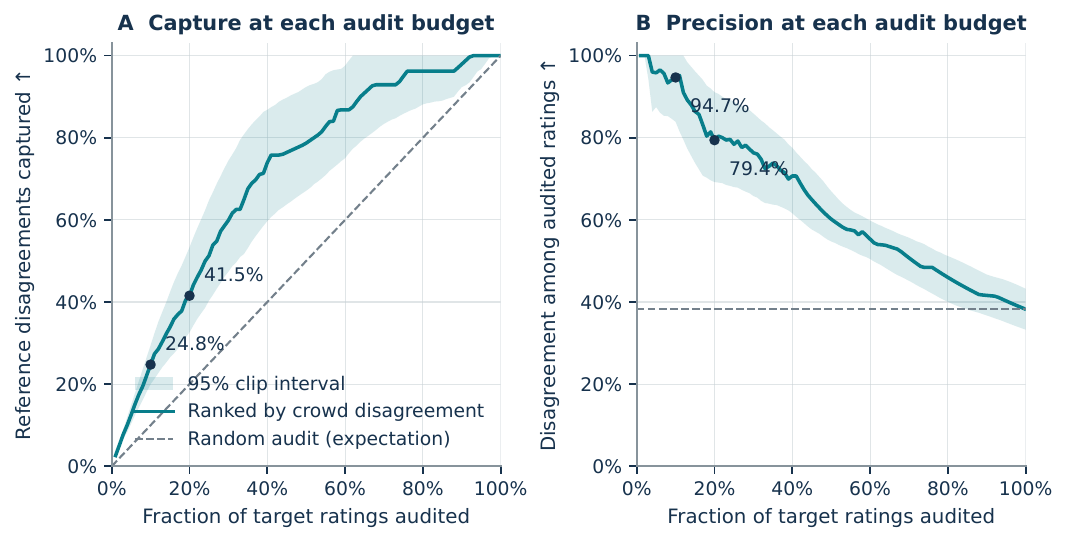}
\caption{Audit utility of the raw crowd score. Left: the share of all reference disagreements captured at each audit budget. Right: the proportion of audited target ratings that disagree with the reference. Higher values are favorable on both vertical axes; the horizontal axis is a resource budget. The random-audit curves are expectations. Shading gives the saved pointwise 95\% whole-clip bootstrap intervals, not simultaneous bands. Fractional boundary ties make the curve deterministic without using reference labels to break ties. The units are experimental ratings, not independent match incidents or intentional offenses.}
\label{fig:audit_budget}
\end{figure}

At a 10\% audit budget, the highest-scoring ratings have 94.69\% precision against the reference and contain 24.76\% of all reference-disagreeing ratings: a lift of \(2.476\) over random selection. At a 20\% budget, precision is 79.42\%, capture is 41.54\%, and lift is \(2.077\). Figure~\ref{fig:audit_budget} retains the complete budget curves. When a budget intersects a tied score, every member of the boundary tie receives the same fractional inclusion weight; this is the expected yield of label-blind random tie-breaking, rather than favorable selection within a tie.

The whole-clip interval for top-10\% capture is 19.97--29.49\%, and that for precision is 83.89--100\%. The corresponding top-20\% intervals are 32.60--53.32\% and 69.22--91.09\%. These intervals condition on the observed reviewer pool and selected clips. They support prioritization within this dataset, without estimating the yield of a representative match-investigation program.

\subsection{Paired VAR outcomes and cluster sensitivity}
\label{app:var-detail}
The international VAR cohort reproduces 141 incorrect-to-incorrect, 577 incorrect-to-correct, 11 correct-to-incorrect, and 8,365 correct-to-correct pairs. Initial reference error is \(718/9094=7.8953\%\), and final reference error is \(152/9094=1.6714\%\). The paired reduction is 6.2239 percentage points, with a whole-match bootstrap interval of 5.6911--6.7701 points. A whole-referee sensitivity interval is 5.6887--6.7992 points.

\begin{figure}[tbp]
\centering
\includegraphics[width=\linewidth]{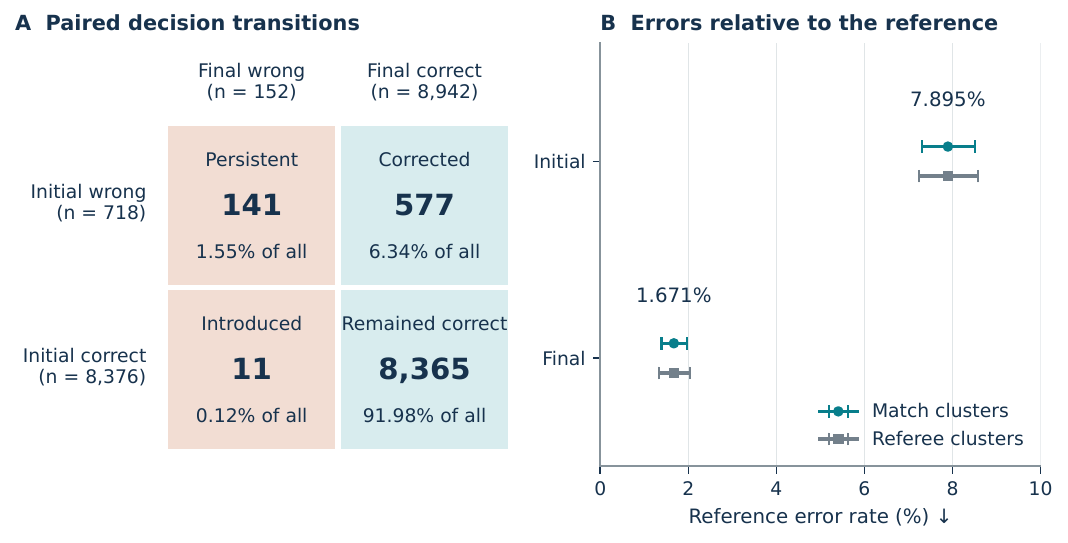}
\caption{Paired decisions before and after the VAR process. Left: complete transition counts, with each percentage using all 9,094 retained decisions. Right: initial and final reference-error rates; lower is better. The two intervals reuse the saved 95\% percentile results from 50,000 whole-match draws and 50,000 whole-referee sensitivity draws. The original study excluded disputed reference judgments. These descriptive transitions are not randomized causal effects, measures of individual responsibility, or knowledge labels.}
\label{fig:var}
\end{figure}

Of the 718 initial errors, 577 (80.36\%) are corrected. Of 8,376 initially correct decisions, 11 (0.1313\%) become incorrect. A single initial-error total therefore conceals both correction and the distinction between persistent and introduced final errors. These are outcome transitions relative to the study's human reference. Attributing a knowing error to a particular official requires the role, required action, and process evidence in the framework; the transitions alone do not supply them.

\subsection{Official process feedback and vote strength}
\label{app:kmi-detail}
Fifty of the 296 official KMI decision-assessment rows are opposed by the panel majority on field. Three are VAR-inapplicable, leaving 47. Of these, 29 have an overturn and a supported VAR outcome, one has an overturn and an opposed VAR outcome, 12 have no overturn and a supported VAR outcome, and five have no overturn and an opposed VAR outcome.

The 12 no-overturn/supported-VAR rows show why an audit must distinguish the original call from the review duty. In the round-1 Brighton--Aston Villa question at 78:53, four panel members oppose the initial no-penalty decision, while three support non-intervention \citep{kmi_round01}. In the round-10 Arsenal--Hull question at 41:02, the narrative supports the review recommendation but opposes the final outcome; the recorded overturn indicator is N \citep{kmi_round10}. A review can therefore occur without an outcome change, and an assessment of the VAR outcome need not isolate the recommendation's correctness.

Reported overturns are more frequent among unanimously opposed initial decisions: 23 of 28, compared with 4 of 10 at three opposing votes and 3 of 9 at four. In the referee-only subset the corresponding fractions are \(9/13\), \(4/10\), and \(2/8\). This association is descriptive and depends partly on role composition, incident type, and possible hindsight. It is not a calibration experiment for panel truth and does not convert panel agreement into measured official knowledge.

\begin{figure}[htbp]
\centering
\includegraphics[width=\linewidth]{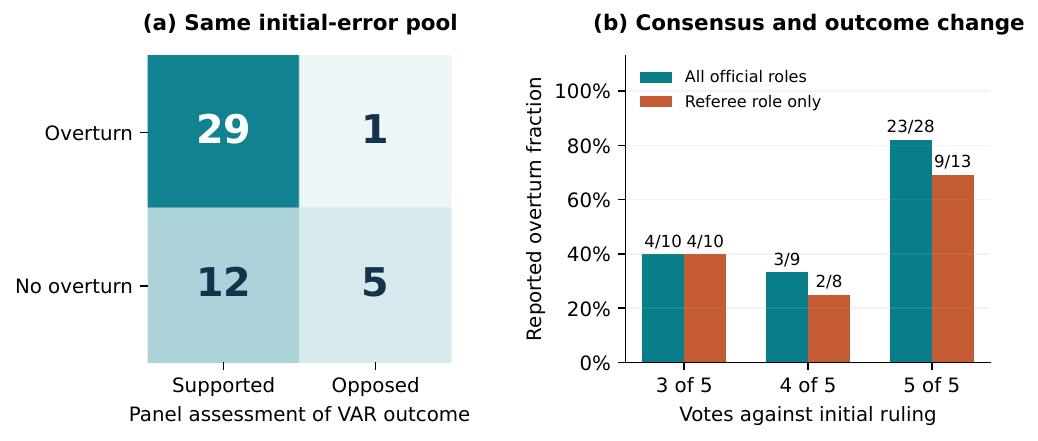}
\caption{Separate on-field and VAR outcome judgments among 47 applicable
questions judged initially wrong by panel majority. Twelve supported
non-overturns illustrate why an on-field error does not imply a VAR error.
The right panel retains the descriptive overturn fractions by vote strength;
review occurrence and outcome change are different process variables.}
\label{fig:kmi}
\end{figure}

\subsection{Discrimination and raw-score reliability}
\begin{figure}[tbp]
\centering
\includegraphics[width=\linewidth]{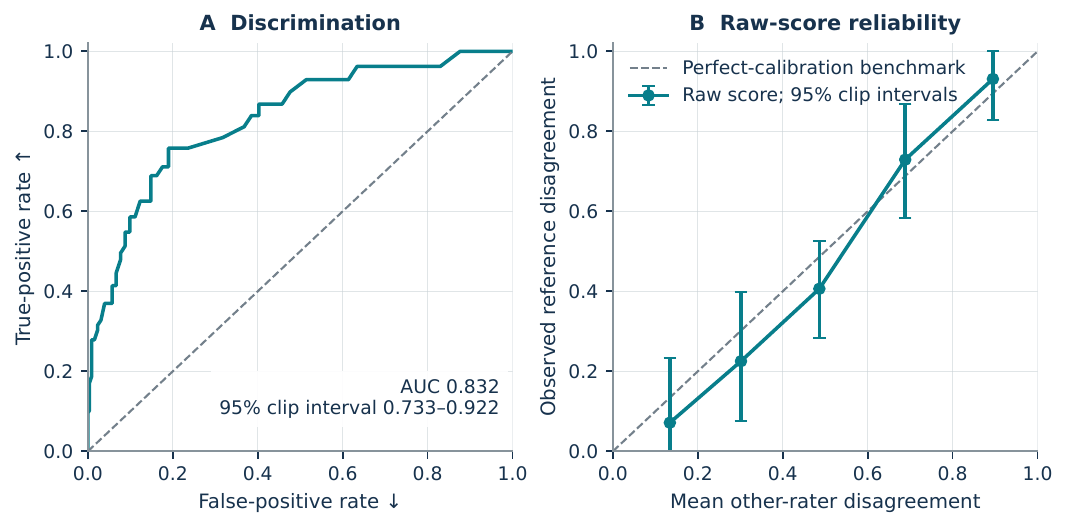}
\caption{Discrimination and reliability of the crowd component on 5,272 experimental target ratings. Each target is excluded from the votes used to score it and evaluated against the distinct study reference. On the ROC axes, a higher true-positive rate and a lower false-positive rate are favorable; on the reliability plot, closeness to the diagonal is favorable. The AUC interval and pointwise reliability bars resample whole clips, conditional on the same reviewer pool. Neither reference agreement nor calibration establishes objective truth or actual knowledge.}
\label{fig:roc_reliability}
\end{figure}

Figure~\ref{fig:roc_reliability} separates ranking performance from probability reliability. Observed reference disagreement increases from 7.1\% in the lowest raw-score bin to 93.1\% in the highest, but proximity to the reliability diagonal is a different property from high AUC. Table~\ref{tab:reliability} preserves the exact bin counts and rounded means.

\begin{table}[tbp]
\centering\small
\caption{Raw-score reliability in fixed bins. The final two columns are compared for calibration, so neither has an independent higher-is-better interpretation.}
\label{tab:reliability}
\begin{tabular}{@{}lrrr@{}}
\toprule
Other-rater disagreement & Ratings & Mean score & Reference disagreement\\
\midrule
0--20\% & 1,064 & 13.4\% & 7.1\%\\
20--40\% & 1,594 & 30.2\% & 22.5\%\\
40--60\% & 1,260 & 48.6\% & 40.6\%\\
60--80\% & 949 & 68.8\% & 72.9\%\\
80--100\% & 405 & 89.5\% & 93.1\%\\
\bottomrule
\end{tabular}
\end{table}

\subsection{Leave-one-clip-out calibration}
For held-out clip \(i\), the two-parameter sigmoid fitted on the other 59 clips is
\begin{equation}
\widehat p_{-i}(q)=
\frac{1}{1+\exp\{-(\widehat a_{-i}+\widehat b_{-i}q)\}}.
\end{equation}
The specification has no feature selection or tuning. Table~\ref{tab:calibration} shows its small Brier reduction and lower pooled AUC. Every fitted slope is positive, between 6.479 and 7.672, so within-clip rankings are preserved. Pooled rankings can still change because different calibrators shift scores across clips; one common strictly increasing transformation would preserve AUC.

\begin{table}[tbp]
\centering\small
\caption{Calibration extension. Arrows indicate the favorable direction; bold marks the best observed value among comparable entries in each column, without asserting superiority under sampling uncertainty. LOCO denotes leave one complete clip out.}
\label{tab:calibration}
\begin{tabular}{@{}lrr@{}}
\toprule
Score & Brier loss $\downarrow$ & Pooled AUC $\uparrow$\\
\midrule
Raw crowd disagreement & 0.16185 & \textbf{0.83221}\\
Best constant in the same sample & 0.23617 & 0.50000\\
LOCO training-prevalence constant & 0.23755 & ---\\
LOCO sigmoid & \textbf{0.16021} & 0.81673\\
\bottomrule
\end{tabular}
\par\smallskip
\begin{minipage}{\linewidth}\footnotesize
The same-sample constant is a descriptive optimum on these outcomes. The LOCO constant is assessed by Brier loss: its varying training prevalences make its pooled AUC a fold-composition artifact, so that AUC is not interpreted as predictive skill.
\end{minipage}
\end{table}

\begin{figure}[tbp]
\centering
\includegraphics[width=\linewidth]{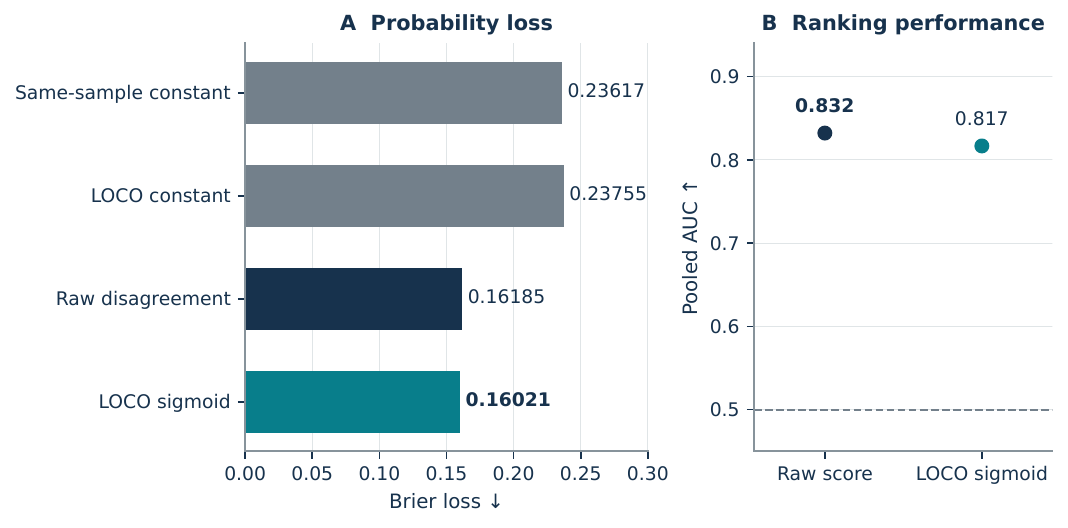}
\caption{Calibration has a loss--ranking tradeoff. The held-out-clip sigmoid reduces Brier loss only slightly and lowers pooled AUC. The two constant comparators are displayed for probability loss. Arrows mark the favorable direction; bold point labels mark the numerical best within each displayed metric. Raw disagreement remains the audit-ranking rule and was not replaced after inspecting these results.}
\label{fig:calibration_comparison}
\end{figure}

The Brier reduction is 0.00163, approximately 1.01\% of the raw loss. The saved clip-bootstrap interval for that reduction is \(-0.01514\) to \(0.01683\). Those replicates resample already fitted cross-validation scores without refitting the models. The interval therefore measures conditional variability of the observed losses, omitting additional training uncertainty; it is not a general test of a superior calibration procedure.

\subsection{Panel size, coverage, and shared disagreement}
The complete panel matches the reference as a unique plurality on 45 of 60 clips (75.0\%), compared with 61.77\% for a randomly selected valid individual rating under equal-clip weighting. The paired gain is 13.23 percentage points, with a saved 95\% whole-clip interval of 5.62--20.78 points, conditional on the same reviewer pool. Weighting individual ratings instead yields 61.76\% agreement. Fourteen clips have a different unique plurality and one is tied; among the 59 decided clips, agreement is 76.27\%.

Exact finite-pool calculations give reference-match probabilities of 67.14\%, 70.52\%, and 74.12\% for panel sizes 5, 9, and 31 when ties abstain. The resulting coverage tradeoff is material: a two-reviewer panel decides only 57.29\% of clips, even though agreement conditional on a decision is 73.25\%. Thus unconditional agreement and agreement among decided cases must be reported separately. Figure~\ref{fig:panel_size} in the appendix displays both quantities and the abstention rate.

Figure~\ref{fig:panel_size} uses exact multivariate-hypergeometric calculations: each panel is drawn without replacement from a clip's observed votes, and results are averaged equally over clips. Ties abstain. These are finite-pool summaries of the sampled elite referees, not predictions for an unselected household or fan audience. The drop in unconditional reference agreement from panel size one to two is explained by tie abstention, not a claim that extra information worsens an individual's judgment.

\begin{figure}[tbp]
\centering
\includegraphics[width=\linewidth]{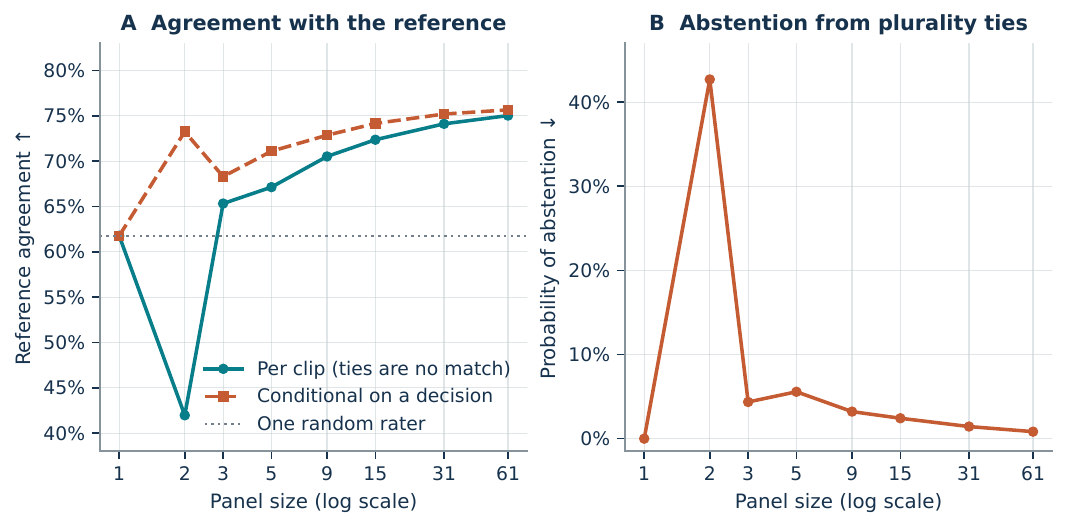}
\caption{Panel agreement and decision coverage answer different questions. Left: reference agreement per clip, counting ties as no match, and agreement conditional on a decision; higher is favorable for each stated denominator. Right: abstention caused by plurality ties; lower means greater coverage. Probabilities are exact draws from the observed vote pools, with equal clip weighting. Panel composition, reference error, and the selected-clip design remain fixed.}
\label{fig:panel_size}
\end{figure}

In the consensus stress case, clip 38 receives 76 yellow-card, 11 red-card, and one no-card vote, while the reference is red. Its 86.36\% yellow-card consensus demonstrates that agreement need not imply agreement with the reference, and does not prove the reference correct. Viewing conditions also alter responses: among yellow-card-reference trials, 171 of 1,580 valid real-time ratings are red (10.82\%), compared with 311 of 1,583 slow-motion ratings (19.65\%). These pooled descriptive fractions retain their original valid-rating denominators.

\begin{figure}[tbp]
\centering
\includegraphics[width=\linewidth]{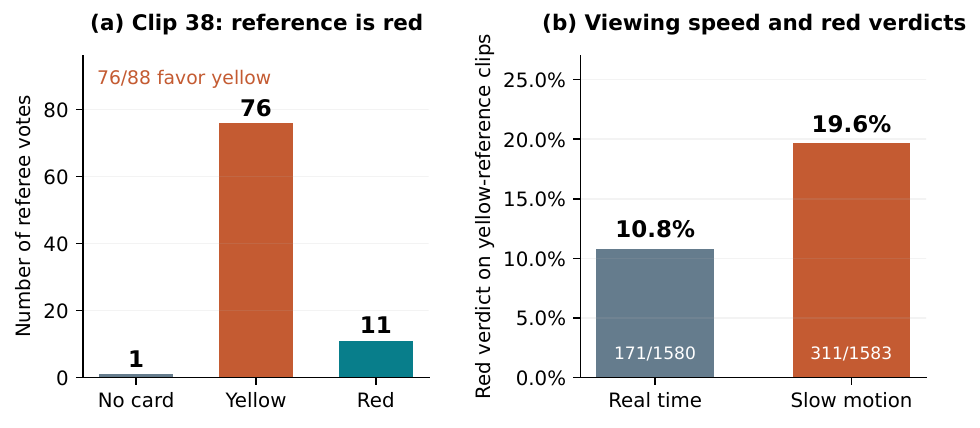}
\caption{Two limits to treating crowd consensus as certainty. Left: a strong plurality disagrees with the human reference on clip 38. Right: red-card responses differ by presentation speed among yellow-reference trials in the original counterbalanced experiment. Counts are valid ratings; the right panel is a descriptive comparison, not an independently sampled match population. Neither panel measures actual knowledge at the time of a real officiating decision.}
\label{fig:stress}
\end{figure}

\subsection{Conditional power and assumption sensitivity}
\label{app:power-design}
\subsubsection{Synthetic design calculation}

\begin{figure}[tbp]
\centering
\includegraphics[width=\linewidth]{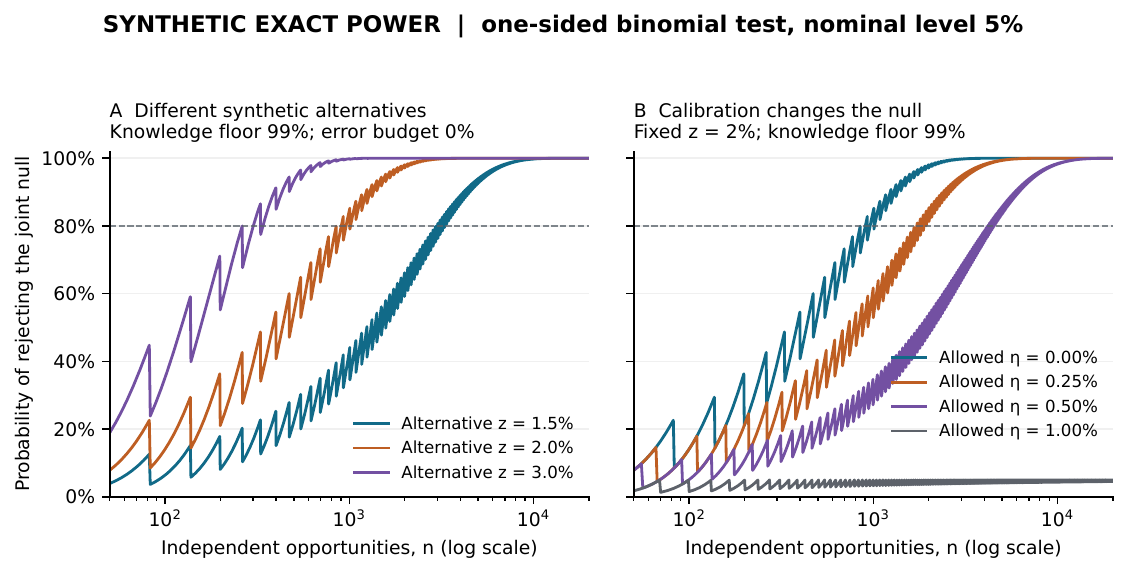}
\caption{\textbf{Synthetic conditional power.} Left: different iid
reference-disagreement alternatives under a $1\%$ null ceiling. Right:
holding $z=2\%$ fixed, increasing the \emph{allowed} reference-error budget
broadens the null; this panel does not inject simulated label errors.
At $\eta=1\%$ and $\kappa=99\%$, $p_0=z=2\%$, so rejection remains at most
$5\%$ regardless of sample size. Sawtooth features arise because the integer
critical count changes discretely: exact power need not be monotone in $n$.
The dashed horizontal line marks $80\%$ power.}
\label{fig:synthetic-power}
\end{figure}

Figure~\ref{fig:synthetic-power} evaluates~\eqref{eq:exact-power} exactly;
there is no Monte Carlo error. The parameters $\kappa=0.99$ and
$\eta=0$ are hypothetical, giving $p_0=0.01$ at nominal level $\alpha=0.05$.
The alternative reference-disagreement probabilities are $0.015$, $0.020$,
and $0.030$. One synthetic family realizing these alternatives sets
$\Pr(W=1,K=0)=0.01$, $\Pr(W=1,K=1)=z-0.01$, and uses a perfect reference.
This construction demonstrates logical feasibility; it supplies no evidence
that real officials or panels satisfy those parameters.

\begin{table}[tbp]
\centering
\caption{Exact power in a synthetic iid design with $p_0=0.01$ and nominal
level $5\%$. Percentages are rejection probabilities, not estimated
probabilities of intentional misconduct.}
\label{tab:synthetic-power}
\begin{tabular}{rrrrrr}
\toprule
$n$ & Critical count & Null rejection & $z=1.5\%$ & $z=2\%$ & $z=3\%$\\
\midrule
500  & 10 & 3.11\% & 22.23\% & 54.33\% & 93.31\%\\
1000 & 16 & 4.79\% & 43.19\% & 84.61\% & 99.83\%\\
2000 & 29 & 3.36\% & 59.80\% & 97.18\% & $>99.99\%$\\
5000 & 63 & 4.16\% & 93.03\% & $>99.99\%$ & $>99.99\%$\\
\bottomrule
\end{tabular}
\end{table}

At $n=1000$, sixteen reference disagreements suffice for rejection in this
specified design, and power at $z=2\%$ is $84.61\%$.
This is a conditional detection-power statement, not an empirical validation
of intent. Match-level clustering, repeated reviewers, selected KMI inclusion,
uncertain qualification transport, and estimated reference accuracy require
their own sampling and calibration analysis before these sample sizes are
used operationally.

\subsubsection{How strong must the knowledge and reference guarantees be?}
\begin{figure}[tbp]
\centering
\includegraphics[width=0.88\linewidth]{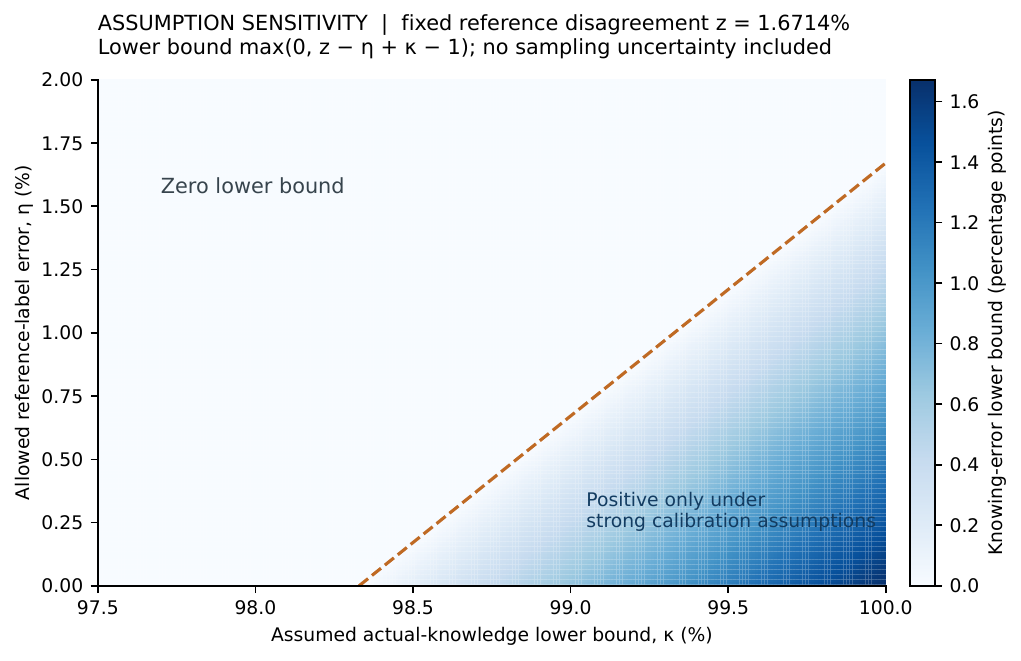}
\caption{\textbf{Assumption sensitivity, not an intent estimate.}
For the illustrative fixed reference-disagreement rate $z=0.016714$, the
surface shows $\pos{z-\eta+\kappa-1}$. The orange boundary is
$\eta=z+\kappa-1$. A positive value requires a knowledge floor above
$98.3286\%$ even at $\eta=0$; each additional percentage point of allowed
reference error raises that threshold by one percentage point.
The plot treats $z$ as fixed and includes no sampling uncertainty. Neither
$\kappa$ nor $\eta$ is estimated from the football datasets.}
\label{fig:assumption-sensitivity}
\end{figure}

The final reference-disagreement rate in the international study is
$152/9094=0.0167143$. Figure~\ref{fig:assumption-sensitivity} uses the rounded
value $z=0.016714$ only as a numerical anchor for the bound
$\pos{z-\eta+\kappa-1}$. It is not a knowing-error estimate for that study:
its released outcome records do not establish the required role-specific
attribution, actual knowledge, or reference-error budget.

For this fixed illustrative rate and a perfect reference, a floor of
$\kappa=0.99$ gives a lower bound of $0.006714$, or $0.6714$ percentage points.
Allowing a reference-error budget of $\eta=0.005$ reduces the bound to
$0.001714$, or $0.1714$ points; allowing $\eta=0.01$ reduces it to zero.
Equivalently, positivity requires $\kappa>1-z+\eta$. If $\kappa$ is only a
required standard, the same numbers bound the sum of knowing error and
qualification shortfall, not knowing error alone. Sampling uncertainty would
further replace the observed rate with an appropriate lower confidence bound.

\clearpage
\section{Data audit and reproducibility details}
\label{app:data}
\subsection{Source normalization}
For the clip experiment, the reference map has 120 set/number combinations but only 60 canonical clips. Joining only on a raw clip number or treating each set/number pair as a different event would produce incorrect panel sizes. The verified join produces 5,280 distinct person--clip combinations. NC combines the original no-foul and foul-without-card reference categories. Missing responses are excluded from valid-rating scores; reproduction of the original authors' assigned-trial denominator is retained separately in the code.

The international workbook has multiple sheets. The primary \texttt{Sheet3} contains exactly 9,094 complete rows and reproduces the published correctness counts. \texttt{Sheet2} is a long-form representation of the same paired observations. \texttt{Sheet1} contains 9,384 nonempty records and 293 entirely blank formatted rows. Its additional 290 observations are labeled FIFA (236), Brazil (21), Qatar (16), CONMEBOL (9), and Turkey (8). These are outside the published 13-association scope and are not the 638 disputed cases excluded from correctness analysis. They are not pooled into the primary analysis. One numeric referee identifier has capitalization variants in the name string; clustering uses identifiers.

For KMI reports, the extracted question counts by round are 29, 27, 28, 29, 27, 27, 27, 30, 40, and 32, totaling 296. Eleven match/time groups contain more than one question. Seven records are marked VAR-inapplicable; two nevertheless have numerical vote placeholders. The extraction retains source values, normalizes time separately, flags spelling or applicability anomalies, and retains page and table-row provenance. A documented review without overturn is flagged as positive evidence, without claiming that all reviews have been comprehensively identified.

\subsection{Independent computational verification}
The paired VAR counts were checked against the original workbook, with source hashes unchanged. The crowd AUC was recomputed after expanding all 5,272 valid ratings using the average-rank identity, independently of the grouped weighted calculation. Brier scores and the five-reviewer hypergeometric calculation were independently reproduced. Exact theory calculations are accompanied by scripts and diagnostic assertions. These checks verify the calculations conditional on the source data; they do not establish that the references are objective truth.

\subsection{Reproduction}
The Overleaf project compiles from \texttt{main.tex} with pdfLaTeX and BibTeX using the supplied figures. No network access, shell escape, Python execution, or raw-data download is required to compile the manuscript. The \texttt{reproducibility} directory separately contains retrieval instructions, code, data dictionaries, and derived results. Original research inputs are fetched from their public sources and verified against recorded hashes. The manuscript's main figures are vector PDF files, with PNG previews included in the reproduction outputs.

The primary statistical scripts record deterministic seeds. The original crowd intervals use 4,000 whole-clip bootstrap draws with seed 20261129. The VAR analysis uses 50,000 cluster draws with seed 20261130. Binomial power curves are analytical rather than Monte Carlo estimates. Rebuilding the figures is separate from compiling the paper, so an Overleaf user can edit the manuscript immediately without installing the analysis environment.

\subsection{Additional data access notes}
The SoccerNet-XFoul annotation archive was publicly downloadable without accepting the separate video-access agreement; no video clips were downloaded for this study. Its release lacks stable reviewer identities, and some experience fields contain invalid values. The monitor-process file has 1,535 rows but 1,516 distinct match identifiers because its rows mix non-review matches and individual review events. Its 245 retained consultation outcomes are 233 overturns and 12 maintains; five cases without an initial ruling were already excluded from the released analysis file. Neither source supplies a latent-knowledge label.

The publicly downloaded files are catalogued by hash and retrieval timestamp. Some timestamps are in UTC and therefore fall on 30 November, while the manuscript date is 29 November in America/Chicago local time. Source records remain unchanged. No source is treated as a FIFA misconduct database merely because its research context involves FIFA or IFAB.

\section{Match-case evidence and conditional calculations}
\suppressfloats[t]
\label{app:case-evidence}

\subsection{Event coverage and provenance}
The case study retains seven candidate physical event clusters
(Table~\ref{tab:case-events}). A cluster can contain several legal questions;
it is not a count of established mistakes. In particular, the two grounds
for challenging the equaliser and the stages of the final corner overlap.
The early offside outcome adverse to Arsenal is retained without asserting
that it was erroneous. This remains an incomplete opportunity inventory.

\begin{table}[htbp]
\centering\small
\caption{Reported event clusters. Clock labels come from reports, not verified
video timestamps. Inclusion identifies a question for review, not a proved
officiating error.}
\label{tab:case-events}
\begin{tabularx}{\linewidth}{@{}p{.48in}p{1.12in}LL@{}}
\toprule
Clock & Event & Recorded outcome & Question retained\\
\midrule
$\sim$7 & Bruno--Fern\'andez & Play continued & Foul first; only then possible denial of an obvious goalscoring opportunity. Broadcaster lead only.\citep{case_tnt}\\[.55em]
9 & Havertz finish & Disallowed for offside & Tzolis position in the buildup; no erroneous decision established.\citep{case_plreport,case_cityreport}\\[.55em]
18 & Timber--Doku & No dismissal & Contact, caution, direct red and VAR threshold are distinct.\citep{case_bbcanalysis,case_cityreport}\\[.55em]
$\sim$53 & Bruno--Doku & No further sanction reported & Direct-red interpretations conflict; a possible second caution is another question.\citep{case_bbcanalysis,case_archivo_bruno}\\[.55em]
$\sim$81 & Dowman--Gu\'ehi & No booking & Possible caution reported; no established direct-red claim or VAR error.\citep{case_tnt}\\[.55em]
83 & Timber equaliser & Goal confirmed & Separate goalkeeper-foul and scorer-handball grounds.\citep{case_plmc83}\\[.55em]
90+6 & Final corner & No penalty or OFR & Earlier Gu\'ehi--Raya contact, isolated handball, correct restart and review duty.\citep{case_plmc96,case_archivo_phase}\\
\bottomrule
\end{tabularx}
\end{table}

The match finished 2--2 at the Emirates on 29 November 2026. John Brooks was the referee and Darren England the VAR. The final penalty check is officially labelled 90+6 minutes, often reported as the 97th minute.\citep{case_appointments,case_plreport,case_plmc96} The documentary snapshot closes at 01:35 UTC on 30 November (19:35 CST on 29 November).

The source package catalogues nine public clip pages. One published still was
inspected; no video or audio was independently reviewed. Documentary reports
cannot establish the complete viewing sequence, all available angles or
what an official understood at a particular time. Original articles,
photographs and videos are not redistributed; the package contains derived
records, source links and provenance.

\subsection{Person-level coding and dependence}
The 22 people comprise three former officials, 12 pundits, three journalist
analysts and four match participants or managers. There are 53 unique
person--proposition pairs across 13 propositions, including 36 clear
directional records. The four additional Archivo VAR positions are from one
collective account with no verified named author for these posts. Public
oEmbed responses verify the account's published text and date, not the
accuracy of its interpretation or the underlying media.
\citep{case_archivo_phase,case_archivo_bruno}

The 13 clear penalty-support statements comprise three former officials, seven pundits, one journalist analyst and two involved participants. All three former officials---Darren Cann, Mark Halsey and Keith Hackett---favour a penalty. Cann and Halsey explicitly prescribe an on-field review; Hackett does not specify that procedure. Hart supplies the third explicit OFR position in the individual ledger.\citep{case_bbclive,case_halsey,case_hackett,case_metro}

Each person is counted at most once per proposition. Commentary, later
podcast remarks and syndicated repetitions from the same speaker do not add
reviewers. The flat CSV omits paraphrases duplicated in the JSON. Affiliation
and expertise are descriptive fields, with no numerical reliability weights.
Shared broadcasts, discussion and common replays can create dependence;
selection into published coverage can favour controversy.

\begin{figure}[p]
\centering
\includegraphics[width=\linewidth,height=.81\textheight,keepaspectratio]{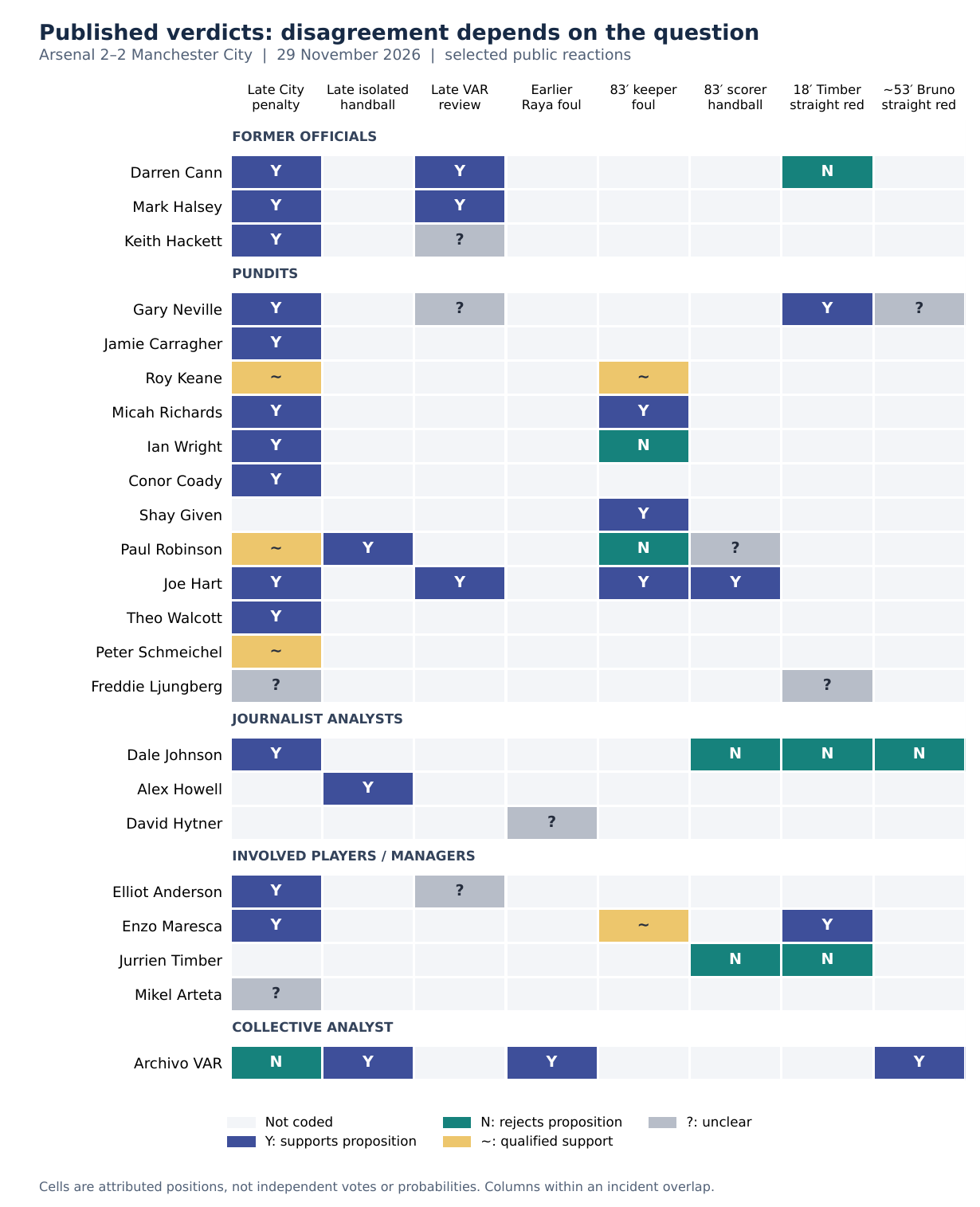}
\caption{Source-coded positions on eight selected propositions, with the
collective analyst separated from named individuals. The complete ledger
contains 13 propositions. Columns within a physical incident overlap;
rows need not be independent. Missing cells mean not coded. The display
records public judgments and does not estimate either legal truth or
knowing error.}
\label{fig:case-matrix}
\end{figure}

In Figure~\ref{fig:case-matrix}, \emph{for} supports the precise column
proposition and \emph{against} opposes it. Qualified positions remain
separate. A blank cell means \emph{not coded}, not an abstention or a
negative verdict. Penalty comments were not mechanically copied into the
isolated-handball column; its two individual entries therefore do not count
everyone who discussed arm contact. Nor does a preferred on-field foul
decision automatically establish an explicit OFR recommendation. These
conventions preserve the target-specific denominators in
Table~\ref{tab:case-counts}.

The three former-official penalty opinions and the two explicit OFR
recommendations among them are separate records of the same people.
\citep{case_bbclive,case_halsey,case_hackett}
The target match officials' decisions are process observations, not
additional independent truth votes. The account of a player describing his
own intention concerns player conduct, not the referee's knowledge.
\citep{case_skyreport}
Anonymous submissions, unverified mirror-only claims, vague social
reactions and comments about the earlier Dortmund fixture are excluded.
An attribution error in syndicated material was resolved against original
BBC entries identifying Cann.\citep{case_bbclive}

\subsection{Distinct legal and procedural questions}
The other incidents do not support a single verdict across the match. The equaliser has separate goalkeeper-foul and scorer-handball questions; the clear goalkeeper-foul positions divide three to two. Hair contact requires separate judgments about the act, sanction severity and VAR intervention. For example, the 2026/27 provision for an incorrectly awarded second-yellow dismissal does not authorise introducing an ordinary missed second caution.\citep{case_principles,case_varprotocol} The event map preserves these targets separately, and candidate clusters are not established errors.

\subsection{Illustrative reviewer assumptions}
\label{app:case-conditional-proof}
Using the on-field final-penalty target and phase factorisation in~\eqref{eq:case-phase}, the following calculations show how specified assumptions affect the result. They are not fitted probabilities for the match.

To illustrate sensitivity, suppose the three former-official statements can
be recoded as positive signals about the same $H\mid A$ proposition. Their
preceding-foul coverage is unestablished, so this is an additional assumption.
Take a one-half prior after baseline information, including $D=0$, but before
the three signals; assume symmetric reviewer accuracy $\rho$ and observation
without verdict-dependent publication selection. Conditional independence of
the three signals then gives
\begin{equation}
h_{\rm independent}=\frac{\rho^3}{\rho^3+(1-\rho)^3}.
\label{eq:case-reviewers}
\end{equation}
In a different model, all three repeat one shared signal with accuracy
$\rho$, giving $h_{\rm shared}=\rho$. These two specified models are not
universal bounds over dependence structures. At the assumed $\rho=0.70$,
they yield $0.927027$ and $0.70$. Neither reviewer accuracy, signal dependence
nor phase eligibility is estimated from the published reactions.

\subsection{Conditional sharp intervals and identification}
Knowledge can now enter through its own marginal rather than a chosen value
of $\theta$. Write $k=\Pr(K=1\mid O)$ and suppose an actual-knowledge floor
$k\geq\kappa$ holds under the \emph{same conditioning}. The conditional
application of Corollary~\ref{cor:knowledge-given-error} gives
\begin{equation}
\boxed{\quad
\Sc\in\left[100\pos{uh+\kappa-1},\ 100uh\right],\qquad
\theta\in\left[\frac{\pos{uh+\kappa-1}}{uh},\ 1\right]
\quad}
\label{eq:case-floor}
\end{equation}
for $uh>0$; when $uh=0$, $\Sc=0$ and the error-conditional probability
need not be defined. Both intervals are sharp without assuming independence
between error and knowledge. The construction in
Appendix~\ref{app:conditional-knowledge-proof} applies under this conditioning.

For example, setting $u=1$, using the independent-signal illustration and
assuming $k\geq0.90$ yields $\Sc\in[82.7,92.7]$ and
$\theta\geq0.8921$. Table~\ref{tab:case-bounds} changes only the stated
assumptions. There is no preferred row and no estimated game score.

\begin{table}[tbp]
\centering\small
\caption{Hypothetical sharp intervals with assumed $\rho=0.70$ and
$k\geq\kappa=0.90$. Each row specifies its own model; the intervals are
not confidence intervals or findings about the actual officials.}
\label{tab:case-bounds}
\begin{tabular}{@{}lrrrr@{}}
\toprule
Reviewer model & $u$ & $e=uh$ & $\Sc$ interval & Lower bound on $\theta$\\
\midrule
Three independent signals & 1.0 & 0.9270 & $[82.7,92.7]$ & 0.8921\\
One shared signal & 1.0 & 0.7000 & $[60.0,70.0]$ & 0.8571\\
Three independent signals & 0.5 & 0.4635 & $[36.4,46.4]$ & 0.7843\\
One shared signal & 0.5 & 0.3500 & $[25.0,35.0]$ & 0.7143\\
\bottomrule
\end{tabular}
\end{table}

A marginal floor $k\geq0.90$ does not select a point within the identified
interval. If qualification supplies only a required standard, the lower
bound applies to knowing error plus qualification shortfall as in
\eqref{eq:normative}, not to knowing error alone. A qualification guarantee
for a different population also cannot be substituted for the conditional
floor used here.

Without these additional restrictions, the documentary record leaves the
actual incident's knowing-error score identified only within $[0,100]$.
The useful observed result is the audit priority and its unresolved
propositions: assess the entire late phase, then distinguish the on-field
outcome from the VAR duty and the knowledge required for each.

\subsubsection{Calculation details and nonidentification}
Corollary~\ref{cor:knowledge-given-error} with $e=uh$ gives
Table~\ref{tab:case-bounds}; Appendix~\ref{app:conditional-knowledge-proof}
proves sharpness under the same $O$. The likelihood ratio for three
independent positive signals is $[\rho/(1-\rho)]^3$, versus
$\rho/(1-\rho)$ for one shared signal. Equal prior odds yield the displayed
$h$ values. Distinct names establish neither model.

With unrestricted measurement and selection, the same published positions
permit $K=0$ at all errors ($\Sc=0$), or a required penalty known to the
official ($\Sc=100$). Mixtures attain every intermediate value. Hence the
unrestricted case identified set is $[0,100]$; this does not imply equal
plausibility, exoneration or proven misconduct.

\clearpage
\section{Illustrated overview}
\label{app:visual-overview}
\begin{figure}[!htbp]
\centering
\includegraphics[width=\linewidth]{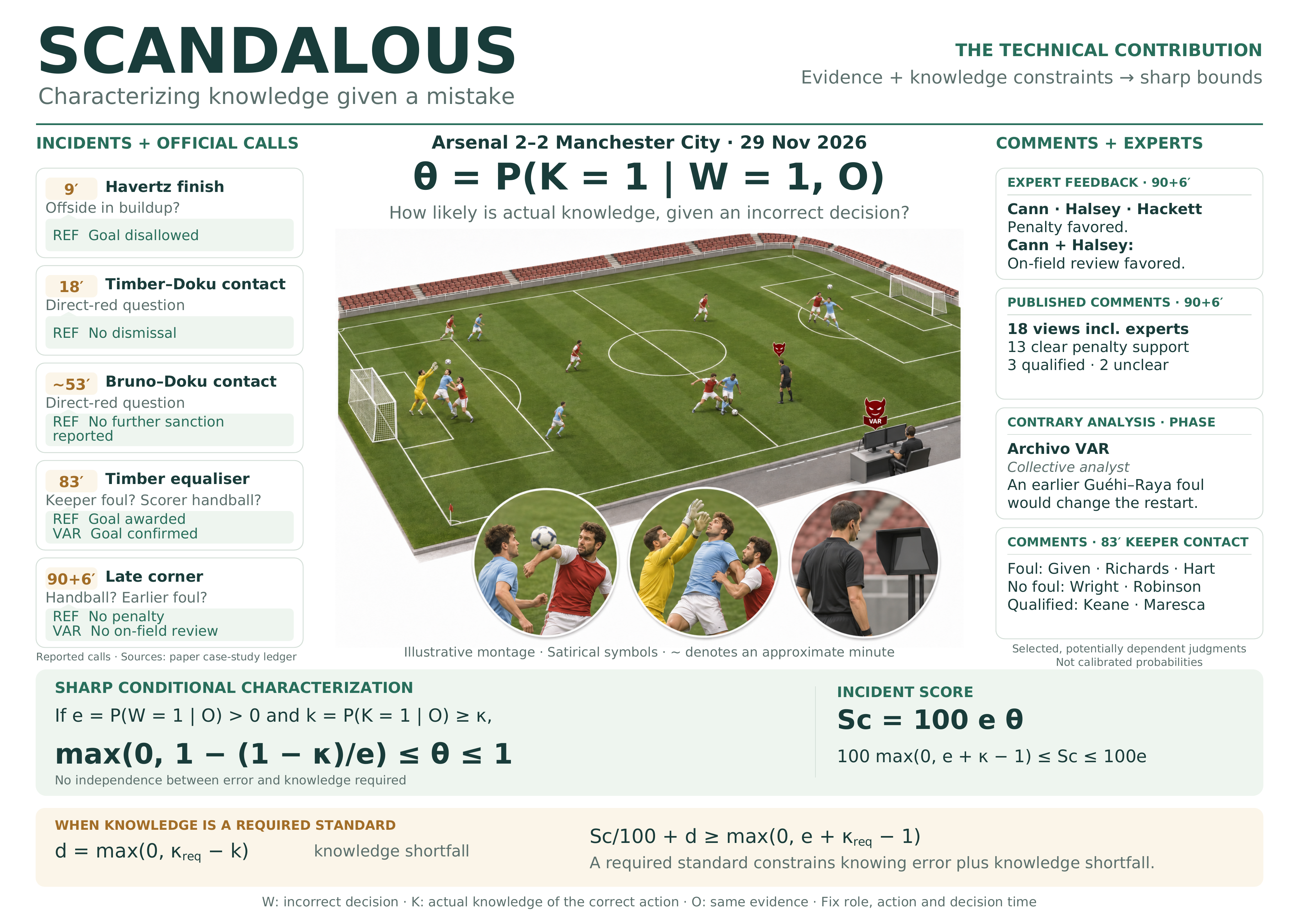}
\caption{Illustrated overview of knowledge given a mistake. Timed decisions and attributed judgments supply evidence for a role-specific error analysis; justified knowledge restrictions yield sharp conditional bounds. A required standard instead constrains knowing error plus knowledge shortfall. Selected public positions are neither independent votes nor calibrated probabilities. Section~\ref{sec:case-study} and Appendix~\ref{app:case-evidence} document the sources. The AI-generated pitch is an illustrative montage; the devil badges are satirical symbols on anonymous figures, not findings about officials.}
\label{fig:workflow-overview}
\end{figure}

Figure~\ref{fig:workflow-overview} presents the framework beside a selection of case-study decisions and attributed feedback. The main text develops the same argument in reading order: define the target, justify the inputs, and apply the certification theorem. The poster is retained here so that its dense case detail does not interrupt that progression.

\end{document}